\documentclass[11pt]{article}

\newcommand{\titlestyle}{rules}    \newcommand{\headingpreset}{boldsc}  \newcommand{\greekstyle}{garamond}   \newcommand{\smallcapsfont}{garamond-medium} \newcommand{\smallcapstracking}{light} \newcommand{\sansfont}{fira}     \newcommand{\bulletstyle}{diamond}   \newcommand{\figurestyle}{oldstyle}   \newcommand{\mathdigits}{slanted}     \newcommand{\appendixletters}{smallcaps} \usepackage[hmargin=1.2in,vmargin=1.2in]{geometry}
\usepackage{amsmath,amsthm,mathtools}
\input{style}
\usepackage{booktabs,enumitem,array,longtable}
\usepackage{microtype}
\usepackage{xcolor}
\definecolor{OIblue}{RGB}{0,114,178}
\definecolor{OIvermillion}{RGB}{213,94,0}
\definecolor{OIgreen}{RGB}{0,158,115}
\definecolor{OIorange}{RGB}{230,159,0}
\definecolor{OIskyblue}{RGB}{86,180,233}
\definecolor{OIpurple}{RGB}{204,121,167}
\usepackage{tikz}
\usetikzlibrary{arrows.meta,calc,decorations.pathreplacing}
\usepackage[backref=page]{hyperref}
\hypersetup{colorlinks=true,linkcolor=OIblue,citecolor=OIvermillion,urlcolor=OIgreen,
  pdftitle={4-round (resp. 5-round) Luby-Rackoff Construction is indeed a qPRP (resp. qSPRP)},pdfauthor={Ritam Bhaumik}}
\makeatletter
\let\old@thanks\thanks
\renewcommand{\thanks}[1]{\stepcounter{footnote}\protected@xdef\@thanks{\@thanks
    \protect\footnotetext[\the\c@footnote]{\protect\raisebox{\baselineskip}[0pt][0pt]{\protect\hypertarget{thanks:\the\c@footnote}{}}#1}}\textsuperscript{\hyperlink{thanks:\the\c@footnote}{\@fnsymbol{\c@footnote}}}}
\makeatother

\renewcommand*{\backref}[1]{}
\renewcommand*{\backrefalt}[4]{\ifcase #1\or\ \textit{(Cited on p.~#2.)}\else\ \textit{(Cited on pp.~#2.)}\fi}
\usepackage[capitalise,nameinlink]{cleveref}
\usepackage{thmtools}
\usepackage{titlesec}
\usepackage{needspace}

\makeatletter
\newcommand{\hd@set}[4]{\def\hdsecstyle{#1}\def\hdsubsecstyle{#2}\def\hdsubsubstyle{#3}\def\hdparstyle{#4}}
\@namedef{hd@preset@smallcaps}{\hd@set{\scshape}{\scshape}{\scshape}{\bfseries}}
\@namedef{hd@preset@llncs}{\hd@set{\bfseries}{\bfseries}{\bfseries}{\itshape}}
\@namedef{hd@preset@boldsc}{\hd@set{\bfseries}{\bfseries}{\bfseries}{\scshape}}
\@namedef{hd@preset@mixed}{\hd@set{\bfseries}{\bfseries}{\scshape}{\itshape}}
\ifdefined\headingpreset
  \ifcsname hd@preset@\headingpreset\endcsname
    \@nameuse{hd@preset@\headingpreset}\else
    \PackageError{headings}{Unknown heading preset `\headingpreset'}{Use smallcaps, llncs, boldsc or mixed in \protect in main.tex.}\@nameuse{hd@preset@smallcaps}\fi
\else
  \PackageError{headings}{No heading preset chosen}{Put \protect (or llncs, boldsc, mixed) in main.tex before \protect.}\@nameuse{hd@preset@smallcaps}\fi
\makeatother

\titleformat{\section}{\normalfont\Large\hdsecstyle}{\thesection}{1em}{}
\titleformat{\subsection}{\normalfont\large\hdsubsecstyle}{\thesubsection}{1em}{}
\titleformat{\subsubsection}[runin]{\normalfont\normalsize\hdsubsubstyle\phantomsection}{}{0pt}{}[.]
\titleformat{\paragraph}[runin]{\normalfont\normalsize\hdparstyle\phantomsection}{}{0pt}{}[.]

\titlespacing*{\section}{0pt}{3.5ex plus 1ex minus .2ex}{2.3ex plus .2ex}
\titlespacing*{\subsection}{0pt}{3.25ex plus 1ex minus .2ex}{1.5ex plus .2ex}
\titlespacing*{\subsubsection}{0pt}{2.5ex plus .8ex minus .2ex}{0.6em}
\titlespacing*{\paragraph}{0pt}{1.5ex plus .5ex minus .2ex}{0.6em}

\input{titles}
\makeatletter
\@ifundefined{newcounteralias}{}{\renewcommand\thmt@autorefsetup{\@xa\def\csname\thmt@envname autorefname\@xa\endcsname\@xa{\thmt@thmname}}}
\makeatother
\declaretheorem{theorem}
\declaretheorem{lemma}
\declaretheorem{proposition}
\declaretheorem{corollary}
\declaretheorem[style=definition]{definition}

\declaretheorem{fact}
\crefname{figure}{Figure}{Figures}
\Crefname{figure}{Figure}{Figures}
\crefname{fact}{Fact}{Facts}
\Crefname{fact}{Fact}{Facts}
\declaretheorem[style=remark]{remark}

\newcommand{\ket}[1]{|#1\rangle}
\newcommand{\bra}[1]{\langle #1|}
\newcommand{\braket}[2]{\langle #1|#2\rangle}
\newcommand{\norm}[1]{\lVert #1\rVert}
\DeclareMathOperator{\Tr}{Tr}
\DeclareMathOperator{\spn}{span}
\DeclareMathOperator{\dom}{dom}
\DeclareMathOperator{\im}{im}
\DeclareMathOperator{\supp}{supp}
\newcommand{\Id}{\mathrm{Id}}

\newcommand{\D}{\mathcal X}           \newcommand{\FF}{\mathbb F}
\newcommand{\E}{\mathbb E}
\newcommand{\ind}{\mathbf 1}          \newcommand{\ff}[2]{(#1)_{#2}}        \newcommand{\Adv}{\mathbf{Adv}}
\newcommand{\Hc}{\mathcal H}
\newcommand{\Ac}{\mathcal A}

\newcommand{\LR}{\mathsf{LR}}
\newcommand{\reg}[1]{\mathsf{#1}}     \newcommand{\sw}{\mathrm{sw}}         
\newcommand{\Orb}{\mathcal O}         \newcommand{\phys}{\widetilde{\mathcal O}} \newcommand{\FI}{F_{\mathcal I}}      
\newcommand{\Cl}{\operatorname{cl}}   \newcommand{\R}{\mathcal R}           \newcommand{\Jp}{J^{+}}
\newcommand{\Wp}{W^{+}}
\newcommand{\Ep}{E^{+}}
\newcommand{\Bmap}{\bar J}            \newcommand{\Mk}{\mathcal M}          \newcommand{\res}{\mathrm{res}}
\newcommand{\hit}{\mathrm{hit}}
\newcommand{\miss}{\mathrm{miss}}
\newcommand{\ch}{\chi}

\newcommand{\RoundRight}{\Phi^{\rightarrow}}
\newcommand{\RoundLeft}{\Phi^{\leftarrow}}

\newenvironment{sketch}[1]{\par\addvspace{\smallskipamount}\noindent\textit{Proof sketch} (proof in \cref{#1}).\enspace\ignorespaces}{\par\addvspace{\medskipamount}}

\title{4-round (resp. 5-round) Luby--Rackoff Construction\\ is---indeed---a qPRP (resp. qSPRP)\thanks{While LLMs have been copiously used in the preparation of this manuscript, the em dashes in the title are the author's own.}}
\author{Ritam Bhaumik\\[2pt]
  {\normalsize TII, Abu Dhabi}\\
  {\normalsize\href{mailto:bhaumik.ritam@gmail.com}{\texttt{bhaumik.ritam@gmail.com}}}}
\date{}

\begin{document}
\maketitle
\thispagestyle{empty}

\begin{abstract}
The Feistel network has been one of the most widely studied construction techniques in symmetric-key cryptography, useful both for domain extension of a primitive and for constructing a permutation from an arbitrary (possibly non-invertible) round function. The first security proof was given by Luby and Rackoff (SICOMP~'88), who showed that the balanced Feistel network with independent random round functions is a pseudorandom permutation (PRP) with three rounds and a strong pseudorandom permutation (SPRP) with four. The study of their security against quantum adversaries that query the permutation on superpositions began much later, when the three-round construction was found to be broken with only forward queries (Kuwakado and Morii, ISIT~'10). Later this attack was extended to four rounds when both forward and inverse queries were available (Ito et al., CT-RSA~'19). On the proof side, Hosoyamada and Iwata (Asiacrypt~'19) published a proof that four rounds are a quantum pseudorandom permutation (qPRP), but Bhaumik et al.\ (Asiacrypt~'24) discovered a gap in their proof, and could recover only non-adaptive security. Adaptive security of four rounds has been open since.

We show that four rounds suffice for adaptive qPRP security and five for quantum strong pseudorandomness (qSPRP). Both round counts are optimal. Specifically, for a balanced Feistel network on $b$-bit halves, we show that an adversary that makes $q$ forward superposition queries distinguishes the four-round network from a uniformly random permutation with advantage at most $1000(q+1)^3/2^{b/2}$, while for five rounds, an adversary that makes $q$ queries in either direction, with the direction of each query in superposition, has advantage at most $104q^2/2^{b/2}$. Together with the known distinguishers, these results show that superposition access costs exactly one additional Feistel round in each model. The optimal number of queries for distinguishing either construction remains open.

\end{abstract}
\clearpage

{\hypersetup{linkcolor=black}\tableofcontents}
\clearpage

\section{Introduction}\label{sec:intro}

A Feistel network builds a permutation of $2b$-bit strings from functions on $b$-bit strings. One round maps a pair of halves $(L,R)$ to $(R,L\oplus f(R))$, where $f$ is the round function. A round is invertible whatever $f$ is, since $(L,R)$ is recovered from $(R,L\oplus f(R))$ by computing $f(R)$ again. A network of $r$ rounds composes $r$ such maps with independent round functions. Feistel networks are the structure of DES and of many later block ciphers.

With secret random round functions, the construction is also called the Luby--Rackoff construction, after the result of Luby and Rackoff \cite{LR88}. They showed that three rounds are indistinguishable from a random permutation by classical adversaries that make forward queries, that is, three rounds are a pseudorandom permutation (PRP). They also showed that four rounds are indistinguishable even from adversaries that may query the inverse permutation, that is, four rounds are a \emph{strong} PRP (SPRP). In both cases the bound holds up to about $2^{b/2}$ queries.

Naor and Reingold \cite{NR99} simplified the proof and showed that the outer rounds can be replaced by pairwise independent permutations. Patarin \cite{Pat03,Pat04} and Maurer and Pietrzak \cite{MP03} showed that more rounds give security up to about $2^b$ queries, and Hoang and Rogaway \cite{HR10} extended the analysis to generalised Feistel networks.

\paragraph{Quantum adversaries} A quantum adversary may be able to evaluate a cipher on a superposition of inputs, for instance when the cipher is implemented as a quantum circuit, or when the adversary holds a quantum program that contains the key. Zhandry \cite{Zha12} introduced pseudorandom functions that are secure in this model (quantum-secure PRFs, or qPRFs), and showed that classical security does not imply quantum security. He later built quantum-secure PRPs (qPRPs) from qPRFs, by card shuffles of the whole domain rather than by Feistel networks, and left the quantum security of the Feistel network as an open question \cite{Zha16}.

With a small number of rounds, Feistel networks are insecure in this model. Kuwakado and Morii \cite{KM10} observed that three rounds have a hidden period, which Simon's algorithm \cite{Sim97} finds with $O(b)$ forward superposition queries, so three rounds are not a qPRP. The same approach was later applied to many other symmetric constructions \cite{KLLN16}. Ito et al.\ \cite{IHMSI19} found a similar distinguisher for four rounds that uses forward and inverse queries, so four rounds are not a quantum strong PRP (qSPRP). Combined with Grover search, these distinguishers gave key-recovery attacks on keyed Feistel ciphers with more rounds \cite{LM17,DW18}, and they were extended to plaintext recovery \cite{GWJML26}.

Hosoyamada and Iwata \cite{HI19} claimed that four rounds are enough for qPRP security up to $2^{b/6}$ queries. Their argument adapted Zhandry's compressed oracle \cite{Zha19}, which records the queries made to a quantum random function, to the round functions of the network, and bounded the probability of bad events on the recorded tables. Bhaumik et al.\ \cite{BCEJ24} showed that this argument fails: the bad events do not always depend on a freshly sampled value, so the norm of the bad component can be of constant order rather than small. They recovered security only against non-adaptive adversaries.

The best result for adaptive adversaries so far is that of Carolan \cite{Car25}. He introduced compressed permutation oracles, which record the queries to a random permutation as Zhandry's oracle does for a random function, and used them to give a proof that seven rounds are a qSPRP up to about $2^{b/6}$ queries. This leaves two questions. Do four rounds suffice against adaptive forward queries? If the adversary can also query the inverse, do five rounds suffice? We answer both questions affirmatively.

\subsection{Our results}\label{sec:intro-results}

We prove that the minimum number of rounds suffices in both settings. Throughout, round functions are independent, uniformly random secret functions on $b$-bit strings, and $N=2^{2b}$ is the size of the block domain. The formal statements, the comparison with known results, and the keyed versions are in \cref{sec:results}.

\begin{itemize}
\item \emph{Four rounds are a qPRP} (\cref{thm:main}). An adversary making $q$ quantum forward queries distinguishes $\LR_4$ from a uniformly random permutation with advantage at most $1000(q+1)^3/2^{b/2}$, which is small as long as $q\ll2^{b/6}=N^{1/12}$.
\item \emph{Five rounds are a qSPRP} (\cref{thm:five}). An adversary making $q$ quantum queries in total, forward or inverse, distinguishes $\LR_5$ from a uniformly random permutation with advantage at most $104\,q^2/2^{b/2}$, which is small as long as $q\ll2^{b/4}=N^{1/8}$.
\end{itemize}

Both round counts are the smallest possible, since three rounds are not a qPRP and four rounds are not a qSPRP (\cref{tab:landscape}). Replacing the round functions by a quantum-secure pseudorandom function gives keyed permutations with the same guarantees (\cref{cor:lr4-prf,cor:lr5-prf}). We do not claim that the two query bounds are tight; \cref{sec:results,sec:conclusions} discuss the known distinguishers.

Both proofs hold for adaptive adversaries, and both use compressed oracles for the inner round functions, as the argument of \cite{HI19} does. That argument fails because the norm of its bad component can be of constant order \cite{BCEJ24}. Our proofs avoid this failure by comparing the network with a third experiment that keeps a database of the adversary's queries, and the last part of \cref{sec:overview} explains how (\cpageref{sec:overview-norms}).

\subsection{Overview of the proofs}\label{sec:overview}

We write $\LR_i$ for a Feistel network with $i$ rounds, $M=2^b$ for the number of half-blocks, and $+$ for XOR. Both proofs have the same form: to bound the distance between the Feistel network and a random permutation, we compare each of the two with a third experiment, whose oracle keeps only a database of the queries made to the permutation, as in \cite{Car25}, and bound the two distances, one from each side. This overview describes the two distances and explains how we reduce each of them to an error per query; then, it goes through the obstacles to making that error small, with our response to each. It ends with a comparison with the argument of \cite{HI19}, which shows why the failure found in \cite{BCEJ24} does not occur here.

We write $\LR_i$ as $\omega\circ\LR_{i-1}$, where $\LR_{i-1}$ consists of the first $i-1$ rounds and $\omega$ is the last round, $\omega(c,u)=(c+G(u),u)$ for a uniform round function $G$. If $\omega$ is replaced by a uniform permutation of the block that is independent of $\LR_{i-1}$, then $\omega\circ\LR_{i-1}$ is a uniform permutation, whatever the first $i-1$ rounds are. So, the real and the ideal oracle are both of the form $\omega\circ\LR_{i-1}$, and differ only in the distribution $D$ of the \emph{outer permutation} $\omega$, which is either the \emph{one-round Feistel distribution} $\phi$ or the \emph{uniform distribution} $\upsilon$. We first describe the $\LR_4$ proof with forward queries. For $\LR_5$ with bidirectional queries much of the architecture carries over, but some additional modifications are needed, which we describe later in this overview.

\subsubsection{Reference experiment in $\LR_4$} In the four-round game, we run the adversary against an implementation of $\omega\circ\LR_3$. In this implementation, the second and third round functions $k$ and $f$ in $\LR_3$ are compressed oracles~\cite{Zha19}, as in \cite{HI19,BCEJ24}, with respective tables $K$ and $F$ of the values used so far. The first round function $h$ of $\LR_3$ and the permutation $\omega$ are not compressed: two registers hold their truth tables, in superposition over all possible values. We call this implementation the \emph{Feistel simulation} when $D = \phi$ and the \emph{ideal simulation} when $D = \upsilon$ (\cref{def:lr4-real}). These simulations give the adversary exactly the views of $\LR_4$ and of a uniformly random permutation $P$ (\cref{lem:exact}) respectively; we often identify a simulation with its distribution and say `simulation $D$' to refer to the simulation with distribution $D$. We write $\tilde\psi_{D,t}$ for the joint state of the adversary and the simulation $D$ after $t$ queries. Throughout, a tilde marks an object of the simulations whose counterpart in the third experiment, described next, is written without the tilde.

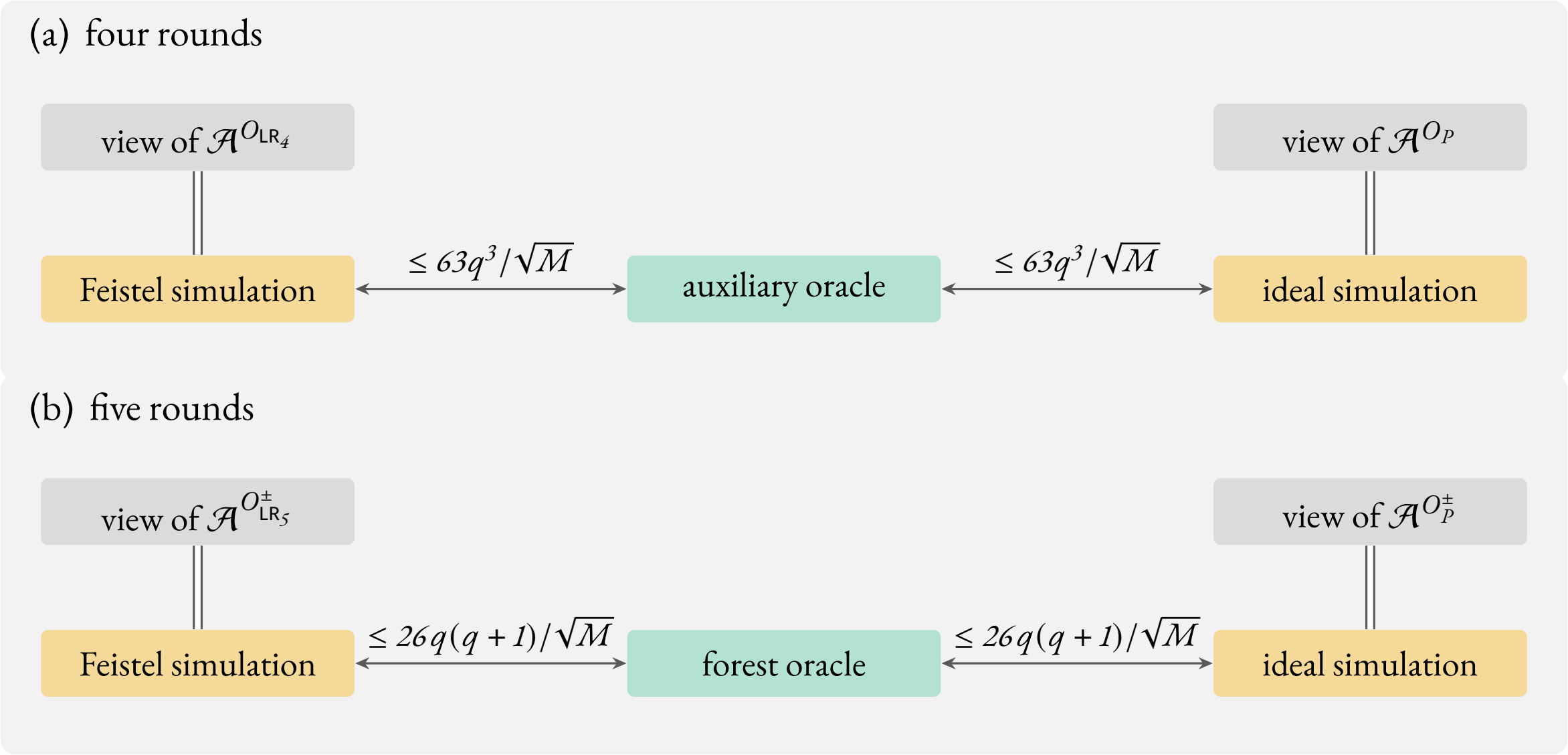
\begin{figure}[t]
\centering
\begin{tikzpicture}[
    font=\small,
    >={Stealth[length=4pt,width=3.4pt]},
    both/.style={<->,draw=black!65,line width=0.6pt},
    eq/.style={draw=black!65,line width=0.6pt,double,double distance=1.6pt},
    rd/.style={rounded corners=2pt,minimum height=6.6mm,inner sep=3pt},
    real/.style={rd,fill=OIorange!40,minimum width=31mm},
    ref/.style={rd,fill=OIgreen!30,minimum width=31mm},
    view/.style={rd,fill=black!14,minimum width=31mm},
    title/.style={anchor=west,font=\normalsize},
    panel/.style={fill=black!5,rounded corners=4pt},
    lab/.style={font=\footnotesize,inner sep=2pt},
  ]
\path[use as bounding box] (0,0.9) rectangle (\linewidth,-6.55);
\newcommand{\panel}[2]{\fill[panel] (0,0.9) rectangle (\linewidth,#1);
  \node[title] at (0.15,0.55) {#2};}
\newcommand{\structure}[6]{\node[view] (vc) at (1.95,-0.45) {#1};
  \node[view] (vu) at ({\linewidth-1.95cm},-0.45) {#2};
  \node[real] (rc) at (1.95,-1.95) {Feistel simulation};
  \node[ref] (rf) at ({0.5*\linewidth},-1.95) {#3};
  \node[real] (ru) at ({\linewidth-1.95cm},-1.95) {ideal simulation};
  \draw[eq] (vc.south) -- (rc.north);
  \draw[eq] (vu.south) -- (ru.north);
  \draw[both] (rc.east) -- (rf.west) node[midway,lab,above] {#4} node[midway,lab,below] {#5};
  \draw[both] (rf.east) -- (ru.west) node[midway,lab,above] {#4} node[midway,lab,below] {#5};
  \node[lab,anchor=north] at ({0.5*\linewidth},-2.4) {#6};}
\begin{scope}
  \panel{-2.85}{(a)\ \ four rounds}
  \structure{view of $\Ac^{O_{\LR_4}}$}{view of $\Ac^{O_P}$}{auxiliary oracle}{$\le63q^3/\sqrt M$}{}{}
\end{scope}
\begin{scope}[yshift=-3.7cm]
  \panel{-2.85}{(b)\ \ five rounds}
  \structure{view of $\Ac^{O^\pm_{\LR_5}}$}{view of $\Ac^{O^\pm_P}$}{forest oracle}{$\le26q(q+1)/\sqrt M$}{}{}
\end{scope}
\end{tikzpicture}
\caption{The two comparisons in each proof. The left-hand simulation uses the Feistel round functions. The right-hand simulation replaces the last round (and, in (b), the first) by independent uniform permutations. Double lines mean that the adversary sees exactly the experiment above (\cref{lem:exact,lem:lr5-exact}). The horizontal arrows are the Feistel distance and the ideal distance of \cref{sec:overview} after $q$ queries: the distance between the final state of a simulation and the image of the final reference state under the comparison map. The bounds apply in the respective proof ranges.}\label{fig:architecture}
\end{figure}

\paragraph{Records} The third experiment does not involve a round function. We call it the \emph{reference experiment} and denote it by $\rho$. Its oracle, the \emph{auxiliary oracle}, has a single register, whose basis states are sets $I$ of pairs $x\mapsto y$ with distinct inputs and distinct outputs that satisfy one further condition, called the \emph{$\rho$-restriction} (to be described later); such a set $I$ is called a \emph{record}. Let $I$ be a record with no pair at an input $x$. An answer $y$ is called \emph{$(I,x)$-legal} if the enlarged set $I \cup \{x\mapsto y\}$ is again a record, and we write $\ket{+_{I,x}}$ for the uniform superposition of these enlarged records over all $(I,x)$-legal answers $y$. Sometimes we just say `legal' when $(I,x)$ is clear from the context.

\paragraph{Reference queries} A query to the auxiliary oracle is called a \emph{reference query}. At an input $x$ it acts in three steps, in the same way as a query to a compressed oracle. The first step applies the reflection $C_x$ that exchanges $\ket I$ with $\ket{+_{I,x}}$ and fixes every vector orthogonal to both. So, if $x$ is not in the record, the first step adds a pair $x\mapsto y$ in uniform superposition over the legal answers $y$. The second step, which we denote by $L_x$, adds the recorded answer $y$ to the adversary's response register. The third step applies $C_x$ again. This sends the component of the state along $\ket{+_{I,x}}$ back to $\ket I$, i.e., it deletes the pair at $x$ from the part of the state in which the recorded answer is still in uniform superposition. The components in which the amplitudes of the answers sum to zero are orthogonal to both $\ket I$ and $\ket{+_{I,x}}$, so the third step leaves them unchanged, and there the pair stays in the record (\cref{def:lr4-ref}). We write $\Orb_x:=C_xL_xC_x$ for the three steps together. Since $C_x$ and $L_x$ are involutions, so is $\Orb_x$, i.e., repeating a query with the same response register removes the pair that the query added. We write $\psi_t$ for the joint state of the adversary and the auxiliary oracle after $t$ queries in experiment $\rho$. This state does not depend on $D$, and it serves as the common point from which the two simulations are measured (\cref{fig:architecture}).

\subsubsection{Two distances} The states $\tilde\psi_{D,t}$ and $\psi_t$ belong to different spaces. To compare them, we use a linear map $J_D$ from the record register to the registers of the simulation $D$; we call it the \emph{comparison map}. It sends $\ket I$ to a superposition of the contents of these registers that are consistent with every pair of $I$. Our aim is to bound the following distance for either distribution $D$:
\[
\Delta_D(t):=\norm{\tilde\psi_{D,t}-J_D\psi_t}.
\]
We call $\Delta_\phi(t)$ the \emph{Feistel distance} after $t$ queries, and $\Delta_\upsilon(t)$ the \emph{ideal distance} after $t$ queries.

\paragraph{The bridge condition} Let $\Gamma$ be the adversary's acceptance operator, which acts on the adversary's registers; it must then satisfy $0\le\Gamma\le1$. The acceptance probability after $q$ queries in simulation $D$ is $\bra{\tilde\psi_{D,q}}(\Gamma\otimes1)\ket{\tilde\psi_{D,q}}$. This is within $2\Delta_D(q)$ if $J_D$ does not increase norms, and within $\Delta_D(q)$ if it preserves norms, of
\[
\bra{J_D\psi_q}(\Gamma\otimes1)\ket{J_D\psi_q}=\bra{\psi_q}\bigl(\Gamma\otimes J_D^\dagger J_D\bigr)\ket{\psi_q}
\]
(\cref{lem:gap}). The right-hand side is the same for the two distributions provided that the following condition holds:
\begin{equation}\label{eq:bridge}
J_D^\dagger J_D\ \text{ does not depend on }D.
\end{equation}
We call this the \emph{bridge condition}. It holds if both maps preserve norms, for example, and it does not require the two maps to have anything else in common. Under the bridge condition, the advantage of the adversary is at most twice the sum of the Feistel distance and the ideal distance after $q$ queries.

\paragraph{The step error} Both distances obey the same recurrence inequality. The map $J_D$ sends the empty record to the initial state of simulation $D$, so $\Delta_D(0)=0$. The adversary's gates act on the adversary's registers only, so they commute with $J_D$ and preserve norms; hence they do not change $\Delta_D$, and we may take $\tilde\psi_{D,t}$ and $\psi_t$ to be the states just before query $t+1$. Let $\Orb$ denote the reference query, and let $\phys$ denote the corresponding query in simulation $D$, which we call the \emph{simulated query}. Then
\begin{align*}
\tilde\psi_{D,t+1}-J_D\psi_{t+1}&=\phys\tilde\psi_{D,t}-J_D\Orb\psi_t\\
&=\phys\bigl(\tilde\psi_{D,t}-J_D\psi_t\bigr)+(\phys J_D-J_D\Orb)\psi_t.
\end{align*}
Since $\phys$ is unitary, the first term on the right-hand side has norm $\Delta_D(t)$, and the triangle inequality gives
\[
\Delta_D(t+1)\le\Delta_D(t)+\norm{(\phys J_D-J_D\Orb)\psi_t}.
\]
We call the last term the \emph{step error} of query $t+1$. It compares two orders of operation on the reference state: answer by a reference query and then apply the map, or apply the map and then answer by evaluating the rounds.

Each distance is at most the sum of its step errors, so the proof comes down to showing two requirements: the step error must be small for both distributions, and the bridge condition must hold. The step error is the only place where the simulation is analysed, and there it acts on vectors of a known form, namely $J_D$ applied to a superposition of records of size at most $t$. We describe below the comparison map, and subsequently identify four obstacles we will face in showing the two requirements above.

\subsubsection{The comparison map} We now describe the map $J_D$. On input $(a,r)$, simulation $D$ computes
\begin{gather*}
 (a,r)\longmapsto(a,m)\longmapsto(c,m)\longmapsto(c,u)\longmapsto y=\omega(c,u),\\
 m=r+h(a),\qquad c=a+k(m),\qquad u=m+f(c).
\end{gather*}
We call this sequence the \emph{path} of the input $(a,r)$. Let $I$ be a record consisting of the pairs $(a_i,r_i)\mapsto y_i$. For fixed $h$ and $\omega$, pair $i$ determines the values $m_i:=r_i+h(a_i)$ and $(c_i,u_i):=\omega^{-1}(y_i)$, and the path of $(a_i,r_i)$ ends in $y_i$ if and only if $k(m_i)=a_i+c_i$ and $f(c_i)=m_i+u_i$. Accordingly, $J_D$ sends $\ket I$ to the superposition, over uniform $h$ and over $\omega$ drawn from $D$, of the states in which the tables contain the entries
\[
K[m_i]=a_i+c_i,\qquad F[c_i]=m_i+u_i
\]
for every pair $i$ of $I$, and no other entry (\cref{def:lr4-J}).

As a first example, consider the step error of a query at an input $x$ that is not in the record. In simulation $D$, the query fills the empty cell $K[m]$ with a uniform superposition of values, which makes $c$ uniform; it then fills the cell $F[c]$ in the same way, which makes $u$ uniform, and it answers $y=\omega(c,u)$. In experiment $\rho$, the reference query adds a pair $x\mapsto y$ in uniform superposition over the legal answers $y$, and $J_D$ then writes the two entries determined by $y$. The two resulting states agree, up to normalisation, on the terms in which both cells were empty and the answer $y$ is legal. So, the step error at a new input is the norm of the remaining terms, i.e., those in which a cell on the path of $x$ was already occupied or the answer is illegal.

\subsubsection{Obstacle 1: repeated right halves} The first obstacle concerns the step error when $D=\phi$. All our estimates bound the probability, over the choice of $\omega$, of some relation among the entries of the tables, and for this the addresses $c_i$ of a record must behave like random values. When $D=\upsilon$, the $c_i$ are close to independent and uniform for every set of pairs. When $D=\phi$, we have $\omega^{-1}(y)=(y_L+G(y_R),y_R)$, where $y_L$ and $y_R$ denote the left and right halves of $y$, and hence $c_i=y_{i,L}+G(y_{i,R})$. These values are independent and uniform if the right halves $y_{i,R}$ are distinct. However, if two outputs $y_i$ and $y_j$ have the same right half, then $c_i+c_j=y_{i,L}+y_{j,L}$ for every $G$; this relation holds with probability $1$, and the estimates fail for the Feistel distance.

We resolve this through the $\rho$-restriction. For $\LR_4$, the $\rho$-restriction is that the output right halves $y_{i,R}$ of a record are pairwise distinct (\cref{def:record}). So, an answer is legal if and only if its right half is not yet recorded, and a reference query never returns an answer whose right half is already recorded. This comes at a cost in the step error for both choices of $D$. Consider a query at a new input, and the terms in which both cells on its path were empty. In these terms the answer $y=\omega(c,u)$ of simulation $D$ is uniform over all blocks for either $D$, because $c$ and $u$ are uniform and $\omega$ is a permutation. So, at query $t+1$, the right half of $y$ is already recorded with probability at most $t/M$, and the corresponding terms have no counterpart in experiment $\rho$. They contribute $\sqrt{t/M}$ to the step error, which is affordable. This resolution relies on the fact that the adversary cannot choose outputs; for $\LR_5$ we need a different $\rho$-restriction, which we describe later in this overview.

\subsubsection{Obstacle 2: tables that fit several records} The second obstacle concerns the bridge condition, which is a statement about the inner products of the vectors $J_D\ket I$ for different records $I$. Suppose that the record $I$ could be recovered from the contents of the registers of simulation $D$. Then these vectors would be orthogonal for distinct records and both maps would preserve norms, so the bridge condition would hold. To recover the record, we must decide which entries of $K$ and $F$ lie on the path of the same input $(a, r)$. If $K[m]$ and $F[c]$ come from the same pair $(a,r)\mapsto y$, then that pair is given by $a=K[m]+c$, $r=m+h(a)$ and $y=\omega(c,m+F[c])$. However, the tables do not indicate which entries belong together, and \cref{fig:pairing} shows two different records that give the same tables.

\paragraph{Candidates and tests} To see how much can still be recovered, we form the \emph{candidate matrix} of the tables. It has a row for every occupied address $m$ of $K$ and a column for every occupied address $c$ of $F$, and its entry in row $m$ and column $c$ is $K[m]+c$; we call this entry a \emph{candidate}. The correct match of $m_i$ with $c_i$ gives the candidate $a_i$, which we call a \emph{correct candidate}. A wrong match of $m_i$ with $c_j$, for $j\ne i$, gives the \emph{wrong candidate} $\theta_{ij}:=a_i+c_i+c_j$. The tables do not mark a candidate as correct, so the only information available is the \emph{multiplicity} of each value, i.e., the number of times it occurs in the candidate matrix. We call the set of pairs of a record with the same input left half $a$ the \emph{class} $a$, and the number of these pairs the \emph{size} of the class. Through the correct candidates, the value $a$ has multiplicity at least the size of class $a$. A wrong candidate can also have multiplicity two: if the pairs $i\ne j$ belong to the same class, then $\theta_{ij}=\theta_{ji}$. This happens for every $h$ and $\omega$, and the adversary decides which inputs share a left half.

Every other coincidence among the candidates requires a relation among the random addresses, and we exclude these relations inside the map: $J_D$ keeps only those $h$ and $\omega$ that pass a list of \emph{tests} (\cref{def:lr4-tests}). The tests require that the $m_i$ are distinct, that the $c_i$ are distinct, that no wrong candidate $\theta_{ij}$ is the left half of a recorded input, and that $\theta_{ij}=\theta_{i'j'}$ holds only if $\{i,j\}=\{i',j'\}$. After the tests, every wrong candidate has multiplicity at most two and differs from every correct candidate. So, a value with multiplicity at least three is the left half $a$ of a class, its occurrences in the candidate matrix are exactly the correct candidates of class $a$, and the pairs of that class can be recovered (\cref{lem:decode}, \cref{fig:matrix}). The tests come at a cost in the step error. A record of size $n$ involves $O(n^4)$ comparisons, and each of them fails with probability $O(1/M)$ for either $D$, thanks to the $\rho$-restriction. So, when a query extends a record to size $n$, the terms that fail the tests of the larger record have norm $O(n^2/\sqrt M)$ (\cref{lem:tests}); this is the largest contribution to the step error for $\LR_4$.

\paragraph{Frequencies} Multiplicities do not identify a class of size one or two. \Cref{fig:pairing} is an example: each panel has two classes of size one, and all tests pass. For such classes we use a symmetry of the map instead. Fix a class $a$ and a value $\delta$, and add $\delta$ to the right half $r$ of every input in class $a$ and also to $h(a)$. This does not change any middle value $m=r+h(a)$, so it does not change any entry of the tables. In other words, $J_D$ turns this shift of the record into a shift of the single value $h(a)$ (\cref{lem:characters}).

We decompose both registers into the components on which the shift by $\delta$ acts as multiplication by the sign $(-1)^{\nu_a\cdot\delta}$, and call $\nu_a$ the \emph{frequency} of class $a$. On a record without class $a$ the shift acts as the identity, so a component with $\nu_a\ne0$ contains only records in which class $a$ is present. Thus, a nonzero frequency reveals the class, and it can be read from the register of $h$. This is the reason for keeping $h$ uncompressed: on the components with $\nu_a=0$, a compressed cell holding $h(a)$ would be in its uniform state and would be erased, whereas the shift only translates a truth table (\cref{sec:lr4-obstacles}). We call a class \emph{exceptional} on a component if it has size at most two and frequency zero there (\cref{def:filters}). Multiplicities and frequencies together identify every class that is not exceptional. So, on the components of the record register without an exceptional class, $J_D$ preserves norms for either $D$ (\cref{lem:iso}).

\subsubsection{Obstacle 3: exceptional classes} The third obstacle is what remains of the second, namely the components of the record register that contain an exceptional class. On these components $J_D$ need not preserve norms, and we cannot show that $J_D^\dagger J_D$ is the same for $\phi$ and $\upsilon$. We resolve this by removing these components from the comparison. Let $E$ denote the projector that removes them (\cref{def:filters}); we call $E$ the \emph{filter}. We write $\Bmap_D:=J_DE$, where the bar indicates the composition with the filter, and we use $\Bmap_D$ in place of $J_D$ as the comparison map; we call $\Bmap_D$ the \emph{global map}. Then $\Bmap_D^\dagger\Bmap_D=E$ for either $D$, so the bridge condition holds, and the two distances are now measured from $\Bmap_D\psi_t$.

The filter comes at a cost in both step errors, namely the norm of the removed part, $\norm{(1-E)\psi_t}$. This quantity depends only on the reference experiment, so it is the same for both distances and we bound it once. The bound has to take deletions into account: a query at a recorded input can turn a class of size three into a class of size two. For this reason, we track every single pair and every two pairs of the same class, even while other pairs of that class are present. In \cref{sec:lr4-marks} we show that the quantity obtained in this way grows by $O(\sqrt{t/M})$ at query $t+1$, which gives $\norm{(1-E)\psi_t}=O(t^{3/2}/\sqrt M)$ (\cref{lem:progress}).

\paragraph{The local map} The filter creates a further difficulty. It is defined in terms of the sizes and frequencies of the classes, and a query at $x=(a_0,r_0)$ changes the size of class $a_0$, so the global map $\Bmap_D$ cannot be compared directly before and after that query. However, $a_0$ is held in the adversary's input register, so class $a_0$ need not be recovered from the tables. For the duration of the query we therefore switch to a second comparison map $\Bmap_{D,x}$, which we call the \emph{local map} at $x$ (\cref{def:Bmaps}). In the local map, the tests also exclude wrong candidates equal to $a_0$ and the filter ignores class $a_0$; every candidate equal to $a_0$ is then correct, whatever the size of the class. The local map depends on the queried input, so it does not commute with the adversary's gates, and we switch from the global map to the local map before each query and back after it. Each switch adds to the step error a term $O(t/\sqrt M)$ for the additional tests and another term $\norm{(1-E)\psi_t}$ (\cref{lem:transfer}).

\subsubsection{Obstacle 4: recorded inputs} So far we have considered a query at a new input. An adaptive adversary can also query an input $x$ that is already in the record, and such a query may change the recorded pair or delete it. In the reference experiment the first decompression at $x$ takes the uniform extension $\ket{+_{I,x}}$ back to the base record $\ket I$. It fixes every superposition of extensions whose coefficients sum to zero, which we call \emph{zero-sum} (\cref{def:zerosum}). This describes the first reflection, not the complete query: the complete reference query fixes the uniform extension. To compare the two oracles, we consider these components separately, using the local map at $x$.

Consider a zero-sum superposition first. The cell $K[m]$ is almost unaffected: the path continues at the address $c=a+K[m]$, which must be occupied, and this leaves at most $t+1$ possible values for $K[m]$, so its state is far from uniform (\cref{lem:K}). The cell $F[c]$ needs more care. All $M$ values of this cell are possible, and the answers $y=\omega(c,u)$ that share the address $c$ interfere, so their amplitudes have to be added before a norm is taken. The squared norm of the emptied part is an average over $\omega$ of the squared norms of these sums, one for each address (\cref{lem:gram}). Before conditioning on the tests, the cross terms sum to a nonpositive number: the coefficients sum to zero, and two distinct answers with the same right half never share an address under $D=\phi$. Under $D=\upsilon$ the collision probability is constant for all distinct pairs. The diagonal terms contribute $O(1/\sqrt M)$ to the norm, and the tests, which condition the average over $\omega$, add a term of the order of their cost (\cref{lem:defined}).

For the uniform extension, we need only show that the simulated query almost fixes its image. Decompressing a new input once approximately produces the image of the uniform extension. Decompressing again empties $F[c]$ on the part where both addresses were fresh, up to the small change in $K[m]$. The simulated answer then acts trivially because the path is incomplete. This is the double-decompression argument of \cref{lem:twice}.

\paragraph{Relation to bad events} These estimates play the role that bad events play in other compressed-oracle proofs, with one difference: they are made on images of reference vectors under the comparison maps, and not on the states $\tilde\psi_{D,t}$ of the simulation. This difference is what avoids the failure found in \cite{BCEJ24}, and we return to it at the end of this overview (\cpageref{sec:overview-norms}). In $J_D\ket I$, the function $h$ is uniform and $\omega$ has the distribution $D$, both conditioned on the tests of $I$. We bound the squared norm discarded at each test using these distributions. At a new input there are three such events: the address $m$ is occupied, which is an event for $h$ given the record; the address $c$ is occupied or the answer is illegal, which is an event for the values just written; and the tests of the larger record fail, which is an event for $\omega$ given the tests of the old record. Moreover, the old record can be recovered once the cells written during the current query are erased (\cref{lem:fresh,lem:decode}), so the discarded terms of different records remain orthogonal and their squared norms add (\cref{lem:new}).

Within the step error, the distributions $\phi$ and $\upsilon$ need separate computations in two places only, namely the failure probability of the tests and the sum over a common address. All other estimates are the same for both. The step error of one query, including the switches to and from the local map, is assembled from these cases in \cref{sec:lr4-local}.

\subsubsection{Modifications for $\LR_5$} In the five-round game the adversary may query both the network and its inverse. We define the two distances and the step error as before, with a reference query in each direction. However, the $\rho$-restriction used for $\LR_4$ no longer works: with an inverse query, the adversary can choose a new output whose right half is already recorded. The reference query then has no legal pair to return, and the same restriction on inputs would fail in the same way for forward queries. We therefore treat inputs and outputs alike. We write $\LR_5$ as $\omega\circ\LR_3\circ\pi$, where $\pi$ is the first round and $\omega$ is the last round, and all three round functions of $\LR_3$ are compressed oracles. Here $D$ is the distribution of the pair $(\pi,\omega)$ of outer permutations: when $D=\phi$, they are one-round Feistel permutations with independent uniform round functions, and when $D=\upsilon$, they are independent uniform permutations (\cref{sec:lr5-twirl}).

The $\rho$-restriction for $\LR_5$ must be symmetric in inputs and outputs, and it must allow repeated right halves. We define it through a graph: for a set of pairs, we draw an edge from $x_R$ to $y_R$ for every pair $x\mapsto y$, with separate vertex sets for the input right halves and the output right halves. The set is a record if this graph is a \emph{forest}, i.e., it has no cycle, where two parallel edges count as a cycle (\cref{def:forest}, \cref{fig:forest}). In either direction, every answer whose right half is new on the opposite side is legal, so illegal answers again cost $O(\sqrt{t/M})$ in the step error.

\paragraph{Chains and covers} Since repeated right halves are now allowed, relations that hold with probability $1$ reappear, and the second obstacle takes a different form. We call the three cells used by one evaluation of $\LR_3$ a \emph{chain} (\cref{def:chain5}). After learning a pair $x_i\mapsto y_i$, the adversary can query forward at $x_i+(\delta,0)$ and inversely at $y_i+(\delta,0)$. When $D=\phi$, the tables then contain a complete chain that belongs to none of the three recorded pairs, for every choice of the outer round functions. Tests cannot exclude such chains, so we exempt them from the tests (\cref{def:lr5-tests}).

For the bridge condition we do not need every chain in the tables to belong to a recorded pair. It suffices that the occupied cells can be divided into chains, one for each recorded pair, in exactly one way; we call such a division a \emph{cover} (\cref{def:cover}). An exempt chain arises only when a pair shares its input right half with a second pair and its output right half with a third, and this is where we use the forest restriction a second time. A forest has an edge with an endpoint of degree one. At that endpoint the pair cannot be exchanged with another pair, the middle round then determines the rest of its chain, and removing this chain leaves a smaller forest, to which the same argument applies (\cref{lem:cover}).

Thus, the cover is unique for every record, $J_D$ preserves norms on all records within the size bound for either $D$ (\cref{lem:lr5-iso}), and the bridge condition holds without a filter. As a result, the third obstacle does not arise for $\LR_5$: no part of the reference state is removed, and there is no local map. The fourth obstacle is treated as for $\LR_4$, with three cells in place of two (\cref{sec:lr5-est}). Inverse queries do not need a separate estimate, since a symmetry that exchanges inputs and outputs maps them to forward queries (\cref{lem:flipJ}).

\subsubsection{The two bounds} Recall that each distance is at most the sum of its step errors. For $\LR_4$, the step error of query $t+1$ consists of three kinds of terms: $O((t+1)^2/\sqrt M)$ for the tests of obstacle 2, which also determine the precision reached in obstacle 4; $O(\sqrt{t/M})$ for occupied cells and illegal answers; and $O(t^{3/2}/\sqrt M)$ for the removed part and the switches of map in obstacle 3. In total, the step error is at most $63(t+1)^2/\sqrt M$ (\cref{prop:step}). So, both distances are at most $63q^3/\sqrt M$ after $q$ queries, and the advantage is at most four times this bound, which gives \cref{thm:main} (\cref{sec:lr4-proof}). The cubic dependence on $q$ thus comes from the number of comparisons in the tests, which we have not tried to reduce.

For $\LR_5$, a new edge adds $O(t^2)$ test conditions, so the tests cost $O((t+1)/\sqrt M)$ per query, and no other term is larger. The step error is at most $52(t+1)/\sqrt M$ in either direction (\cref{lem:fivequery}), and so both distances are at most $26q(q+1)/\sqrt M$ after $q$ queries. Since both maps preserve norms, the advantage is at most the sum of the two distances, which gives \cref{thm:five} (\cref{sec:lr5-proof}).

\subsubsection{Avoiding the trivialisation of the norm}\label{sec:overview-norms} We now explain why the failure found in \cite{BCEJ24} does not occur in our proofs. We first restate that failure in the terms of this overview. The argument of \cite{HI19} compresses every round function, so that $h$ also has a table, and it keeps no record. It calls the contents of the tables bad if two inputs of the third round function can coincide. The tables do not indicate which entries belong together, so this condition has to be stated for every match of an entry of $K$ with an entry of $F$, i.e., for the candidates: the tables are bad if a column of the candidate matrix contains two different left halves of queried inputs. A column contains only one correct candidate. So, the bad event is that a wrong candidate equals the left half of a queried input.

Now consider a query at an input $(a_0,r_0)$ whose left half $a_0$ has not been queried before. The query samples the value $h(a_0)$, and the tables become bad if $a_0$ equals a wrong candidate of the tables before the query. This event does not depend on the sampled value $h(a_0)$. It depends on $a_0$, which the adversary chooses, and on the entries written by earlier queries. Hence, the fraction of the sampled values that lead to bad tables is not small in general, and for some contents of the tables it equals $1$. The bound on the norm of the bad component is then a constant, which \cite{BCEJ24} call the \emph{trivialisation of the norm}. They attribute it to the fact that the oracle sees only the tables and not the queries of the adversary, and they recover a bound for non-adaptive adversaries, whose queries can all be written down before the first of them is answered.

The same event occurs in our proof. The tests require that no wrong candidate $\theta_{ij}$ is the left half of a recorded input, and the local map at $x=(a_0,r_0)$ adds the requirement that no wrong candidate equals $a_0$ (\cref{def:lr4-tests}). We show that the terms that fail this additional requirement have norm $O(t/\sqrt M)$ at query $t+1$ (\cref{lem:transfer}). Three properties of the proof make this bound possible, and we describe them in turn.

First fix the query input $x$ and a record $I$ in the expansion of $E\psi_t$. It is the filtered state $\Bmap_D\psi_t=J_D E\psi_t$ that occurs in the four-round comparison. The record specifies which entries go together, so the event in question is $a_0=a_i+c_i+c_j$ for some $i\ne j$. Fixing a basis label in a calculation does not measure the adversary's input. Nor is $I$ a transcript of all earlier queries: entries may have been erased.

Second, we estimate this event over $\omega$, not over $h(a_0)$. Before conditioning on the tests of $I$, the sum $c_i+c_j$ under $D=\phi$ is uniform: it equals $y_{i,L}+y_{j,L}+G(y_{i,R})+G(y_{j,R})$ and the two right keys are distinct. Under $D=\upsilon$, fixing one inner image leaves at most $M$ suitable choices out of $M^2-1$ for the other. Conditioning on the old tests can at most double these probabilities by \cref{lem:tests}. Thus the probability for each fixed candidate is $O(1/M)$, even though the conditioned sum need not be uniform. There are at most $t(t-1)$ wrong candidates.

Third, we must pass from a probability for each record to a norm bound for a superposition. For fixed Fourier labels, the records kept by the filter can be recovered from the tables, so distinct records have orthogonal images in this calculation. We then add squared norms over the orthogonal Fourier components and query inputs (\cref{lem:iso,lem:transfer}). This gives the $O(t/\sqrt M)$ cost of the extra test. The separate cost of changing the filter is bounded by \cref{lem:progress}. If $a_0$ is already active, the old tests already exclude wrong candidates equal to it. Equalities forced by the inputs, such as $\theta_{ij}=\theta_{ji}$ within a class, are not counted as failures.

Finally, the simulated query acts unitarily on the difference $\tilde\psi_{D,t}-\Bmap_D\psi_t$, whose norm is $\Delta_D(t)$. We need no bound on the probability of the event in the actual simulation state. For $\LR_5$ the argument is the same, with the pair $(\pi,\omega)$ of outer permutations in place of $\omega$ and with forest records. There, the relations that hold with probability $1$ are the chains that the tests exempt, and the unique cover takes the place of multiplicities and frequencies. So, in both proofs an event is charged to the values sampled in the current query only when it depends on them, and every other event is charged to $h$ or to the outer permutations, whose distribution within a term is known.

\subsection{Related work}\label{sec:related}

Carolan~\cite{Car25} introduced compressed permutation oracles and gave a proof of adaptive qSPRP security for seven Feistel rounds up to about $2^{b/6}$ queries. We follow his approach of comparing a database of permutation queries with the databases of the individual round functions. In the five-round proof we retain his three middle rounds but use only one round on each side. In the four-round proof we compress just two functions. The restrictions we place on the permutation database differ in the two proofs.

Earlier quantum proofs involving random permutations, such as the post-quantum analysis of the Even--Mansour cipher by Alagic et al.\ \cite{ABKM22}, used techniques other than compressed oracles. Unruh \cite{Unr23} worked towards a compressed oracle for permutations, and Majenz et al.\ \cite{MMW24} gave permutation superposition oracles for query lower bounds. Ma and Huang \cite{MH25} introduced path recording for random unitaries, and Foxman et al.\ \cite{FLMNW26} extended lazy sampling and path recording to any group. Carolan and Majenz \cite{CM26} and Kim \cite{Kim26} improved the soundness of compressed permutation oracles to the tight threshold of about $\sqrt N$ queries. These results concern a single random permutation, and we do not invoke their soundness bounds. Instead we compare each of the two experiments directly with the same auxiliary oracle.

Among other Feistel results, Bhaumik and Huang \cite{BH26} showed that a two-round \emph{tweakable} Feistel network is a quantum strong PRP; its round functions are indexed by a tweak, so the result does not bear on the number of rounds needed without tweaks. Huang et al.\ \cite{HHMRS26} used Feistel networks to transfer results from the quantum random oracle model to the quantum random permutation model. Basak et al.\ \cite{BBCJ25} studied key-alternating Feistel ciphers, in which each round applies a public function to the sum of one half and a secret round key, against adversaries that make classical queries to the cipher and quantum queries to the public function; they proved that three rounds are a PRP and four rounds an SPRP. Shiba and Iwata \cite{SI26} studied tweakable key-alternating Feistel ciphers in the same model, in the multi-key setting.

\subsection{Organisation}

\Cref{sec:prelim} gives the notation and the oracle model, and \cref{sec:results} states the results. The two proofs can then be read independently: \cref{sec:lr4} proves \cref{thm:main}, and \cref{sec:lr5} proves \cref{thm:five}. Each of these two sections contains the definitions, the lemmas from which the theorem follows, a sketch of the proof of each lemma, and the derivation of the theorem from the lemmas. \Cref{sec:conclusions} discusses the query bounds and open problems. After the references, an index of notation and a glossary of terms list the symbols and terms with the places of their definitions. The appendices contain the background on quantum information and compressed oracles, with the proofs of the lemmas of \cref{sec:qtools} (\cref{app:background}); the complete proofs of the lemmas of \cref{sec:lr4,sec:lr5} (\cref{app:lr4,app:lr5}); the proofs of the keyed corollaries (\cref{app:qprf}); and the numerical evaluations behind the constants (\cref{app:constants}).

\section{Preliminaries}\label{sec:prelim}

This section fixes the notation, the two networks, the oracle model with its advantages, and the facts from quantum information that both proofs use. The standard material behind these facts, with the proofs of the lemmas, is in \cref{app:background}.

\subsection{Notation}\label{sec:notation}

Let $b\ge1$, $\D:=\FF_2^b$, $M:=2^b=|\D|$ and $N:=M^2$. We write $+$ for bitwise XOR, on $\D$ and coordinatewise on $\D^2$. A point of $\D^2$ is written $x=(x_L,x_R)$, with left half $x_L$ and right half $x_R$; we often write $x=(a,r)$ with $a=x_L$ and $r=x_R$. For a set $S$ of points, $S_R:=\{x_R:x\in S\}$ is the set of their right halves. Inner products of bit strings are taken modulo $2$. The falling factorial is $\ff Ms:=M(M-1)\cdots(M-s+1)$.

\begin{definition}\label{def:database}
A \emph{database} is a partial function, which we identify with the set of its pairs $(x,y)$. We write $\dom(I)$ and $\im(I)$ for the domain and image of a database $I$ and $|I|$ for its size; $I[x\mapsto y]$ is the database that agrees with $I$ away from $x$ and maps $x$ to $y$, and $I^{-1}$ is the inverse of an injective database.
\end{definition}

For a probability distribution $D$ on a finite set, $D(\omega)$ is the probability of $\omega$. For an event $W$ with $\Pr_D[W]>0$, $D\mid W$ is $D$ conditioned on $W$, with $\Pr[\omega\mid W]=D(\omega)\ind_W(\omega)/\Pr_D[W]$, where $\ind_W$ is the indicator of $W$. We often bound a conditional probability by an unconditional one, through the \emph{transfer inequality}
\begin{equation}\label{eq:transfer}
\Pr_D[E\mid W]=\frac{\Pr_D[E\cap W]}{\Pr_D[W]}\le\frac{\Pr_D[E]}{\Pr_D[W]}.
\end{equation}

\Needspace{8\baselineskip}
\subsection{Feistel networks}\label{sec:feistel}

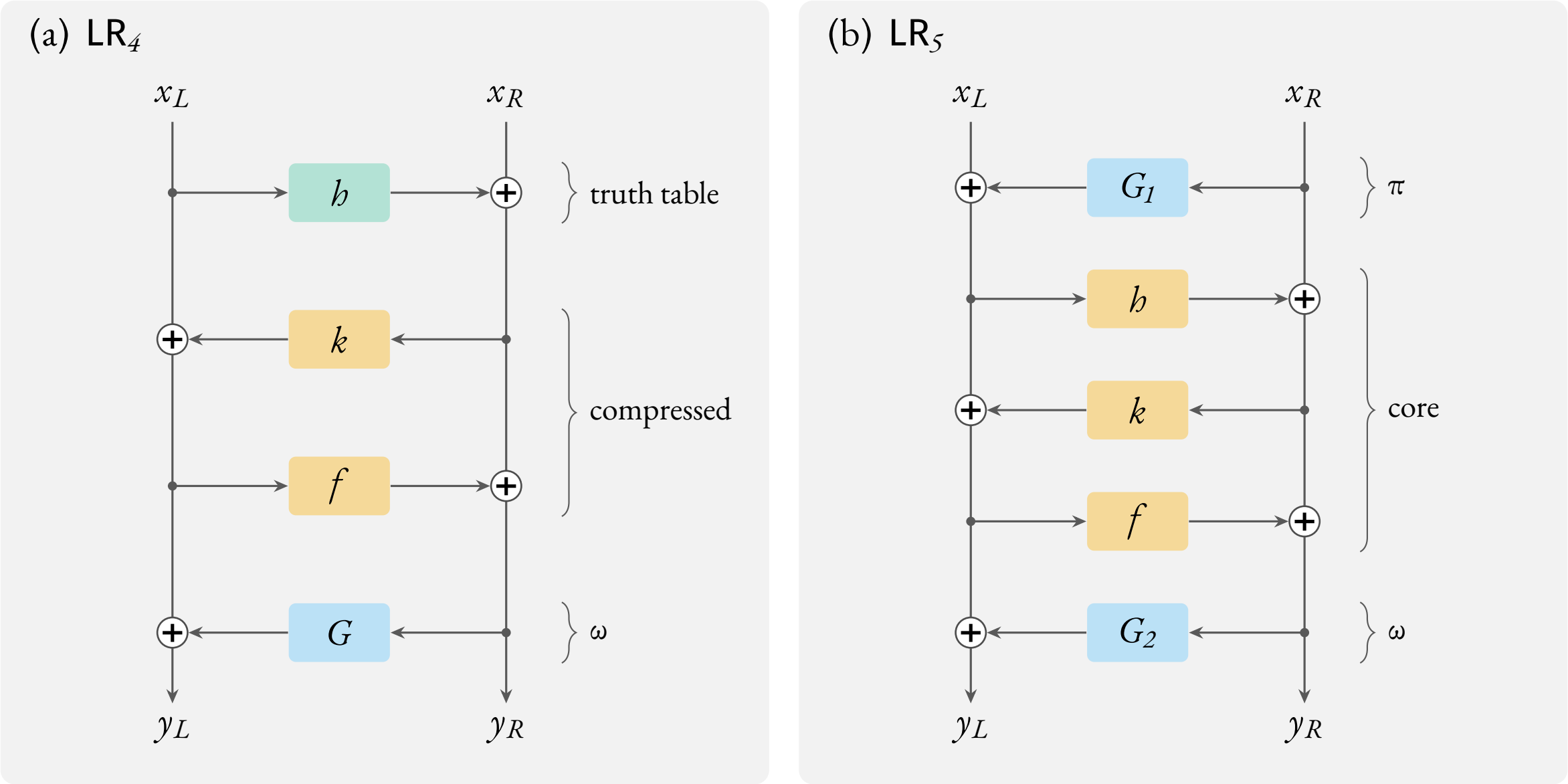
\begin{figure}[t]
\centering
\begin{tikzpicture}[
    font=\small,
    >={Stealth[length=4pt,width=3.4pt]},
    wire/.style={->,draw=black!65,line width=0.6pt},
    dot/.style={circle,fill=black!65,inner sep=0pt,minimum size=2.6pt},
    rd/.style={rounded corners=2pt,minimum width=10mm,minimum height=5.8mm,inner sep=1pt},
    tw/.style={rd,fill=OIskyblue!40},
    co/.style={rd,fill=OIorange!40},
    tt/.style={rd,fill=OIgreen!30},
    add/.style={circle,draw=black!70,fill=white,line width=0.5pt,minimum size=2.7mm,inner sep=0pt},
    title/.style={anchor=west,font=\normalsize},
    panel/.style={fill=black!5,rounded corners=4pt},
    brace/.style={decorate,decoration={brace,amplitude=4pt},draw=black!65},
    blab/.style={font=\footnotesize,anchor=west},
  ]
\path[use as bounding box] (0,0.9) rectangle (\linewidth,-6.85);
\newcommand{\plus}{\small$\boldsymbol{+}$}
\newcommand{\panel}[1]{\fill[panel] (0,0.9) rectangle (7.6,-6.85);
  \node[title] at (0.15,0.55) {#1};}
\newcommand{\rr}[3]{\node[#2] (b) at (3.35,#1) {$#3$};
  \node[add] (a) at (5.0,#1) {\plus};
  \draw[wire] (1.7,#1) -- (b.west);
  \draw[wire] (b.east) -- (a.west);
  \node[dot] at (1.7,#1) {};}
\newcommand{\rl}[3]{\node[#2] (b) at (3.35,#1) {$#3$};
  \node[add] (a) at (1.7,#1) {\plus};
  \draw[wire] (5.0,#1) -- (b.east);
  \draw[wire] (b.west) -- (a.east);
  \node[dot] at (5.0,#1) {};}
\newcommand{\halves}[1]{\node at (1.7,-0.05) {$x_L$}; \node at (5.0,-0.05) {$x_R$};
  \draw[wire] (1.7,-0.3) -- (1.7,#1);
  \draw[wire] (5.0,-0.3) -- (5.0,#1);
  \node[anchor=north] at (1.7,#1) {$y_L$}; \node[anchor=north] at (5.0,#1) {$y_R$};}
\begin{scope}
  \panel{(a)\ \ $\LR_4$}
  \halves{-6.05}
  \rr{-1.0}{tt}{h}
  \rl{-2.45}{co}{k}
  \rr{-3.9}{co}{f}
  \rl{-5.35}{tw}{G}
  \draw[brace] (5.55,-0.7) -- (5.55,-1.3) node[midway,blab,xshift=4pt] {truth table};
  \draw[brace] (5.55,-2.15) -- (5.55,-4.2) node[midway,blab,xshift=4pt] {compressed};
  \draw[brace] (5.55,-5.05) -- (5.55,-5.65) node[midway,blab,xshift=4pt] {$\omega$};
\end{scope}
\begin{scope}[xshift={\linewidth-7.6cm}]
  \panel{(b)\ \ $\LR_5$}
  \halves{-6.05}
  \rl{-0.95}{tw}{G_1}
  \rr{-2.05}{co}{h}
  \rl{-3.15}{co}{k}
  \rr{-4.25}{co}{f}
  \rl{-5.35}{tw}{G_2}
  \draw[brace] (5.55,-0.65) -- (5.55,-1.25) node[midway,blab,xshift=4pt] {$\pi$};
  \draw[brace] (5.55,-1.75) -- (5.55,-4.55) node[midway,blab,xshift=4pt] {core};
  \draw[brace] (5.55,-5.05) -- (5.55,-5.65) node[midway,blab,xshift=4pt] {$\omega$};
\end{scope}
\end{tikzpicture}
\caption{The networks of~\eqref{eq:lr}, with $y=\LR_r(x)$. A round $\RoundRight_g$ adds $g$ of the left half to the right half, and $\RoundLeft_g$ the reverse. (a) Four rounds: a register holds the truth table of the first round function $h$ (green), $k$ and $f$ are compressed (orange), and the last round is the permutation $\omega$ of \cref{sec:lr4-paths} (blue). (b) Five rounds: the three core rounds are compressed, and the outer rounds form the pair $(\pi,\omega)$ of \cref{sec:lr5-twirl}.}\label{fig:feistel}
\end{figure}

For a function $g:\D\to\D$ define two round maps. The arrow points to the half that changes:
\[
\RoundRight_g(a,r):=(a,r+g(a)),\qquad \RoundLeft_g(a,r):=(a+g(r),r).
\]
$\RoundRight_g$ changes the right half using the left half, and $\RoundLeft_g$ changes the left half using the right half. Applying either map twice gives the identity, since $g$ is evaluated on the half that does not change; so both are involutions. For independent uniform functions $h,k,f,G,G_1,G_2:\D\to\D$ we set
\begin{equation}\label{eq:lr}
\LR_4:=\RoundLeft_G\circ \RoundRight_f\circ \RoundLeft_k\circ \RoundRight_h,\qquad
\LR_5:=\RoundLeft_{G_2}\circ \RoundRight_f\circ \RoundLeft_k\circ \RoundRight_h\circ \RoundLeft_{G_1}.
\end{equation}
In \cref{fig:feistel} the colours indicate how we represent the round functions in the proofs. In $\LR_4$ we compress only $k$ and $f$. The function $h$ is not compressed: a register holds its whole truth table, in superposition over all functions (\cref{sec:qtools}). The last round is the permutation $\omega$ of \cref{sec:lr4-paths}, held in a register in the same way. In $\LR_5$ we compress the three middle functions and write $\pi,\omega$ for the first and last rounds (\cref{sec:lr5-twirl}).

The convention of the introduction, $(L,R)\mapsto(R,L+ f(R))$, is $\sw\circ \RoundLeft_f$ with the swap $\sw(a,r):=(r,a)$. Since $\sw\circ \RoundLeft_f\circ\sw=\RoundRight_f$, inserting $\sw\circ\sw=\Id$ between consecutive rounds shows that an $r$-round network in that convention equals the corresponding network of~\eqref{eq:lr} up to a swap of halves on the input side, on the output side, or both. A swap is a fixed $\FF_2$-linear map, which an adversary can apply to its own query registers. The advantage is therefore the same in both conventions (\cref{lem:relabel}).

\Needspace{10\baselineskip}
\subsection{Oracles, adversaries and advantages}\label{sec:model}

We use the standard formalism of quantum computation \cite{NC10}; \cref{app:background} recalls what we need.

\paragraph{Oracles} For a permutation $P$ of $\D^2$, the \emph{forward oracle} is the unitary $O_P$ on an input register $\reg X$ and a response register $\reg Y$, both holding points of $\D^2$, and the \emph{bidirectional oracle} $O^\pm_P$ acts in addition on a direction qubit $\reg B$:
\[
O_P\ket{x,z}:=\ket{x,z+P(x)},\qquad
O^\pm_P\ket{d,x,z}:=\ket{d,x,z+P^{(d)}(x)},\quad P^{(0)}:=P,\ P^{(1)}:=P^{-1}.
\]
Both permute the computational basis and are involutions. By linearity, a query on a superposition $\sum_x\alpha_x\ket x\ket z$ gives $\sum_x\alpha_x\ket x\ket{z+P(x)}$, and the direction qubit may itself be in superposition. In the forward model the adversary does not receive $O_{P^{-1}}$, and neither model supplies an in-place permutation gate.

\paragraph{Adversaries} A $q$-query adversary $\Ac$ is given by a finite-dimensional Hilbert space $\Hc_A$, its workspace, which contains the query registers; by unitaries $A_0,\dots,A_q$ on $\Hc_A$; and by a final two-outcome measurement. It starts in $A_0\ket0$, applies the oracle, then $A_1$, the oracle, and so on, and ends with $A_q$ and the measurement. Between two calls, the query registers may be in any state, entangled with each other and with the rest of the workspace. Separate forward and inverse oracles, or directions chosen classically, are special cases of the bidirectional oracle with the same number of queries: the adversary prepares $\reg B$ in a basis state.

\begin{definition}\label{def:adv}
Let $\Pi$ be a random permutation of $\D^2$ and let $P$ be uniform on all permutations of $\D^2$, each drawn once per experiment. For a forward adversary $\Ac$ and a bidirectional adversary $\Ac$, respectively, the \emph{advantages} are
\[
\Adv_\Pi(\Ac):=\bigl|\Pr[\Ac^{O_\Pi}=1]-\Pr[\Ac^{O_P}=1]\bigr|,\qquad
\Adv^\pm_\Pi(\Ac):=\bigl|\Pr[\Ac^{O^\pm_\Pi}=1]-\Pr[\Ac^{O^\pm_P}=1]\bigr|,
\]
where $\Ac^O=1$ is the event that the final measurement returns $1$. A random permutation is a \emph{quantum PRP} (qPRP) if $\Adv_\Pi$ is small for every adversary with a bounded number of queries, and a \emph{quantum strong PRP} (qSPRP) if $\Adv^\pm_\Pi$ is.
\end{definition}

In both worlds the forward and inverse answers come from the same permutation. The model covers adversaries that measure or use randomness between queries: by the principle of deferred measurement \cite{NC10}, such an adversary can keep its measurement outcomes and random bits in coherent registers and control its later operations on them, without changing its output distribution or its number of queries. We therefore assume that the final measurement is the only one, given by an effect $\Gamma$ on $\Hc_A$ with $0\le\Gamma\le1$, so that the adversary outputs $1$ with probability $\bra\Psi(\Gamma\otimes1)\ket\Psi$ in its final state $\Psi$, joint with any environment.

\begin{remark}\label{rem:inplace}
An \emph{in-place} oracle maps $\ket x\mapsto\ket{\varphi(x)}$, and its inverse maps $\ket y\mapsto\ket{\varphi^{-1}(y)}$. Each in-place call can be implemented with two calls to $O^\pm_\varphi$ and an auxiliary register that starts and ends in $\ket0$:
\[
\ket{x}\ket0\ \xrightarrow{\ O^\pm_\varphi,\ d=0\ }\ \ket x\ket{\varphi(x)}\ \xrightarrow{\ \text{swap}\ }\ \ket{\varphi(x)}\ket x\ \xrightarrow{\ O^\pm_\varphi,\ d=1\ }\ \ket{\varphi(x)}\ket{x+\varphi^{-1}(\varphi(x))}=\ket{\varphi(x)}\ket0 .
\]
The inverse call uses the directions in the opposite order, and a call whose direction is held in a qubit chooses the order controlled on that qubit. The maps are linear, so the simulation is exact on superpositions entangled with the rest of the workspace. Hence a $q$-query in-place adversary gives a $2q$-query bidirectional adversary with the same output distribution.
\end{remark}

An adversary that makes \emph{at most} $q$ queries need not make all of them: whether it queries at a given step may be controlled by a qubit of its workspace, and this qubit may be in superposition. The proofs are simpler when the oracle is applied exactly $q$ times. The following lemma provides this for every oracle that we use, by replacing a controlled query with an ordinary one. Let $\ket{+_{\D^2}}:=N^{-1/2}\sum_{z\in\D^2}\ket z$ be the uniform superposition of responses.

\begin{lemma}\label{lem:padding}
Let $O$ be a unitary on $\reg X\otimes\reg Y\otimes\Hc_E$, for some environment $\Hc_E$, such that $O(\ket x\ket{+_{\D^2}}\otimes w)=\ket x\ket{+_{\D^2}}\otimes w$ for every $x$ and every $w\in\Hc_E$. Let $\reg H$ be a qubit of the workspace, where the value $1$ means that no query is to be made. Swapping $\reg Y$ with a fresh register in $\ket{+_{\D^2}}$ controlled on $\reg H=1$, applying $O$, and swapping back implements the controlled operator $\ket0\bra0_{\reg H}\otimes O+\ket1\bra1_{\reg H}\otimes 1$, and returns the fresh register to $\ket{+_{\D^2}}$. The forward and bidirectional oracles, and every reference and simulated query below, satisfy the hypothesis.
\end{lemma}

\begin{proof}
It suffices to consider the two basis states of $\reg H$. If $\reg H$ holds $0$, nothing is swapped, and $O$ acts. If $\reg H$ holds $1$, the response register holds $\ket{+_{\D^2}}$ when $O$ acts, $O$ fixes it together with the environment, and the second swap restores the original response and the fresh register. For an oracle that adds a value $\varphi(x)$ to $\reg Y$, the uniform superposition is fixed because $z\mapsto z+\varphi(x)$ permutes $\D^2$, with phase $+1$. The reference and simulated queries of \cref{sec:lr4-sim,sec:lr5-real} have the form $C\,P\,C$ or $V^\dagger A\,V$, where $C,V$ are unitaries on the environment that do not act on $\reg Y$, and $P,A$ add an answer to $\reg Y$ on some basis states of the environment and act as the identity on the others. On $\ket{+_{\D^2}}$ in $\reg Y$, $P$ and $A$ act as the identity, so the whole query does.
\end{proof}

So we may assume that every adversary makes exactly $q$ calls, which we call \emph{query slots}, in every experiment.

\subsection{Tools from quantum information}\label{sec:qtools}

This subsection states the facts we use; \cref{app:background} explains them and proves the lemmas.

\begin{definition}\label{def:register}
A \emph{register} is a finite-dimensional complex Hilbert space with a fixed orthonormal basis, its \emph{computational basis}.
\end{definition}

All Hilbert spaces are finite dimensional, and a register holding a classical label has those labels as an orthonormal basis. We write vectors in the composite space $\Hc_A\otimes\Hc$ in the form
\[
\ket\psi=\sum_z\ket{\beta_z}\otimes\ket z,\qquad \ket{\beta_z}\in\Hc_A,
\]
where $\{\ket z:z\in\mathcal Z\}$ is the computational basis of $\Hc$. The coefficient $\ket{\beta_z}=(1\otimes\bra z)\ket\psi$ is a vector which need not have norm one. When there is no possibility of confusion we often omit the ket delimiters on workspace vectors and write $\beta_z$ for $\ket{\beta_z}$ and $\psi$ for $\ket\psi$. The space $\Hc_A$ will always be the adversary's workspace, including its response register, and $\beta_z$ is the adversary's part of the component of $\psi$ in which the second register holds $z$. Inner products are linear in the second argument, and
\begin{equation}\label{eq:pythag}
\norm{\psi}^2=\sum_z\norm{\beta_z}^2,\qquad
\Bigl\langle\sum_z\beta_z\otimes\ket z,\ \sum_z\gamma_z\otimes\ket z\Bigr\rangle=\sum_z\langle\beta_z,\gamma_z\rangle .
\end{equation}
In particular, vectors supported on disjoint sets of basis states are orthogonal. The squared norm of a sum of pairwise orthogonal vectors is the sum of the squared norms; we refer to this as orthogonality. An operator $O$ on $\Hc$ acts on $\Hc_A\otimes\Hc$ as $1\otimes O$, which we still write $O$. Operators act as the identity on registers that they do not mention. Norms of vectors are Euclidean, and the norm of an operator on a subspace is its largest value $\norm{Ov}$ over unit vectors $v$ of that subspace.

\begin{definition}\label{def:involution}
An operator $R$ with $R=R^\dagger$ and $R^2=1$ is a \emph{Hermitian involution}; it is unitary and equal to its own inverse. Let $\reg W$ be a register with computational basis $\{\ket w:w\in\mathcal W\}$. An operator of the form $O=\sum_w\ket w\bra w\otimes O_w$, which applies $O_w$ to the other registers when $\reg W$ holds $w$, is \emph{controlled} by $\reg W$, and $O_w$ is its \emph{block} at $w$.
\end{definition}

We use the following two lemmas. The first lemma builds the reflections used throughout. The second reduces every one-query estimate to a single, fixed query point: no sum over query points is paid in an operator-norm bound that is uniform in the point.

\begin{lemma}\label{lem:reflect}
Let $a,c$ be orthonormal vectors in a space $S$ and put $R:=1-\ket a\bra a-\ket c\bra c+\ket a\bra c+\ket c\bra a$. Then $R$ is a Hermitian involution, $R\ket a=\ket c$, $R\ket c=\ket a$, and $R$ fixes every vector of $S$ orthogonal to both $a$ and $c$.
\end{lemma}

\begin{lemma}\label{lem:block}
Let $O=\sum_w\ket w\bra w\otimes O_w$ and $\Psi=\sum_w\ket w\otimes\Psi_w$. Then $\norm{O\Psi}^2=\sum_w\norm{O_w\Psi_w}^2$. In particular, if $\norm{O_w\Psi_w}\le c\norm{\Psi_w}$ for every $w$, then $\norm{O\Psi}\le c\norm\Psi$. If every $O_w$ is unitary, so is $O$.
\end{lemma}

\paragraph{Purification} When the oracle is random, the adversary's final state is a random pure state. A random oracle can be replaced by a quantum register, the \emph{purification register}, that holds it in superposition: if the oracle is $O_{\varphi_g}$ with probability $p(g)$, run the adversary on $\sum_g\sqrt{p(g)}\,A_0\ket0\otimes\ket g$, and implement each call by the controlled operator $\sum_gO_{\varphi_g}\otimes\ket g\bra g$. The adversary's output probability in this purified experiment equals its output probability in the random-oracle experiment (\cref{app:bg-purif}). Also, an isometry on the purification register alone does not change the output probability (\cref{fact:local}). The last step of both proofs converts a bound on a distance between two vectors into a bound on the difference of the output probabilities.

\begin{lemma}\label{lem:gap}
Let $0\le\Gamma\le1$ be an operator on $\Hc_A$, and let $u,v\in\Hc_A\otimes\Hc$.
\begin{enumerate}[label=(\alph*)]
\item If $\norm u,\norm v\le1$, then $\bigl|\bra u(\Gamma\otimes1)\ket u-\bra v(\Gamma\otimes1)\ket v\bigr|\le2\norm{u-v}$.
\item If $\norm u=\norm v=1$, then $\bigl|\bra u(\Gamma\otimes1)\ket u-\bra v(\Gamma\otimes1)\ket v\bigr|\le\norm{u-v}$.
\end{enumerate}
\end{lemma}

\subsection{Compressing one cell}\label{sec:cells}

Zhandry's compressed oracle \cite{Zha19} records a random function lazily; \cref{app:bg-compressed} explains how it works. We need only its basic step. Purify a uniform function $g:\D\to\D$ as above; each entry $g(a)$ is then a register in the state $\ket+:=M^{-1/2}\sum_{z\in\D}\ket z$ until it is queried. The compressed view relabels this state as a new basis symbol $\bot$, read as ``absent''.

\begin{definition}\label{def:cells}
A \emph{table} is a register with one \emph{cell} for each point of $\D$, each cell with the basis $\{\ket\bot\}\cup\{\ket z:z\in\D\}$. A cell is \emph{occupied} if it holds a value $z\in\D$. On a cell, $T$ is the reflection that exchanges $\ket\bot$ and $\ket+$ (\cref{lem:reflect} with $a=\ket\bot$, $c=\ket+$):
\[
T:=1-\ket\bot\bra\bot-\ket+\bra+ +\ket\bot\bra+ +\ket+\bra\bot .
\]
\end{definition}

$T$ is a Hermitian involution. Since $\braket{+}{z}=M^{-1/2}$ and $\braket{\bot}{z}=0$ for $z\in\D$,
\begin{equation}\label{eq:T}
(T-1)\ket z=M^{-1/2}\bigl(\ket\bot-\ket+\bigr)\qquad(z\in\D).
\end{equation}
So $T$ moves an occupied value by a vector of norm $\sqrt{2/M}$, and this vector does not depend on the value. Applying $T$ to every cell of a table gives a Hermitian involution, which maps $\ket+^{\otimes M}$, the uniform superposition of all truth tables, to the empty table $\ket\bot^{\otimes M}$.

The next lemma makes~\eqref{eq:T} quantitative for a superposition. The simulated queries apply $T$ to a cell selected by other registers. We call these registers the \emph{controls} of the selected reflection.

\begin{definition}\label{def:selector}
A \emph{selected reflection} $V_*$ applies $T$ to a cell of a table whose address is a function of registers other than that cell, and acts as the identity when that function is undefined. For a vector $v$ supported on basis states in which the selected cell is occupied, the \emph{group} of a basis state consists of the values of the controls and of all table data except the value of the selected cell, retaining its address.
\end{definition}

\begin{lemma}\label{lem:cell}
Let $V_*$ be a selected reflection whose controls are not modified by $V_*$, and let $v$ be supported on basis states in which the selected cell is occupied. Write $v_{g,z}$ for the coefficient of the basis state with group $g$ and value $z$ in the selected cell. Then
\begin{equation}\label{eq:cell}
\norm{(V_*-1)v}^2=\frac2M\sum_g\Bigl\|\sum_z v_{g,z}\Bigr\|^2.
\end{equation}
If each group has at most $n$ values $z$ with $v_{g,z}\ne0$, then $\norm{(V_*-1)v}\le\sqrt{2n/M}\,\norm v$.
\end{lemma}

\begin{proof}
On a basis state, $V_*$ applies $T$ to one occupied cell, so by~\eqref{eq:T},
\[
(V_*-1)v=M^{-1/2}\sum_g\Bigl(\sum_z v_{g,z}\Bigr)\otimes\ket{g}\otimes\bigl(\ket\bot-\ket+\bigr)_{\rm sel},
\]
where $\ket g$ lists the controls and all other table data, and the last factor is the state of the selected cell. The difference vector is the same for every value $z$, which is why the coefficients of one group add before the norm is taken. Two different groups give orthogonal terms: either a retained label differs, or the selected address differs, and a different address requires different unchanged controls. The common factor $\ket\bot-\ket+$ has squared norm $2$, and orthogonality gives~\eqref{eq:cell}. For the last statement, the Cauchy--Schwarz inequality gives $\norm{\sum_zv_{g,z}}^2\le n\sum_z\norm{v_{g,z}}^2$ in each group.
\end{proof}

The bound by the number of values is the one we use when a cell value is constrained by the other cells, and~\eqref{eq:cell} itself is used for the last cell of a path, whose value can range over all of $\D$.

\subsection{Quantum-secure pseudorandom functions}\label{sec:qprf-def}

The keyed corollaries use the following notion.

\begin{definition}\label{def:qprf}
A \emph{keyed function family} is a map $F:\mathcal K\times\D\to\D$ with a finite key set $\mathcal K$; we write $F_\kappa:=F(\kappa,\cdot)$. For a function $g:\D\to\D$ let $O_g\ket{u,w}:=\ket{u,w+g(u)}$. The \emph{qPRF advantage} of a quantum adversary $\mathcal B$ is
\[
\Adv^{\mathrm{qprf}}_F(\mathcal B):=\bigl|\Pr[\mathcal B^{O_{F_\kappa}}=1]-\Pr[\mathcal B^{O_g}=1]\bigr|,
\]
for $\kappa$ uniform on $\mathcal K$ and $g$ uniform among all functions $\D\to\D$, and $\Adv^{\mathrm{qprf}}_F(T_{\mathcal B},q')$ is its maximum over adversaries $\mathcal B$ that run in time $T_{\mathcal B}$ and make $q'$ queries. $F$ is a \emph{quantum-secure PRF} (qPRF) if this is small for efficient adversaries \cite{Zha12}. For $r\in\{4,5\}$, $\LR_r[F]$ is the network $\LR_r$ of~\eqref{eq:lr} with its $r$ round functions replaced by $F_{\kappa_1},\dots,F_{\kappa_r}$, in evaluation order, for independent uniform keys $\kappa_1,\dots,\kappa_r$.
\end{definition}

\section{Main results}\label{sec:results}

We prove the following two theorems. Throughout, the round functions are independent, uniformly random, secret functions on $b$-bit strings, $M:=2^b$ and $N:=M^2$; \cref{sec:feistel} fixes the networks $\LR_4$ and $\LR_5$, and \cref{def:adv} the advantages.

\begin{theorem}\label{thm:main}
For every quantum adversary $\Ac$ that makes at most $q$ adaptive forward superposition queries,
\[
\Adv_{\LR_4}(\Ac)\le\frac{1000\,(q+1)^3}{2^{b/2}}.
\]
When $M\ge10^6(q+1)^6$, we get the slightly stronger bound $252\,q^3/2^{b/2}$.
\end{theorem}

\begin{theorem}\label{thm:five}
For every quantum adversary $\Ac$ that makes at most $q$ queries to the bidirectional oracle, where the direction of each query is held in a qubit that may be in superposition and entangled with the rest of the adversary's state,
\[
\Adv^{\pm}_{\LR_5}(\Ac)\le\frac{104\,q^2}{2^{b/2}}.
\]
\end{theorem}

The first bound is below $1$ for $q+1<2^{b/6}/10=N^{1/12}/10$, and the second for $q<2^{b/4}/\sqrt{104}=N^{1/8}/\sqrt{104}$. \Cref{tab:landscape} compares them with the known results; there, ``two-sided'' means forward and inverse queries. Both theorems concern the standard oracle that adds the answer into an output register (\cref{sec:model}), on the full block domain.

\begin{table}[t]
\centering
\begin{tabular}{@{}llll@{}}
\toprule
Rounds & Queries & Status & Reference\\
\midrule
$3$ & forward & broken with $O(b)$ queries & \cite{KM10}\\
$4$ & forward & non-adaptive security & \cite{HI19,BCEJ24}\\
$4$ & forward & secure up to about $2^{b/6}$ adaptive queries & \cref{thm:main}\\
$4$ & forward & distinguished with $O(2^{b/3})$ queries & \cite{HI19}\\
$4$ & two-sided & broken with $O(b)$ queries & \cite{IHMSI19}\\
$5$ & forward & distinguished with $O(2^{2b/3})$ queries & \cite{CPT22}\\
$5$ & two-sided & secure up to about $2^{b/4}$ queries & \cref{thm:five}\\
$7$ & two-sided & secure up to about $2^{b/6}$ queries & \cite{Car25}\\
\bottomrule
\end{tabular}
\caption{Security of the Luby--Rackoff construction against quantum superposition queries.}\label{tab:landscape}
\end{table}

\paragraph{Minimum round counts} Security persists when independent outer rounds are added. An adversary against the longer network can be simulated by an adversary against the shorter one that samples the extra round functions itself and evaluates them coherently before and after each query; with inverse access, it evaluates them in the opposite order. Since composing a uniform permutation with independent permutations gives a uniform permutation, the ideal worlds agree. For the same reason, a distinguisher for an extended network gives one for its core, so the known distinguishers also exclude fewer rounds. Together with \cite{KM10,IHMSI19}, \cref{thm:main,thm:five} therefore determine the minimum number of rounds for security against polynomially many queries: four for forward queries and five for two-sided queries. The bounds themselves also hold for more rounds; in particular, \cref{thm:five} gives the bound $104\,q^2/2^{b/2}$ for seven rounds.

\paragraph{Keyed constructions} For round functions taken from a qPRF, the following corollaries give the computational statements; \cref{def:qprf} defines the qPRF advantage, and \cref{app:qprf} proves both corollaries.

\begin{corollary}\label{cor:lr4-prf}
Let $F$ be a keyed function family on $b$-bit strings, and let $\LR_4[F]$ be $\LR_4$ with its four round functions replaced by instances of $F$ under independent uniform keys. For every quantum adversary $\Ac$ that runs in time $T_\Ac$ and makes at most $q$ adaptive forward superposition queries,
\[
\Adv_{\LR_4[F]}(\Ac)\le\frac{1000\,(q+1)^3}{2^{b/2}}+4\,\Adv^{\mathrm{qprf}}_F(T_{\mathcal B},2q),\qquad T_{\mathcal B}=T_\Ac+O(q\,T_F+q^2\,T_b),
\]
where $T_F$ is the time to evaluate $F$ and $T_b$ the time of an operation in $\FF_{2^b}$.
\end{corollary}

\begin{corollary}\label{cor:lr5-prf}
With $F$, $T_F$ and $T_b$ as in \cref{cor:lr4-prf}, and $\LR_5[F]$ defined in the same way, every quantum adversary $\Ac$ that runs in time $T_\Ac$ and makes at most $q$ queries to the bidirectional oracle, with directions as in \cref{thm:five}, satisfies
\[
\Adv^{\pm}_{\LR_5[F]}(\Ac)\le\frac{104\,q^2}{2^{b/2}}+5\,\Adv^{\mathrm{qprf}}_F(T_{\mathcal B},4q),\qquad T_{\mathcal B}=T_\Ac+O(q\,T_F+q^2\,T_b).
\]
\end{corollary}

Through \cref{cor:lr4-prf,cor:lr5-prf}, the networks give a qPRP with four and a qSPRP with five qPRF calls per evaluation, against seven for the network of \cite{Car25}; the five-round bound also holds for more queries, about $2^{b/4}$ rather than $2^{b/6}$. Zhandry's quantum strong PRP \cite{Zha16} is also built from a qPRF, but through card shuffles of the whole domain, whose number of calls grows with the domain size; the two-round construction of \cite{BH26} makes a fixed number of calls, but to a quantum strong PRP on half the domain as well as to a PRF.

\paragraph{Scope and tightness} The main results are information-theoretic, since the round functions are assumed to be uniformly random and independent, and the adversary has no query access to them. \cref{cor:lr4-prf,cor:lr5-prf} give the computational versions, when the round functions are a qPRF with independent secret keys. An in-place query $\ket x\mapsto\ket{\varphi(x)}$ can be implemented exactly with two bidirectional queries and an auxiliary register (\cref{rem:inplace}), so \cref{thm:five} also bounds the advantage of $q$ in-place queries to five rounds, forward or inverse, by $104(2q)^2/2^{b/2}=416\,q^2/2^{b/2}$. This simulation uses inverse queries, so \cref{thm:main} does not cover in-place queries to four rounds. We do not know whether the bounds are tight in $q$. The number of queries of a distinguisher is at most its total cost, so explicit attacks also bound the number of queries. The non-adaptive quantum chosen-plaintext attack of Chartouny et al.\ \cite{CPT22} on five rounds, which uses forward superposition queries, has quantum complexity $\Theta(2^{2b/3})$, so security of five rounds ends somewhere between about $2^{b/4}$ and about $2^{2b/3}$ queries. For four rounds, Hosoyamada and Iwata \cite{HI19} gave a quantum chosen-plaintext distinguisher with $O(2^{b/3})$ forward queries, so security of four rounds against forward queries ends somewhere between about $2^{b/6}$ and about $2^{b/3}$ queries.

\section{Proof for four rounds}\label{sec:lr4}

This section proves \cref{thm:main}. It contains every definition and every statement on which the proof of the theorem rests, and a sketch of the proof of each lemma; the complete proofs of the lemmas are in \cref{app:lr4}. The theorem is derived from the lemmas in \cref{sec:lr4-proof}. We use the names and the notation of the overview (\cref{sec:overview}), and we define each of them again where it is first needed, so that this section can be read on its own.

\subsection{Structure of the proof}\label{sec:lr4-structure}

We write $\LR_4$ as $\omega\circ\LR_3$, where $\LR_3$ consists of the first three rounds and the \emph{outer permutation} $\omega$ is the last round. We write $D$ for the distribution of $\omega$, which is either the one-round Feistel distribution $\phi$ or the uniform distribution $\upsilon$. The proof involves three experiments. In \emph{simulation $D$}, the oracle evaluates $\omega\circ\LR_3$ with $\omega$ drawn from $D$ and with compressed tables for the second and third round functions; it gives the adversary exactly the view of $\LR_4$ when $D=\phi$, and of a uniform permutation when $D=\upsilon$ (\cref{sec:lr4-sim}). In the \emph{reference experiment}, which we denote by $\rho$, the oracle keeps a single database $I$ of input--output pairs and does not depend on $D$ (\cref{sec:lr4-ref}). We write $\tilde\psi_{D,t}$ and $\psi_t$ for the states of simulation $D$ and of experiment $\rho$ after $t$ queries. Our aim is to show that, for either $D$, the state $\tilde\psi_{D,t}$ stays close to the image of $\psi_t$ under a linear map. The two views are then close to a common quantity, hence to each other (\cref{fig:architecture}a).

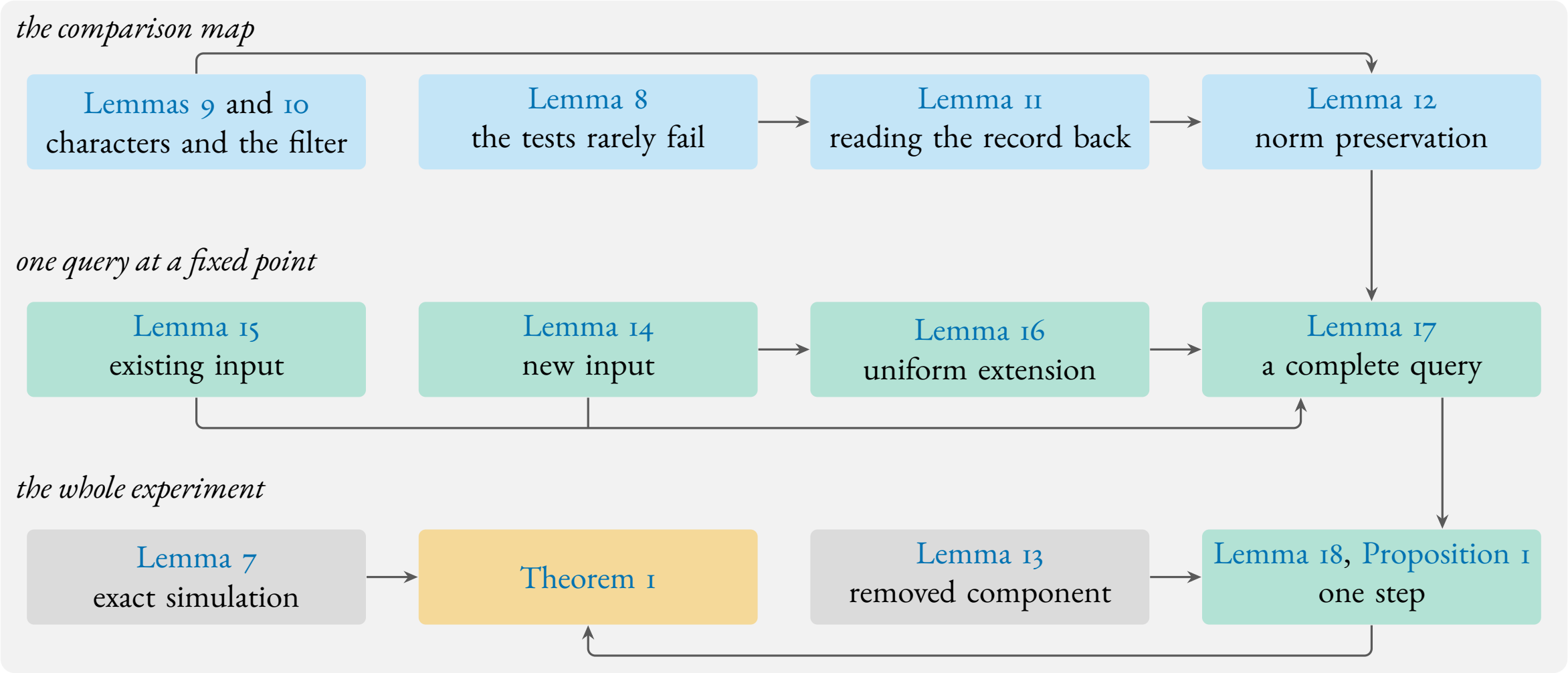
\begin{figure}[t]
\centering
\begin{tikzpicture}[
    font=\footnotesize,
    >={Stealth[length=4pt,width=3.4pt]},
    use/.style={->,draw=black!65,line width=0.6pt,rounded corners=2pt},
    rd/.style={rounded corners=2pt,minimum height=9.4mm,inner sep=2.5pt,
      align=center,text width=0.205\linewidth},
    mp/.style={rd,fill=OIskyblue!35},
    qy/.style={rd,fill=OIgreen!30},
    ex/.style={rd,fill=black!14},
    th/.style={rd,fill=OIorange!40},
    panel/.style={fill=black!5,rounded corners=4pt},
    lab/.style={font=\footnotesize\itshape,anchor=west,inner sep=0pt},
  ]
\path[use as bounding box] (0,1.15) rectangle (\linewidth,-5.5);
\fill[panel] (0,1.15) rectangle (\linewidth,-5.5);
\def\xa{0.125\linewidth}\def\xb{0.375\linewidth}
\def\xc{0.625\linewidth}\def\xd{0.875\linewidth}
\def\ya{-0.05}\def\yb{-2.3}\def\yc{-4.55}
\node[lab] at (0.15,0.85) {the comparison map};
\node[mp] (a1) at (\xa,\ya) {\cref{lem:characters,lem:enlarged}\\characters and the filter};
\node[mp] (a2) at (\xb,\ya) {\cref{lem:tests}\\the tests rarely fail};
\node[mp] (a3) at (\xc,\ya) {\cref{lem:decode}\\reading the record back};
\node[mp] (a4) at (\xd,\ya) {\cref{lem:iso}\\norm preservation};
\draw[use] (a2) -- (a3);
\draw[use] (a3) -- (a4);
\draw[use] (a1.north) -- ++(0,0.2) -| (a4.north);
\node[lab] at (0.15,-1.45) {one query at a fixed point};
\node[qy] (b1) at (\xa,\yb) {\cref{lem:defined}\\existing input};
\node[qy] (b2) at (\xb,\yb) {\cref{lem:new}\\new input};
\node[qy] (b3) at (\xc,\yb) {\cref{lem:twice}\\uniform extension};
\node[qy] (b4) at (\xd,\yb) {\cref{lem:one}\\a complete query};
\draw[use] (b2) -- (b3);
\draw[use] (b3) -- (b4);
\draw[use] (b1.south) -- ++(0,-0.3) -| ([xshift=-7mm]b4.south);
\draw[draw=black!65,line width=0.6pt] (b2.south) -- ++(0,-0.3);
\draw[use] (a4) -- (b4);
\node[lab] at (0.15,-3.7) {the whole experiment};
\node[ex] (c1) at (\xa,\yc) {\cref{lem:exact}\\exact simulation};
\node[th] (c2) at (\xb,\yc) {\cref{thm:main}};
\node[ex] (c3) at (\xc,\yc) {\cref{lem:progress}\\removed component};
\node[qy] (c4) at (\xd,\yc) {\cref{lem:controlled}, \cref{prop:step}\\one step};
\draw[use] (c1) -- (c2);
\draw[use] (c3) -- (c4);
\draw[use] ([xshift=7mm]b4.south) -- ([xshift=7mm]c4.north);
\draw[use] (c4.south) -- ++(0,-0.3) -| (c2.south);
\end{tikzpicture}
\caption{The lemmas of the four-round proof. An arrow means that a statement is used in the proof of the next one. The first row shows that the comparison map $J$ preserves norms on the range of the filter $E$. The second row compares one simulated query with one reference query on a single enlarged space. The third row recombines the character spaces and changes from the local to the global map (\cref{lem:transfer}, not shown, which uses \cref{lem:iso}), bounds the component that the filter removes, and sums over the queries.}\label{fig:roadmap4}
\end{figure}

The linear map is the \emph{comparison map} $J$. It sends a database $I$ to a superposition of states of simulation $D$ in which the two compressed tables contain the entries that the pairs of $I$ require (\cref{sec:lr4-decode}). The argument has four steps, which are shown in \cref{fig:roadmap4}.
\begin{enumerate}
\item Simulation $D$ is exact (\cref{lem:exact}).
\item The comparison map preserves norms on the range of a projector $E$, called the \emph{filter}, because there the database $I$ can be recovered from the tables (\cref{lem:tests,lem:characters,lem:enlarged,lem:decode,lem:iso}). After $t$ queries, the component of $\psi_t$ outside that range has norm at most $t^2\sqrt{2/M}$ (\cref{lem:progress}).
\item One simulated query applied after the comparison map is close to the comparison map applied after one reference query; the norm of the difference on $\psi_t$ is the \emph{step error}. We bound it separately for the three kinds of vector in a sector (\cref{lem:new,lem:defined,lem:twice}), then for a whole query at a fixed input (\cref{lem:one}), and finally for a controlled query on the state $\psi_t$ (\cref{lem:controlled,lem:transfer}, \cref{prop:step}).
\item The step errors of the $q$ queries add up, and a comparison of norms turns the distance between the states into a bound on the advantage (\cref{sec:lr4-proof}).
\end{enumerate}

\paragraph{Range} For $q=0$ the two views coincide, and when $M<10^6(q+1)^6$ the bound $1000(q+1)^3/\sqrt M$ of \cref{thm:main} exceeds $1$. So, throughout this section and \cref{app:lr4} we assume
\begin{equation}\label{eq:range}
q\ge1,\qquad M\ge10^6(q+1)^6 .
\end{equation}
For $1\le n\le q+1$ we put
\begin{equation}\label{eq:en}
e_n:=\frac{n^2}{\sqrt M}.
\end{equation}
In the estimates below, $n$ is an upper bound on the size of a database after a query has added one pair to it, and~\eqref{eq:range} gives $e_n\le10^{-3}$ (item~\ref{num:lr4-range} of \cref{app:constants}). The step error of query $t+1$ is of order $e_{t+1}$. So, the cubic dependence on $q$ in \cref{thm:main} comes from summing these step errors over the $q$ queries.

\subsection{Paths, records and the reference experiment}\label{sec:lr4-paths}\label{sec:lr4-ref}

We write the first three rounds as $\LR_3:=\RoundRight_f\circ \RoundLeft_k\circ \RoundRight_h$, so the oracle is $\omega\circ\LR_3$. The round functions $h,k,f$ are independent and uniform, and the outer permutation $\omega$ is drawn from $D$ independently of them. When $D=\phi$, we have $\omega=\RoundLeft_G$ for a uniform function $G$; this is the Feistel experiment. When $D=\upsilon$, $\omega$ is a uniform permutation of $\D^2$; this is the ideal experiment. For an input $x=(a,r)$ and an output $y=\omega(c,u)$, the first three rounds compute
\begin{equation}\label{eq:path}
m=r+h(a),\qquad c=a+k(m),\qquad u=m+f(c),
\end{equation}
i.e., the round $\RoundRight_h$ maps $(a,r)$ to $(a,m)$, then $\RoundLeft_k$ maps $(a,m)$ to $(c,m)$, and $\RoundRight_f$ maps $(c,m)$ to $(c,u)$.

\begin{definition}\label{def:path}
For an input $x=(a,r)$ and an outer permutation $\omega$, the \emph{path} of $x$ consists of the values $m$, $c$, $u$ of~\eqref{eq:path}; $m$ is its \emph{middle}. The entries of the two middle tables that the path uses are
\[
K[m]=a+c,\qquad F[c]=m+u .
\]
The \emph{class} $a$ of a set of input--output pairs consists of all its pairs whose input has left half $a$, and the \emph{size} of the class is the number of these pairs. Thus $(a,r)$ and $(a,r')$ use the same value of $h$ even when $r\ne r'$.
\end{definition}

A class can have any size, because the adversary may query many inputs with the same left half. The simulations compress only $k$ and $f$, with respective tables $K$ and $F$; two registers hold the whole truth tables of $h$ and $\omega$ (\cref{fig:feistel}a). When $D=\upsilon$, the whole composition $\omega\circ\LR_3$ is a uniform permutation (\cref{lem:uniformouter} in \cref{app:lr4-oracles}).

The oracle of experiment $\rho$ keeps a database of input--output pairs, and we restrict the databases that it may hold; we call this the \emph{$\rho$-restriction}. For $\LR_4$, the $\rho$-restriction is that the right halves of the outputs are pairwise distinct. The reason is the following. When $D=\phi$, the address $c_i$ of a pair with output $y_i$ is $y_{i,L}+G(y_{i,R})$, where $y_{i,L}$ and $y_{i,R}$ denote the left and right halves of $y_i$. If the right halves $y_{i,R}$ are distinct, then for fixed outputs these $c_i$ are independent and uniform, which our estimates need (\cref{lem:tests}). The $\rho$-restriction applies to the database of experiment $\rho$ only; the answers of the Feistel network and of the random permutation are not restricted.

\begin{definition}\label{def:record}
A \emph{record} is a database $I$ from $\D^2$ to $\D^2$ that satisfies the $\rho$-restriction, i.e., the right halves of its outputs are pairwise distinct; in particular it is injective. For a record $I$ and a point $x\notin\dom(I)$, put
\[
Y_{I,x}:=\bigl\{y\in\D^2:\ y_R\notin\im(I)_R\bigr\},\qquad I_{x\mapsto y}:=I[x\mapsto y],\qquad d_{I,x}:=|Y_{I,x}|=M(M-|I|).
\]
An answer $y$ is \emph{$(I,x)$-legal} if $y\in Y_{I,x}$, and the database $I_{x\mapsto y}$ is then called an \emph{extension} of $I$ at $x$. We just say `legal' when $(I,x)$ is clear from the context. At a fixed input $x$, group together the records that agree after deleting the pair at $x$, if present. The \emph{sector} with base $I$ at $x$ is the span of $\ket I$ and of the $\ket{I_{x\mapsto y}}$ for $y\in Y_{I,x}$, and the \emph{uniform extension} of $I$ at $x$ is
\begin{equation}\label{eq:plus}
\ket{+_{I,x}}:=d_{I,x}^{-1/2}\sum_{y\in Y_{I,x}}\ket{I_{x\mapsto y}}.
\end{equation}
\end{definition}

For four rounds, the set $Y_{I,x}$ and its size $d_{I,x}$ are the same for every $x\notin\dom(I)$; we keep the index $x$ because their five-round counterparts depend on it (\cref{def:forest}). The extension $I_{x\mapsto y}$ and the uniform extension $\ket{+_{I,x}}$ do depend on $x$. The formula for $d_{I,x}$ holds because $I$ uses exactly $|I|$ right halves, and each of the other $M-|I|$ right halves has $M$ left halves. If $y\in Y_{I,x}$, then $I_{x\mapsto y}$ is again a record, and $y\notin\im(I)$. So, the $(I,x)$-legal answers are exactly the answers $y$ for which the enlarged database $I_{x\mapsto y}$ is a record.

\begin{definition}\label{def:lr4-ref}
The \emph{record register} has the records as an orthonormal basis; the oracle that holds it is the \emph{auxiliary oracle}. For a point $x$, let $C_x$ act on each sector at $x$ as the reflection of \cref{lem:reflect} that exchanges $\ket I$ and $\ket{+_{I,x}}$, and as the identity if $d_{I,x}=0$. Let $L_x$ add $I(x)$ to the response register on a record $I$ with $x\in\dom(I)$, and act as the identity on a record with $x\notin\dom(I)$. The \emph{reference query} (the query to the auxiliary oracle) at $x$ is
\[
\Orb_x:=C_xL_xC_x,
\]
and $\Orb:=\sum_x\ket x\bra x\otimes\Orb_x$ is the controlled reference query. The \emph{reference experiment}, or \emph{experiment $\rho$}, starts in $\psi_0:=A_0\ket0\otimes\ket\emptyset$ and alternates the adversary's unitaries with $\Orb$; $\psi_t$ is its state after $t$ query slots, or after any adversary gates before the next slot.
\end{definition}

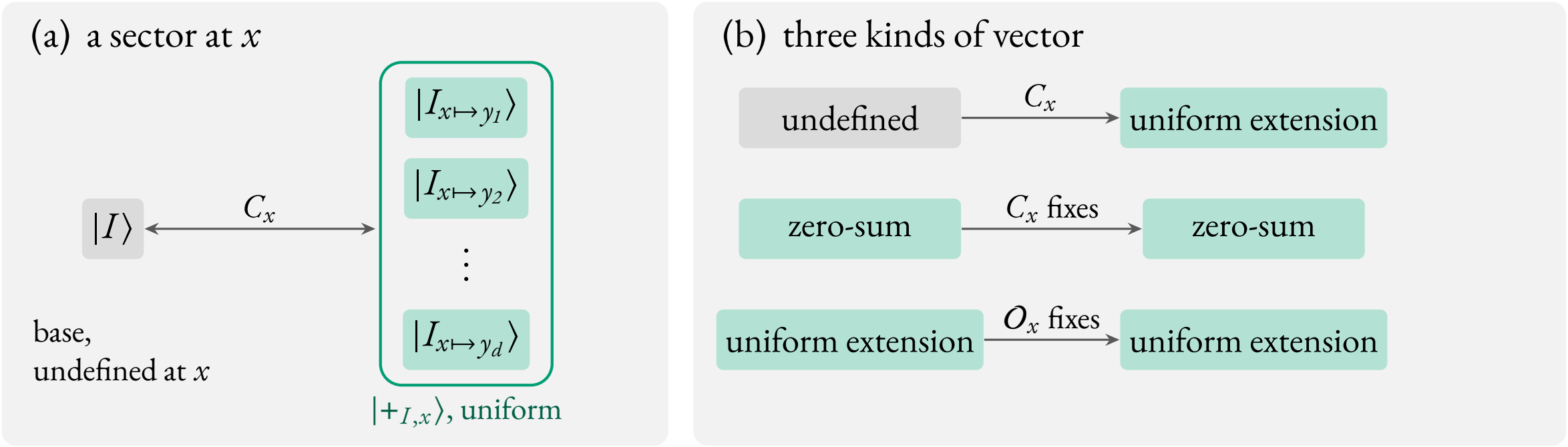
\begin{figure}[t]
\centering
\begin{tikzpicture}[
    font=\small,
    >={Stealth[length=4pt,width=3.4pt]},
    wire/.style={->,draw=black!65,line width=0.6pt},
    both/.style={<->,draw=black!65,line width=0.6pt},
    rd/.style={rounded corners=2pt,minimum height=6mm,inner sep=2.5pt},
    base/.style={rd,fill=black!14},
    ext/.style={rd,fill=OIgreen!30,minimum width=10mm},
    title/.style={anchor=west,font=\normalsize},
    panel/.style={fill=black!5,rounded corners=4pt},
    lab/.style={font=\footnotesize,inner sep=1.5pt},
  ]
\path[use as bounding box] (0,0.9) rectangle (\linewidth,-3.5);
\newcommand{\panel}[2]{\fill[panel] (0,0.9) rectangle (#1,-3.5);
  \node[title] at (0.15,0.55) {#2};}
\begin{scope}
  \panel{6.6}{(a)\ \ a sector at $x$}
  \node[base] (I) at (1.1,-1.35) {$\ket I$};
  \node[ext] (y1) at (4.6,-0.15) {$\ket{I_{x\mapsto y_1}}$};
  \node[ext] (y2) at (4.6,-0.95) {$\ket{I_{x\mapsto y_2}}$};
  \node at (4.6,-1.6) {$\vdots$};
  \node[ext] (yd) at (4.6,-2.45) {$\ket{I_{x\mapsto y_d}}$};
  \draw[draw=OIgreen,line width=0.8pt,rounded corners=6pt] (3.75,0.3) rectangle (5.45,-2.9);
  \node[lab,anchor=north,OIgreen!60!black] at (4.6,-2.95) {$\ket{+_{I,x}}$, uniform};
  \draw[both] (I.east) -- (3.7,-1.35) node[midway,lab,above] {$C_x$};
  \node[lab,align=left,anchor=west] at (0.25,-2.55) {base,\\undefined at $x$};
\end{scope}
\begin{scope}[xshift=6.85cm]
  \panel{\linewidth-6.85cm}{(b)\ \ three kinds of vector}
  \node[base,minimum width=22mm] (u1) at (1.55,-0.25) {undefined};
  \node[ext,minimum width=22mm] (u2) at (5.55,-0.25) {uniform extension};
  \draw[wire] (u1) -- (u2) node[midway,lab,above] {$C_x$};
  \node[ext,minimum width=22mm] (z1) at (1.55,-1.35) {zero-sum};
  \node[ext,minimum width=22mm] (z2) at (5.55,-1.35) {zero-sum};
  \draw[wire] (z1) -- (z2) node[midway,lab,above] {$C_x$ fixes};
  \node[ext,minimum width=22mm] (p1) at (1.55,-2.45) {uniform extension};
  \node[ext,minimum width=22mm] (p2) at (5.55,-2.45) {uniform extension};
  \draw[wire] (p1) -- (p2) node[midway,lab,above] {$\Orb_x$ fixes};
\end{scope}
\end{tikzpicture}
\caption{(a) A sector of the auxiliary oracle at the query point $x$ (\cref{def:record}): the base record $I$, with $x\notin\dom(I)$, and its $d_{I,x}$ legal extensions. The reflection $C_x$ exchanges $\ket I$ with the uniform superposition $\ket{+_{I,x}}$ of the extensions. (b) The action on the three kinds of vector in a sector (\cref{def:zerosum,lem:sector}). Every vector in a sector is a sum of one vector of each kind, and \cref{lem:one,lem:fivequery} compare the simulated and reference queries on each kind separately.}\label{fig:sector}
\end{figure}

Thus, a reference query at $x$ acts in three steps. If there is no pair at $x$, the first step adds a pair $x\mapsto y$ in uniform superposition over the legal answers $y$. The second step, $L_x$, answers the query from the record. The third step applies $C_x$ again; this deletes the pair at $x$ from the component of the state along the uniform extension, and keeps it in the components orthogonal to both $\ket I$ and $\ket{+_{I,x}}$. Three kinds of vector in a sector behave differently under this query, and the one-query comparison of \cref{sec:lr4-local} treats them separately (\cref{fig:sector}). We name them in the following definition.

\begin{definition}\label{def:zerosum}
Fix $x$. A reference vector is \emph{undefined} at $x$ if it is supported on records with $x\notin\dom(I)$, and \emph{defined} at $x$ otherwise. A defined vector $\sum_I\sum_{y\in Y_{I,x}}\beta_{I,y}\ket{I_{x\mapsto y}}$, with coefficients $\beta_{I,y}$ in the workspace, is \emph{zero-sum} if $\sum_y\beta_{I,y}=0$ for every base $I$. We omit `at $x$' when the query point is clear from the context.
\end{definition}

\begin{lemma}\label{lem:sector}
The sectors at $x$ partition the record basis. The reference query is unitary and changes the record size by at most one. In every sector used through query slot $q$, $d_{I,x}>0$. In such a sector, $C_x$ sends an undefined vector to the uniform extension and fixes every defined zero-sum vector, and $\Orb_x$ fixes the uniform extension.
\end{lemma}

\begin{sketch}{app:lr4-oracles}
Deleting the pair at $x$, if there is one, sends every record to the base of its sector, so the sectors partition the basis; inside a sector the query is a product of two reflections and a permutation of the response basis. A query adds or removes at most the pair at $x$, so after $t$ slots all sizes are at most $t<M$, and $d_{I,x}=M(M-|I|)>0$. The remaining assertions are properties of the reflection that exchanges $\ket I$ and $\ket{+_{I,x}}$ (\cref{lem:reflect}): it fixes every vector orthogonal to both, and a defined vector is orthogonal to $\ket{+_{I,x}}$ exactly when its coefficients sum to zero.
\end{sketch}

The auxiliary oracle need not implement a permutation, and the proof does not use such a property. What the proof uses is that experiment $\rho$ is the same unitary process in the comparison with simulation $\phi$ and in the comparison with simulation $\upsilon$ (\cref{sec:lr4-hybrid}). So, every statement about the reference state $\psi_t$, such as \cref{lem:progress}, is proved once and serves both comparisons.

\subsection{The two simulations}\label{sec:lr4-sim}\label{sec:lr4-real}

Simulation $D$ keeps $h$ and $\omega$ in ordinary registers, and $k$ and $f$ in the compressed tables $K$ and $F$ (\cref{def:cells}). Recall that $T$ is the reflection that exchanges the empty state $\ket\bot$ of a cell with its uniform state $\ket+$. A simulated query at $x$ acts in three steps, like a reference query: it applies $T$ to the two cells on the path of $x$, which decompresses them; it adds the answer to the response register; and it applies $T$ to the two cells again, which compresses them. Throughout, a tilde marks an object of the simulations whose counterpart in experiment $\rho$ is written without the tilde.

\begin{definition}\label{def:lr4-real}
Let $D$ be one of the two distributions $\phi$ and $\upsilon$. The \emph{environment} consists of a register holding the truth table of $h$, a register holding $\omega$, and two tables $K$ and $F$. Its initial state is
\[
\sum_{h,\omega}\sqrt{M^{-M}D(\omega)}\ket{h,\omega}\ket{\emptyset,\emptyset},
\]
with both tables empty. For a query point $x=(a_0,r_0)$, put $m:=r_0+h(a_0)$. Let $V_{K,x}$ apply $T$ to the cell $K[m]$. If $K[m]$ is occupied, let $V_{F,x}$ apply $T$ to the cell $F[c]$ with $c:=a_0+K[m]$, and otherwise let $V_{F,x}$ act as the identity. Put $V_x:=V_{F,x}V_{K,x}$. Let $\tilde L_x$ add $\omega(c,m+F[c])$ to the response register if both selected cells are occupied, and act as the identity otherwise. The \emph{simulated query} and the projector onto complete paths at $x$ are
\begin{equation}\label{eq:real}
\phys_x:=V_x^\dagger\tilde L_xV_x,\qquad Q_x:=\text{projector onto tables in which both selected cells are occupied},
\end{equation}
and $\phys:=\sum_x\ket x\bra x\otimes\phys_x$ is the controlled simulated query. \emph{Simulation $D$} alternates the adversary's unitaries with $\phys$; $\tilde\psi_{D,t}$ is its state at the same points as $\psi_t$. We call it the \emph{Feistel simulation} when $D=\phi$ and the \emph{ideal simulation} when $D=\upsilon$.
\end{definition}

We first check that these operators are unitary. The selector of $V_{K,x}$ reads $x$ and $h$, and the selector of $V_{F,x}$ reads $x$ and the cell $K[m]$, which $V_{F,x}$ does not modify. So, both are selected reflections in the sense of \cref{def:selector}, each is a Hermitian involution on the whole table space, and $V_x$ is unitary. Since $\tilde L_x$ permutes the computational basis, $\phys_x$ is unitary. Moreover $\tilde L_x$ acts as the identity off the range of $Q_x$, so
\begin{equation}\label{eq:Apiece}
\tilde L_x-1=(\tilde L_x-1)Q_x,\qquad\norm{\tilde L_x-1}\le2 .
\end{equation}
The order of the selected reflections is shown in \cref{fig:chain}b. The next lemma says that simulation $D$ gives the adversary exactly the view it has when it queries $\omega\circ\LR_3$.

\begin{lemma}\label{lem:exact}
For each choice of $D$, simulation $D$ gives the adversary the same output probability as the random permutation $\omega\circ\LR_3$ with $h,k,f$ uniform and $\omega\sim D$. For $D=\phi$ this is $\LR_4$, and for $D=\upsilon$ it is a uniform permutation.
\end{lemma}

\begin{sketch}{app:lr4-oracles}
Let $T_{\rm all}$ apply $T$ to every cell of both tables; it maps the uniform superposition of the truth tables $(k,f)$ to the empty tables. On truth tables, $V_x$ cancels the factors of $T_{\rm all}$ at the two cells on the path of $x$, so these cells hold $k(m)$ and $f(c)$, and $\tilde L_x$ adds the value of the network at $x$. Each simulated query is therefore the ordinary query conjugated by $T_{\rm all}$. This unitary acts on the environment only, so it does not change the adversary's output probability.
\end{sketch}

\subsection{Recovering the record: two examples}\label{sec:lr4-obstacles}

The comparison map of \cref{sec:lr4-decode} sends each record to states of the environment in which the tables contain the entries $K[m]=a+c$ and $F[c]=m+u$ on the paths of its pairs. To show that this map preserves norms, we want to recover the record from the environment; this is the second obstacle of the overview. This subsection gives two examples that shape the construction. The first example shows that the two tables alone need not determine the record, and the second shows why $h$ is not compressed.

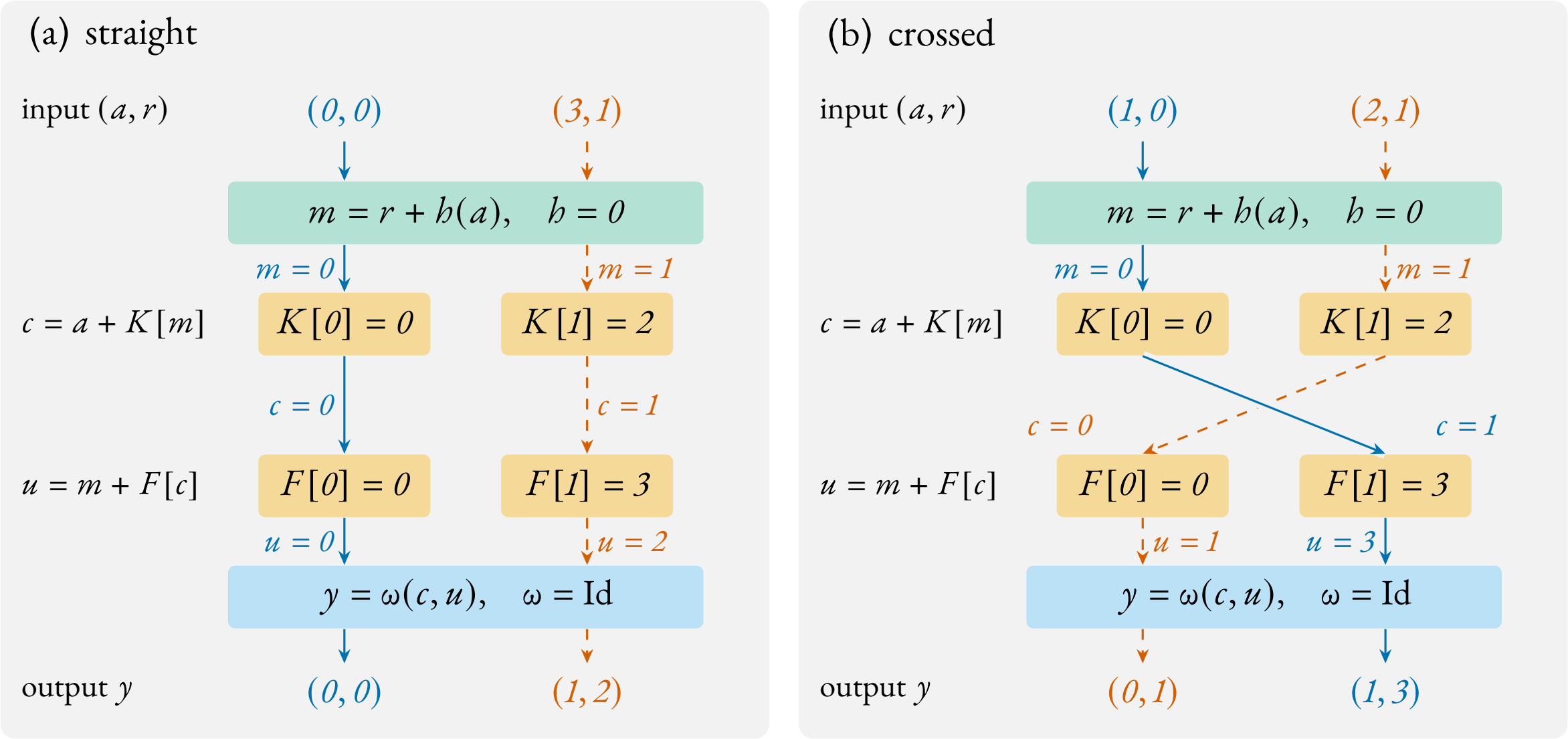
\begin{figure}[tbp]
\centering
\begin{tikzpicture}[
    font=\small,
    >={Stealth[length=4pt,width=3.4pt]},
    rd/.style={rounded corners=2pt,minimum height=6.2mm,inner sep=1pt},
    wide/.style={rd,minimum width=47mm},
    cell/.style={rd,minimum width=17mm,fill=OIorange!40},
    one/.style={->,draw=OIblue,line width=0.6pt},
    two/.style={->,draw=OIvermillion,line width=0.6pt,dashed},
    onet/.style={text=OIblue},
    twot/.style={text=OIvermillion},
    val/.style={font=\footnotesize,inner sep=2.5pt},
    side/.style={font=\footnotesize,anchor=west,inner sep=0pt},
    title/.style={anchor=west,font=\normalsize},
    panel/.style={fill=black!5,rounded corners=4pt},
  ]
\path[use as bounding box] (0,0.9) rectangle (\linewidth,-6.4);
\newcommand{\pairbase}[1]{\fill[panel] (0,0.9) rectangle (7.6,-6.4);
  \node[title] at (0.15,0.55) {#1};
  \node[side] at (0.2,-0.2) {input $(a,r)$};
  \node[side] at (0.2,-2.3) {$c=a+K[m]$};
  \node[side] at (0.2,-3.9) {$u=m+F[c]$};
  \node[side] at (0.2,-5.95) {output $y$};
  \node[wide,fill=OIgreen!30] (h) at (4.6,-1.2) {$m=r+h(a)$,\quad $h=0$};
  \node[cell] (k0) at (3.4,-2.3) {$K[0]=0$};
  \node[cell] (k1) at (5.8,-2.3) {$K[1]=2$};
  \node[cell] (f0) at (3.4,-3.9) {$F[0]=0$};
  \node[cell] (f1) at (5.8,-3.9) {$F[1]=3$};
  \node[wide,fill=OIskyblue!40] (w) at (4.6,-5.0) {$y=\omega(c,u)$,\quad $\omega=\Id$};}
\newcommand{\pairpath}[8]{\node[#1t] (src) at (#2 |- 0,-0.2) {#4};
  \node[#1t] (dst) at (#3 |- 0,-5.95) {#7};
  \draw[#1] (src) -- (src |- h.north);
  \draw[#1] (#2.north |- h.south) -- node[val,#1t,#8] {$m=#5$} (#2.north);
  \draw[#1] (#3.south) -- node[val,#1t,#8] {$u=#6$} (#3.south |- w.north);
  \draw[#1] (#3.south |- w.south) -- (dst);}
\begin{scope}
  \pairbase{(a)\ \ straight}
  \pairpath{one}{k0}{f0}{$(0,0)$}{0}{0}{$(0,0)$}{left}
  \pairpath{two}{k1}{f1}{$(3,1)$}{1}{2}{$(1,2)$}{right}
  \draw[one] (k0.south) -- node[val,onet,left] {$c=0$} (f0.north);
  \draw[two] (k1.south) -- node[val,twot,right] {$c=1$} (f1.north);
\end{scope}
\begin{scope}[xshift={\linewidth-7.6cm}]
  \pairbase{(b)\ \ crossed}
  \pairpath{one}{k0}{f1}{$(1,0)$}{0}{3}{$(1,3)$}{left}
  \pairpath{two}{k1}{f0}{$(2,1)$}{1}{1}{$(0,1)$}{right}
  \draw[two] (k1.south) -- (f0.north);
  \node[val,twot,anchor=east] at (3.0,-3.3) {$c=0$};
  \draw[one,preaction={draw=black!5,line width=3pt,-}] (k0.south) -- (f1.north);
  \node[val,onet,anchor=west] at (6.2,-3.3) {$c=1$};
\end{scope}
\end{tikzpicture}
\caption{Two records with the same tables $K$ and $F$, for $h=0$ and $\omega=\Id$ on two-bit halves written as integers; $+$ is XOR. Each panel shows the four rounds from top to bottom. The two coloured paths are the two evaluations, with the values of $m$, $c$ and $u$ beside them. (a) $K[0]$ is used with $F[0]$ and $K[1]$ with $F[1]$, which gives the record $\{(0,0)\mapsto(0,0),\ (3,1)\mapsto(1,2)\}$. (b) The entries are used crosswise, which gives $\{(1,0)\mapsto(1,3),\ (2,1)\mapsto(0,1)\}$. Both records have distinct output right halves.}\label{fig:pairing}
\end{figure}

\paragraph{An ambiguous pairing} Take $h=0$ and $\omega=\Id$, and use two-bit strings, written as integers. \Cref{fig:pairing} shows two records, one in each panel, and the tables $K$ and $F$ are the same in both panels. To see this, start at the entry $K[0]=0$ and choose an entry of $F$ to lie on the same path. If we choose $F[0]=0$, then $c=0$, so $a=0+0=0$, $r=0$ and $u=0+0=0$. If instead we choose $F[1]=3$, then $c=1$, so $a=0+1=1$, $r=0$ and $u=0+3=3$. In each case there is only one entry of $F$ left for $K[1]$. The two resulting records are different, and both satisfy the $\rho$-restriction. Thus, a basis state of the two tables need not determine the record. In \cref{sec:lr4-decoder} we show what additional information suffices.

\begin{figure}[t]
\centering
\begin{tikzpicture}[
    font=\small,
    >={Stealth[length=4pt,width=3.4pt]},
    wire/.style={->,draw=black!65,line width=0.6pt,rounded corners=3pt},
    line/.style={draw=black!65,line width=0.6pt},
    over/.style={wire,preaction={draw=black!5,line width=3pt,-}},
    dot/.style={circle,fill=black!65,inner sep=0pt,minimum size=2.6pt},
    rd/.style={rounded corners=2pt,minimum height=6mm,inner sep=2.5pt},
    inp/.style={rd,fill=black!14,minimum width=20mm},
    tab/.style={rd,fill=OIgreen!30,minimum width=20mm},
    mid/.style={rd,fill=OIorange!40,minimum width=30mm},
    add/.style={circle,draw=black!70,fill=white,line width=0.5pt,minimum size=2.7mm,inner sep=0pt},
    panel/.style={fill=black!5,rounded corners=4pt},
  ]
\path[use as bounding box] (0,0.35) rectangle (\linewidth,-2.95);
\fill[panel] (0,0.35) rectangle (\linewidth,-2.95);
\newcommand{\plus}{\small$\boldsymbol{+}$}
\node[tab] (h) at (5.4,-2.45) {$h(a)+\delta$};
\draw[line] (h.north) -- (5.4,-0.5);
\foreach \i/\y in {1/-0.15,2/-0.95,3/-1.75}{\node[inp] (r\i) at (2.0,\y) {$r_\i+\delta$};
  \node[add] (a\i) at (7.6,\y) {\plus};
  \node[mid] (m\i) at (11.6,\y) {$m_\i=r_\i+h(a)$};
  \draw[wire] (5.4,\y-0.35) -| (a\i.south);
  \draw[over] (r\i.east) -- (a\i.west);
  \draw[wire] (a\i.east) -- (m\i.west);}
\node[dot] at (5.4,-1.3) {};
\node[dot] at (5.4,-2.1) {};
\end{tikzpicture}
\caption{Three members of one class $a$. Adding $\delta$ to every input right half $r_i$ of the class and to $h(a)$ leaves every middle $m_i$, and hence both middle tables, unchanged (\cref{sec:lr4-obstacles}). The proof therefore keeps the truth table of $h$, on which these shifts act by translation (\cref{def:translations}).}\label{fig:translate}
\end{figure}
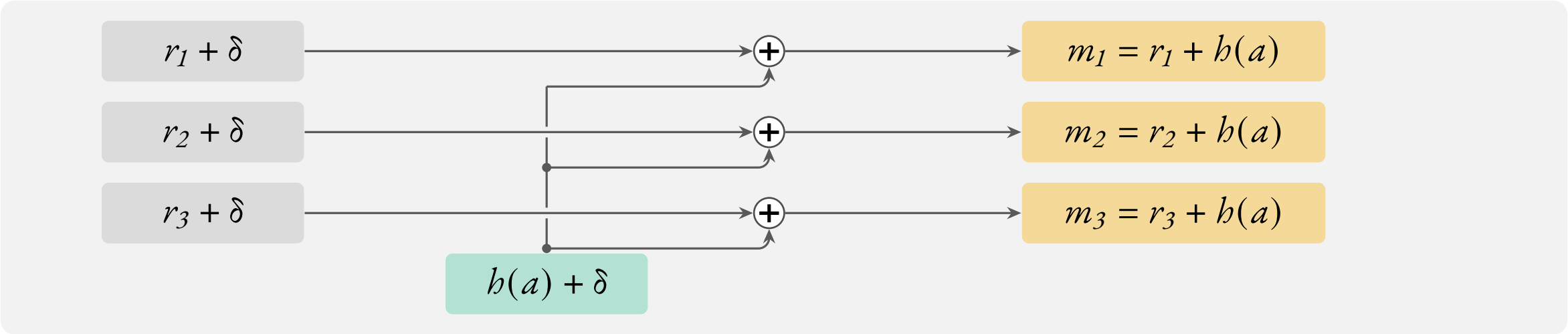

\paragraph{Translation invariance} Suppose that several pairs of a record belong to the same class $a$. Fix a value $\delta$, and add $\delta$ to the input right half $r_i$ of every pair in class $a$ and also to $h(a)$; we call this a \emph{translation} of class $a$. It leaves every middle $m_i=r_i+h(a)$ unchanged (\cref{fig:translate}), so the tables $K$ and $F$ are the same before and after the translation. Now consider a superposition of records with equal amplitudes over all translations of class $a$. If $h(a)$ were stored in an occupied compressed cell, this cell would be in the uniform state $\ket+$, and the reflection $T$ would send it to $\ket\bot$: a change of norm $\sqrt2$. We resolve this by not compressing $h$. A register holds its truth table, and a translation of class $a$ only shifts the value $h(a)$ in that table.

Forward queries alone can produce components that are invariant under translations. Take a fixed class $a$, a uniform input right half $r$, and a response register in the Fourier state whose phase on the output $y$ is $(-1)^{\lambda\cdot y_L}$ for some $\lambda\ne0$. On the empty record, the first two steps of the reference query produce the sum of the extensions $\ket{\{x\mapsto y\}}$ with these signs. The signs sum to zero, so this vector is zero-sum, and the third step fixes it (\cref{app:bg-records}). Projecting the input right half back onto the uniform state then leaves a superposition of nonempty records that is invariant under the translations of class $a$. This outcome has probability only $1/M$, since the records for distinct $r$ are orthogonal. However, it shows that it is not enough to bound the probability of individual recorded values. The proof does not need the invariant components of large classes to be small: it recovers the classes of size at least three from multiplicities (\cref{sec:lr4-decoder}), and it bounds only the invariant components of classes of size one or two (\cref{sec:lr4-marks}).

The proof thus has three ingredients, which correspond to the second and third obstacles of the overview. First, tests on $h$ and $\omega$ identify every class of size at least three, and the frequencies of the translations identify the classes of size one or two that have a nonzero frequency (\cref{sec:lr4-decode,sec:lr4-decoder}). Second, a filter removes the components on which neither method applies, and we bound the removed component by following one or two marked pairs inside each class, also when a query deletes a pair (\cref{sec:lr4-marks}). Third, the class of the current query is exempted from the filter, so that a complete query can be compared without changing the conditions on the other classes (\cref{sec:lr4-local,sec:lr4-hybrid}).

\subsection{The comparison map}\label{sec:lr4-decode}\label{sec:lr4-tests}\label{sec:lr4-J}

We now go in the opposite direction to \cref{fig:pairing}: given a record, we construct the tables that realise its pairs. For fixed $h$ and $\omega$, each pair of the record determines one entry of $K$ and one entry of $F$. These requirements can conflict, for instance if two inputs have the same middle. We resolve this by keeping, in the comparison map $J$, only those $h$ and $\omega$ that pass a list of tests; the tests act in $J$ only, and not in the oracle queried by the adversary. To prove that $J$ preserves norms on the space we need, we show in \cref{sec:lr4-decoder} how to recover the pairs from the tables there.

Fix a record $I=\{(a_i,r_i)\mapsto y_i:1\le i\le s\}$; the order is for indexing only. Its \emph{active classes} form the set $\Cl(I):=\{a_i\}$, and $s_a(I)$ is the size of class $a$. For fixed $h$ and $\omega$ write
\[
(c_i,u_i):=\omega^{-1}(y_i),\qquad m_i:=r_i+h(a_i).
\]
The path of $(a_i,r_i)$ ends in $y_i$ if and only if the tables contain the entries
\begin{equation}\label{eq:plant}
K[m_i]=a_i+c_i,\qquad F[c_i]=m_i+u_i .
\end{equation}
We want the tables to contain exactly these entries for all pairs of $I$, and we call them the \emph{planted entries} of $I$. This needs distinct middles $m_i$ and distinct addresses $c_i$.

To recover the pairs from the planted entries, we must decide which entry of $K$ lies on the same path as which entry of $F$. For this we form the \emph{candidate matrix}. It has a row for every occupied address $m_i$ of $K$ and a column for every occupied address $c_j$ of $F$, and its entry in row $m_i$ and column $c_j$ is $K[m_i]+c_j$; we call this entry a \emph{candidate}. It is the left half that the input would have if $K[m_i]$ and $F[c_j]$ were on the same path. On the diagonal it is $a_i$, which we call a \emph{correct candidate}. Off the diagonal it is a \emph{wrong candidate}, and we write
\[
\theta_{ij}:=a_i+c_i+c_j\quad(i\ne j),\qquad U_{ij}:=\{\theta_{ij},\theta_{ji}\}\quad(i<j).
\]
The \emph{multiplicity} of a value is the number of times it occurs in the candidate matrix.

Our aim is to recognise a correct candidate by its value. So, the tests require that no wrong candidate is equal to the left half of a recorded input. When the query input $(a_0,r_0)$ is fixed, the tests may in addition require that no wrong candidate is equal to $a_0$, even if the record does not yet contain class $a_0$. We write $\Lambda$ for the set of additional values that are excluded in this way, and call it the \emph{exception set}; it is either empty or $\{a_0\}$. Throughout, a plus marks an object that is defined with the exception set $\{a_0\}$, and the same symbol without the plus has the empty exception set.

\begin{definition}\label{def:lr4-tests}
The \emph{test on $h$}, $Z_I$, requires that the middles $m_i$ are distinct. For an \emph{exception set} $\Lambda\in\{\emptyset,\{a_0\}\}$, the \emph{test on $\omega$}, $W_I^\Lambda$, requires:
\begin{enumerate}[label=(\roman*)]
\item the addresses $c_i$ are distinct;
\item $\theta_{ij}\notin\Cl(I)\cup\Lambda$ for all $i\ne j$;
\item the sets $U_{ij}$ are disjoint for different unordered pairs $\{i,j\}$.
\end{enumerate}
We write $W_I:=W_I^\emptyset$ and $\Wp_I:=W_I^{\{a_0\}}$, with $a_0$ the class of the current query.
\end{definition}

The two elements of one set $U_{ij}$ may coincide, and when $a_i=a_j$ they always do, because then $\theta_{ij}=\theta_{ji}$. So, condition (iii) asks for disjointness only across different unordered pairs $\{i,j\}$. Under condition (iii), every wrong candidate comes from a single unordered pair, so it has multiplicity at most two.

\begin{lemma}\label{lem:tests}
For a fixed exception set, the tests are preserved when a pair is deleted. For a record of size $n\le q+1$, the probability that some test in $Z_I$ or $W^\Lambda_I$ fails is at most $12n^4/M$. For a record $I$ of size $s$, a point $x\notin\dom(I)$ and an $(I,x)$-legal answer $y$, with $|I_{x\mapsto y}|\le n$, let
\[
p_Z(I,x):=\Pr[Z_{I_{x\mapsto y}}\mid Z_I],\qquad p_W(I,x,y):=\Pr\bigl[W^\Lambda_{I_{x\mapsto y}}\bigm| W^\Lambda_I\bigr].
\]
Both are at least $1-24e_n^2$, and $p_Z(I,x)$ does not depend on $y$. We write $p_Z$ and $p_W(y)$ when $(I,x)$ is clear from the context. Finally,
\begin{equation}\label{eq:pluscost}
\Pr\bigl[\neg\Wp_I\bigm| W_I\bigr]\le4s^2/M .
\end{equation}
\end{lemma}

\begin{sketch}{app:lr4-map}
Deleting a pair removes comparisons and can only shrink the set of active classes. Each single comparison fails with probability at most $2/M$ for either distribution $D$. When $D=\phi$, some $c_i=y_{i,L}+G(y_{i,R})$ occurs an odd number of times in the forbidden equality, and it is uniform and independent of the other terms by the $\rho$-restriction; when $D=\upsilon$, we expose the other images first. A record of size $n$ has at most $6n^4$ comparisons, which gives the union bound. The tests of $I_{x\mapsto y}$ imply those of $I$, which hold with probability at least $1/2$ in the range, so conditioning at most doubles a failure probability; and~\eqref{eq:pluscost} counts the $s(s-1)$ additional comparisons with $a_0$.
\end{sketch}

We can now define the comparison map. For fixed $D$, it draws $h$ uniformly and $\omega$ from $D$, both conditioned on the tests, and writes the planted entries~\eqref{eq:plant} of the record. There is one such map for each exception set.

\begin{definition}\label{def:lr4-J}
For an exception set $\Lambda$, the \emph{comparison map} $J^\Lambda$ is the linear map on the span of records of size at most $q+1$ given by
\begin{equation}\label{eq:J}
J^\Lambda\ket I:=\sum_{h,\omega}\sqrt{\Pr[h\mid Z_I]\,\Pr_D\bigl[\omega\bigm| W_I^\Lambda\bigr]}\ \ket{h,\omega,K_I,F_I},
\end{equation}
where $K_I,F_I$ are the tables with exactly the entries~\eqref{eq:plant}, and terms of probability zero are omitted. We write $J:=J^\emptyset$ and $\Jp:=J^{\{a_0\}}$, and $J_D$, $\Jp_D$ when the distribution matters.
\end{definition}

The two tests concern separate registers, so in every column $J^\Lambda\ket I$ the distributions of $h$ and $\omega$ are independent; we never assume this independence after conditioning on the adversary's observations. The image of the empty record is the initial environment of \cref{def:lr4-real}. The maps act as the identity on the adversary's registers. They are tools of the analysis and do not occur in simulation $D$.

\subsection{Where the comparison map preserves norms}\label{sec:lr4-chars}\label{sec:lr4-filters}\label{sec:lr4-decoder}\label{sec:lr4-iso}

The comparison map does not preserve norms on all records, as the two examples of \cref{sec:lr4-obstacles} show. In this subsection we define a projector $E$ on the record register, called the \emph{filter}, such that $J$ preserves norms on the range of $E$. The filter is defined through the translations of the classes. To prove that $J$ preserves norms on its range, we recover the record from the tables.

\paragraph{Translations and characters}
First consider a single class $a$. A translation of class $a$ by $\delta$ replaces each input $(a,r_i)$ of the class by $(a,r_i+\delta)$. If at the same time we replace $h(a)$ by $h(a)+\delta$, then every middle $m_i$ is unchanged (\cref{fig:translate}). So, the comparison map turns a translation of the record into a translation of the single value $h(a)$. To use this, we pass to the Fourier basis of the register for $h(a)$, i.e., we consider the vectors $M^{-1/2}\sum_z(-1)^{\nu_a\cdot z}\ket z$ in that register. Replacing $z$ by $z+\delta$ multiplies such a vector by the sign $(-1)^{\nu_a\cdot\delta}$. We call this sign, as a function of $\delta$, a \emph{character}, and $\nu_a$ its \emph{frequency}. When several classes are translated independently, we use the product of these signs.

\begin{definition}\label{def:translations}
For $\delta=(\delta_a)_{a\in\D}\in\D^{\D}$, let $\Upsilon_\delta$ add $\delta_a$ to the input right half of every pair of class $a$ of a record, keeping all outputs fixed, and let $X_\delta$ add $\delta$ to the truth table $h$. A \emph{character} of these translations is $\ch_\nu(\delta):=(-1)^{\sum_a\nu_a\cdot\delta_a}$ for a \emph{frequency} $\nu\in\D^{\D}$. For the query at $(a_0,r_0)$, only class $a_0$ can gain or lose a pair. This motivates the following terminology. For an exception set $\Lambda$, the classes outside $\Lambda$ are the \emph{spectator} classes, and the \emph{spectator translations} are those with $\delta_a=0$ for $a\in\Lambda$; their characters have frequencies supported outside $\Lambda$.
\end{definition}

Translations do not change outputs. So, they map records to records, and they preserve the size of every class. The next lemma states the two properties of translations that we use: the comparison map turns a translation of the record into the same translation of $h$, and a nonzero frequency at $a$ shows that class $a$ is active.

\begin{lemma}\label{lem:characters}
For either exception set, $J^\Lambda\Upsilon_\delta=X_\delta J^\Lambda$. The record space and the space of $h$ split orthogonally into simultaneous eigenspaces of these translations, the \emph{character spaces}. In the character space of a frequency $\nu$ with $\nu_a\ne0$, class $a$ is active on every record in the support.
\end{lemma}

\begin{sketch}{app:lr4-map}
Translating the pairs of class $a$ and the value $h(a)$ by the same $\delta$ leaves every middle unchanged. So the planted entries~\eqref{eq:plant} and both tests are unchanged, and $X_\delta$ carries the conditional distribution of $h$ for $I$ to that for $\Upsilon_\delta I$. The translations are commuting involutions, so averaging them against a character gives the orthogonal projector onto an eigenspace, and these projectors sum to the identity. A record in which class $a$ is absent is fixed by the translations of that class, so its average against a character that is nontrivial at $a$ vanishes.
\end{sketch}

\paragraph{Exceptional classes}
Suppose that a value $a$ has multiplicity one or two in the candidate matrix. This happens if class $a$ has size one or two. However, if class $a$ is absent, a wrong candidate can also have the value $a$ once or twice. A nonzero frequency $\nu_a$ decides between the two cases by \cref{lem:characters}, whereas the frequency zero does not. We resolve this by removing, with a projector, the component on which class $a$ has size one or two and frequency zero. This projector acts in the proof only, and we bound the norm of the removed component in \cref{sec:lr4-marks}.

\begin{definition}\label{def:filters}
For a class $a$, let $P_a$ be the average over the translations of class $a$ alone, and let $B_a$ be $P_a$ times the diagonal projector onto the records with $s_a(I)\in\{1,2\}$. For an exception set $\Lambda$ put
\begin{equation}\label{eq:E}
E^\Lambda:=\prod_{a\notin\Lambda}(1-B_a),\qquad E:=E^\emptyset,\qquad \Ep:=E^{\{a_0\}}.
\end{equation}
We call a class \emph{exceptional} on a Fourier component if it has size one or two and frequency zero there. The projector $B_a$ selects this component for class $a$; the factor $1-B_a$ removes it. We call $E^\Lambda$ the \emph{filter}, since it keeps exactly the components with no exceptional class outside $\Lambda$.
\end{definition}

The operators $P_a$ commute with the size projectors, because translations preserve class sizes, and translations of different classes commute. So, all $B_a$ are commuting projectors, $E^\Lambda$ is a projector, and $E\le\Ep$. These projectors are defined on records of all sizes and preserve sizes.

\paragraph{Decoding on an enlarged space}
Fix the frequencies of the spectator classes. A nonzero frequency shows that a class is active, but it does not give the size of the class. We keep only the first information: we allow all basis records in which the classes with nonzero frequency are active and every other spectator class is absent or has size at least three. The span of these records is larger than the character space. Its advantage is that the recovery of the record can be proved for one basis record at a time.

\begin{definition}\label{def:enlarged}
For an exception set $\Lambda$ and a set $S\subseteq\D\setminus\Lambda$, the \emph{enlarged space} $\R_\Lambda(S)$ is the span of the basis records $I$ such that:
\begin{enumerate}[label=(\alph*)]
\item every address in $S$ is an active class of $I$;
\item every active class of $I$ outside $S\cup\Lambda$ has size at least three.
\end{enumerate}
\end{definition}

The definition requires nothing of the classes in $\Lambda$. The enlarged spaces for distinct sets $S$ need not be orthogonal, since a record with a class of size at least three satisfies the two conditions whether or not that class is in $S$. The next two lemmas show that the filter maps each character space into an enlarged space, and that the record can be recovered there.

\begin{lemma}\label{lem:enlarged}
Let $\nu$ be a spectator frequency with support $S:=\{a\notin\Lambda:\nu_a\ne0\}$, and let $R_\nu$ be the projector onto its character space for the spectator translations. Then $R_\nu E^\Lambda$ has range in $\R_\Lambda(S)$.
\end{lemma}

\begin{sketch}{app:lr4-map}
On the character space of $\nu$, every class in $S$ is active by \cref{lem:characters}, which is condition (a). For a spectator class outside $S$ the frequency vanishes, so $P_a$ acts as the identity there and $B_a$ is the projector onto the records in which class $a$ has size one or two. The factor $1-B_a$ of the filter removes exactly these records, which is condition (b).
\end{sketch}

\begin{lemma}\label{lem:decode}
For fixed $\Lambda$ and $S$, the columns $J^\Lambda\ket I$ for basis records $I$ of $\R_\Lambda(S)$ within the size cap have disjoint supports in the computational basis. The matching of the occupied $K$ addresses with the occupied $F$ addresses is determined by $S$, $\Lambda$, the two sets of occupied addresses and the $K$ values alone, without any $F$ value.
\end{lemma}

\begin{sketch}{app:lr4-map}
Form the candidate matrix of \cref{fig:matrix}, with a row for each occupied $K$ address $m$, a column for each occupied $F$ address $c$, and the candidate $K[m]+c$ as entry. A correct candidate is the label $a_i$ of its class. By condition (ii) a wrong candidate is never an active class or an element of $\Lambda$, and by (iii) it has multiplicity at most two. So, the values of multiplicity at least three are exactly the classes of size at least three, and a candidate is correct exactly when its value lies in $S$, lies in $\Lambda$, or has multiplicity at least three. Reading $a$, $r$ and $y$ along each correct candidate recovers the record.
\end{sketch}

\begin{figure}[t]
\centering
\begin{tikzpicture}[
    font=\small,
    cell/.style={rounded corners=1.5pt,minimum width=11mm,minimum height=6mm,inner sep=1pt},
    diag/.style={cell,fill=OIblue!25},
    off/.style={cell,fill=black!10},
    panel/.style={fill=black!5,rounded corners=4pt},
  ]
\path[use as bounding box] (0,0.35) rectangle (\linewidth,-2.95);
\fill[panel] (0,0.35) rectangle (\linewidth,-2.95);
\foreach \i in {1,2,3}{\node at (0.75,-0.62*\i-0.15) {$m_{\i}$};
  \node at (0.9+1.3*\i,-0.05) {$c_{\i}$};}
\foreach \i in {1,2,3}{\foreach \j in {1,2,3}{\ifnum\i=\j
    \node[diag] at (0.9+1.3*\i,-0.62*\j-0.15) {$a$};
  \else
    \node[off] at (0.9+1.3*\i,-0.62*\j-0.15) {$\theta_{\j\i}$};
  \fi}}
\node[anchor=west,align=left,text width=0.5\linewidth] at (5.6,-1.4) {The entry in row $m_j$ and column $c_i$ is $K[m_j]+c_i$. The class $a$ occurs three times, on the diagonal. Each off-diagonal value $\theta_{ji}=\theta_{ij}=a+c_i+c_j$ occurs twice.};
\end{tikzpicture}
\caption{Three pairs of a single class, in the candidate matrix of \cref{lem:decode}. We show the planted order for clarity; the recovery of the record uses only the multiplicities and the selection rule~\eqref{eq:match}, not that order.}\label{fig:matrix}
\end{figure}

\Cref{fig:matrix} also shows why the threshold is three. A class of size two and a wrong candidate of multiplicity two cannot be distinguished by multiplicities. A class of size at least three, in contrast, is recognised without any information on frequencies.

\paragraph{Norm preservation}
The recovery of the record makes each comparison map $J^\Lambda$ preserve norms on the range of its filter $E^\Lambda$. Moreover, the two exception sets give nearly the same map, because the columns of $\Jp$ and $J$ differ only through the additional tests with $a_0$. The following lemma states both facts.

\begin{lemma}\label{lem:iso}
On the span of records of size at most $q+1$,
\[
E^\Lambda(J^\Lambda)^\dagger J^\Lambda E^\Lambda=E^\Lambda .
\]
For $v$ supported on records of size at most $t\le q+1$,
\begin{equation}\label{eq:testchange}
\norm{(\Jp-J)Ev}\le\frac{3t}{\sqrt M}\norm v .
\end{equation}
\end{lemma}

\begin{sketch}{app:lr4-map}
Split $E^\Lambda v$ into its components in the character spaces of the spectator translations. Each component lies in an enlarged space (\cref{lem:enlarged}), where the columns of $J^\Lambda$ are unit vectors with disjoint supports (\cref{lem:decode}), so its norm is preserved. By \cref{lem:characters} the images of different components lie in different character spaces of $h$, so they are orthogonal. For~\eqref{eq:testchange}, the two columns of a record differ only in the conditional amplitude of $\omega$; their inner product is $\sqrt{\Pr[\Wp_I\mid W_I]}$, which~\eqref{eq:pluscost} bounds.
\end{sketch}

The first identity is a statement about the restriction of the Gram operator $(J^\Lambda)^\dagger J^\Lambda$ to the range of $E^\Lambda$. It does not say that the unrestricted Gram operator is close to the identity. Accordingly, every later use applies $J^\Lambda$ only to vectors in the range of $E^\Lambda$ or in a single enlarged space.

\subsection{The removed component}\label{sec:lr4-marks}

The comparison map preserves norms on the range of $E$ only. So, it remains to bound $\norm{(1-E)\psi_t}$, the norm of the component of the reference state that the filter removes after $t$ queries; this is the third obstacle of the overview. The removed component is the one in which some class is exceptional, i.e., has size one or two and is invariant under its translations.

It is not enough to follow the classes of size one or two. Suppose that a class has size three. A query can delete one of its pairs (\cref{app:bg-records}). The two remaining pairs then form a class of size two, and they contribute to $\norm{(1-E)\psi_t}$ if their joint state has a component that is invariant under a common translation. We need to control that component \emph{before} the deletion. For this reason, we follow every single pair and every two pairs of the same class, including those inside larger classes. We call a set of one or two pairs of the same class a \emph{mark} (\cref{def:marks}).

\begin{figure}[t]
\centering
\begin{tikzpicture}[
    font=\small,
    >={Stealth[length=4pt,width=3.4pt]},
    wire/.style={->,draw=black!65,line width=0.6pt,rounded corners=3pt},
    rec/.style={rounded corners=1.5pt,minimum width=10mm,minimum height=6.5mm,fill=black!14},
    mk/.style={rec,fill=OIblue!25},
    panel/.style={fill=black!5,rounded corners=4pt},
    lab/.style={font=\footnotesize},
  ]
\path[use as bounding box] (0,0.75) rectangle (\linewidth,-1.75);
\fill[panel] (0,0.75) rectangle (\linewidth,-1.75);
\node[rec] (p1) at (1.2,-0.5) {$x_1$};
\node[mk]  (p2) at (2.4,-0.5) {$x_2$};
\node[rec] (p3) at (3.6,-0.5) {$x_3$};
\node[mk]  (p4) at (4.8,-0.5) {$x_4$};
\node[lab] at (3.0,-1.3) {record $I$};
\node[mk]  (m2) at (9.0,0.15) {$x_2$};
\node[mk]  (m4) at (10.2,0.15) {$x_4$};
\node[rec] (r1) at (9.0,-1.15) {$x_1$};
\node[rec] (r3) at (10.2,-1.15) {$x_3$};
\node[lab,anchor=west] at (10.9,0.15) {mark $U$};
\node[lab,anchor=west] at (10.9,-1.15) {residual record $I'$};
\draw[wire] (5.5,-0.4) |- (m2.west);
\draw[wire] (5.5,-0.6) |- (r1.west);
\node[lab,anchor=south] at (6.9,0.15) {$\Mk$};
\end{tikzpicture}
\caption{One term $\ket{U,I'}$ of the lift~\eqref{eq:lift}. Each box is the pair of the record at the input $x_i$, and the pairs at $x_2$ and $x_4$ belong to the same class. The residual query of \cref{def:residual} excludes the output right halves of all four pairs when extending at a new input. Translating the marked inputs does not change that exclusion, which is why the residual query commutes with the mark average.}\label{fig:marks}
\end{figure}
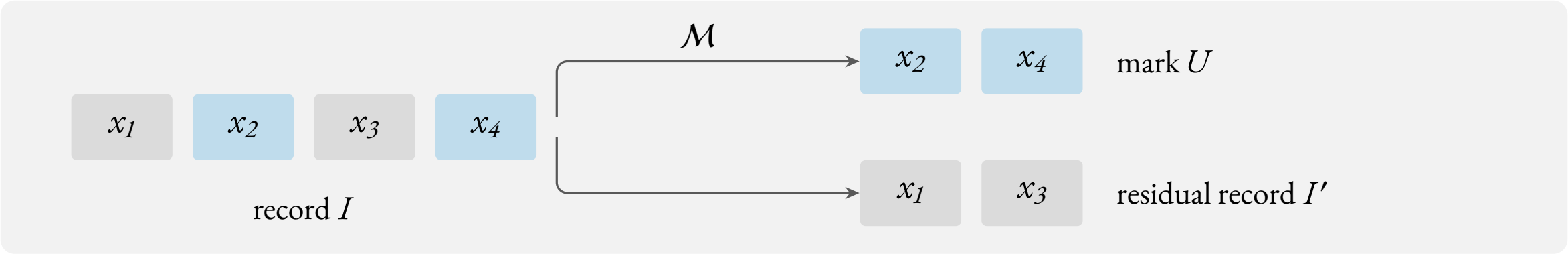

For example, let $x_1,x_2,x_3$ be the inputs of three pairs of one class. To follow the pairs at $x_1$ and $x_2$ through a possible deletion of the pair at $x_3$, we write the first two pairs in a separate register and leave the third in the original database. We do not know which pair will be deleted. So, we sum over all three choices of two pairs, and also over the three choices of a single pair, without measuring either register (\cref{fig:marks}). This is an operation in the proof, and not an additional step of the oracle.

\begin{lemma}\label{lem:progress}
At every time after $t$ query slots,
\begin{equation}\label{eq:progress}
\norm{(1-E)\psi_t}\le\sqrt{2/M}\sum_{j=0}^{t-1}\bigl(\sqrt j+\sqrt{j+1}\bigr)\le t^2\sqrt{2/M}.
\end{equation}
The same sum is also at most $2\sqrt2\,t^{3/2}/\sqrt M$.
\end{lemma}

\begin{sketch}{app:lr4-marks}
Copy each record into the sum, over its marks $U$, of the marked vectors $\ket{U,I\setminus U}$, and average over the translations of the mark alone; call the resulting operator $\mathcal L$ (\cref{def:marks}). The component removed by the filter is dominated by this average, $\norm{(1-E)v}\le\norm{\mathcal Lv}$, because a whole class of size one or two is one of the marks (\cref{lem:dominate}). We then follow $\norm{\mathcal L\psi_t}$ through the queries (\cref{fig:marks}). The empty record has no marks. On the marks that do not contain the query point, a reference query acts as a query to the residual record, which is unitary and commutes with the average, so it does not change the norm (\cref{lem:miss}). The marks that contain the query point are few, at most $t$ for each record, and only two of the $M$ translates of such a mark still contain the query point; so their average has norm at most $\sqrt{2t/M}$ (\cref{lem:hit}). One query therefore increases $\norm{\mathcal L\psi}$ by at most $\sqrt{2/M}\,(\sqrt j+\sqrt{j+1})$ when the sizes are at most $j$.
\end{sketch}

The restriction to marks of at most two pairs enters through \cref{lem:hit}, which counts the marks that contain the query point. The invariant components of classes of size at least three are not bounded here. They do not need a bound, because \cref{lem:decode} recovers these classes from multiplicities.

\subsection{One query}\label{sec:lr4-local}

We now compare one simulated query with one reference query, at a fixed input and on a single enlarged space; this includes the fourth obstacle of the overview. Fix the query point $x=(a_0,r_0)$, put $\Lambda:=\{a_0\}$, and abbreviate $C:=C_x$. We work on $\R_\Lambda(S)$ for a fixed $S\subseteq\D\setminus\Lambda$, and not yet on a character space. This space is a union of entire sectors at $x$. Indeed, adding, changing or deleting the pair at $x$ changes only class $a_0$, so it does not affect conditions (a) and (b) of \cref{def:enlarged}, which concern the other classes. In particular, these conditions do not depend on the answer $y$ within a sector. This is the reason for the exception set $\{a_0\}$.

We use sectors with base size $s\le t<q$ and put $n:=t+1$, so that $e_n=(t+1)^2/\sqrt M$ by~\eqref{eq:en}. Every record $I_{x\mapsto y}$ in these sectors has size at most $n$. The estimates below hold for superpositions over all these bases, with coefficients in the adversary's workspace, and with $h$ and $\omega$ held as truth tables. We keep $S$ fixed throughout, and combine the character spaces only after comparing a complete query (\cref{sec:lr4-hybrid}). The comparison treats the three kinds of vector of \cref{fig:sector} separately: undefined vectors in \cref{lem:new}, defined zero-sum vectors in \cref{lem:defined}, and uniform extensions in \cref{lem:twice}.

\begin{figure}[t]
\centering
\begin{tikzpicture}[
    font=\small,
    >={Stealth[length=4pt,width=3.4pt]},
    wire/.style={->,draw=black!65,line width=0.6pt},
    discard/.style={->,draw=OIvermillion,line width=0.6pt},
    rd/.style={rounded corners=2pt,minimum height=6mm,inner sep=2.5pt},
    op/.style={rd,fill=OIorange!40},
    vec/.style={rd,fill=OIgreen!30},
    lab/.style={font=\footnotesize,inner sep=1.5pt,align=center},
    title/.style={anchor=west,font=\normalsize},
    panel/.style={fill=black!5,rounded corners=4pt},
  ]
\path[use as bounding box] (0,0.9) rectangle (\linewidth,-5.65);
\newcommand{\panel}[2]{\fill[panel] (0,0.9) rectangle (\linewidth,#1);
  \node[title] at (0.15,0.55) {#2};}
\newcommand{\disc}[3]{\fill[black!65] (#1,-0.3) circle (1.3pt);
  \draw[discard] (#1,-0.3) -- (#1,-1.15) node[lab,below,text=OIvermillion!80!black] {#3\\#2};}
\begin{scope}
  \panel{-2.45}{(a)\ \ four rounds}
  \node[vec] (s) at (0.85,-0.3) {$\Jp\xi$};
  \node[op] (k) at (4.35,-0.3) {$V_{K,x}$};
  \node[vec] (b) at (7.15,-0.3) {$\eta_0$};
  \node[op] (f) at (8.65,-0.3) {$V_{F,x}$};
  \node[vec] (g0) at (10.05,-0.3) {$\eta$};
  \node[vec] (g) at ({\linewidth-1.05cm},-0.3) {$G\approx\Jp C\xi$};
  \draw[wire] (s) -- (k); \draw[wire] (k) -- (b); \draw[wire] (b) -- (f);
  \draw[wire] (f) -- (g0); \draw[wire] (g0) -- (g);
  \disc{2.45}{middle in use}{$r_1$}
  \disc{5.85}{address in use}{$r_2$}
  \disc{11.55}{illegal or fails test}{$r_3$}
\end{scope}
\begin{scope}[yshift=-3.2cm]
  \panel{-2.45}{(b)\ \ five rounds}
  \node[vec] (s) at (0.75,-0.3) {$J\xi$};
  \node[op] (hh) at (2.75,-0.3) {$V_{H,x}$};
  \node[op] (k) at (5.15,-0.3) {$V_{K,x}$};
  \node[vec] (b) at (7.35,-0.3) {$\eta_0$};
  \node[op] (f) at (8.75,-0.3) {$V_{F,x}$};
  \node[vec] (g0) at (10.15,-0.3) {$\eta$};
  \node[vec] (g) at ({\linewidth-1.05cm},-0.3) {$G\approx JC_x\xi$};
  \draw[wire] (s) -- (hh); \draw[wire] (hh) -- (k); \draw[wire] (k) -- (b);
  \draw[wire] (b) -- (f); \draw[wire] (f) -- (g0); \draw[wire] (g0) -- (g);
  \disc{1.7}{$a$ in use}{$r_1$}
  \disc{3.95}{middle in use}{$r_2$}
  \disc{6.3}{address in use}{$r_3$}
  \disc{11.65}{illegal or fails test}{$r_4$}
\end{scope}
\end{tikzpicture}
\caption{The simulation state for a new input, followed through the decompression (\cref{lem:new,lem:lr5-new}). At each projection the terms that cannot match the reference vector are discarded downwards; the history of every kept term is recovered by erasing the cells written so far (\cref{lem:fresh}, and the proof of \cref{lem:lr5-new}). The vector $\eta$, taken before the endpoint test, is also used for double decompression (\cref{lem:twice,lem:lr5-twice}).}\label{fig:discards}
\end{figure}
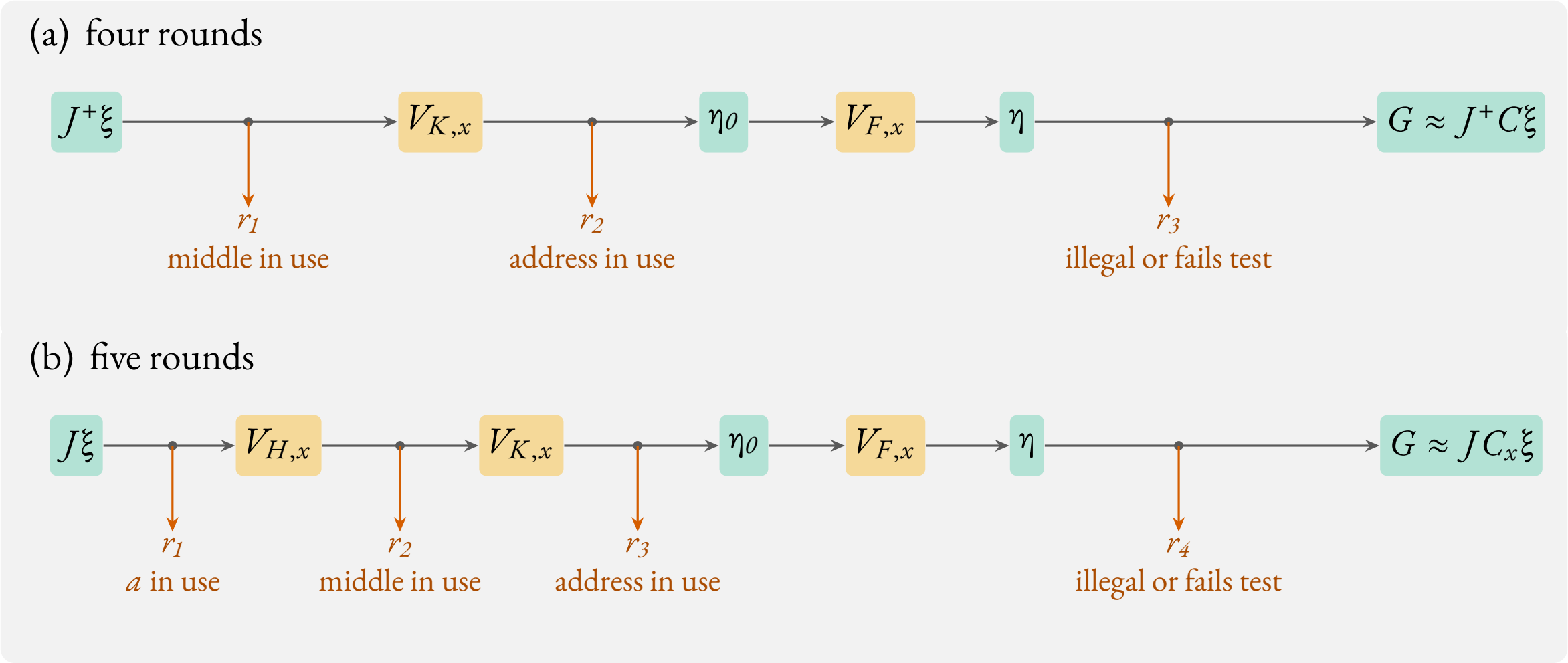

\paragraph{A new input}
Let $x$ be an input that is not in the record. In simulation $D$, the first step of the query decompresses the cells $K[m]$ and $F[c]$ on the path of $x$. In experiment $\rho$, the first step of the reference query adds a pair $x\mapsto y$ in uniform superposition over the legal answers $y$. We compare the two resulting states. In \cref{fig:discards}a we separate the terms that do not occur on both sides, first according to the two addresses and then according to the answer. We bound the norm of each discarded part at the point where it is separated.

\begin{lemma}\label{lem:new}
Let $\xi=\sum_I\beta_I\ket I$ be undefined at $x$ and supported in these sectors. Then
\begin{equation}\label{eq:new}
\norm{V_x\Jp\xi-\Jp C\xi}\le9e_n\,\norm\xi .
\end{equation}
There is a vector $\eta=V_{F,x}\eta_0$, in which the selected path is complete, such that the selected $F$ cell is empty in every term of $\eta_0$, and
\begin{equation}\label{eq:prefix}
\norm{V_x\Jp\xi-\eta}\le3e_n\,\norm\xi,\qquad \norm{\eta}\le\norm\xi .
\end{equation}
\end{lemma}

\begin{sketch}{app:lr4-new}
Follow the simulated query on $\Jp\xi$. Even if $x$ is absent from the record, its middle $m$ may already be an occupied $K$ address; this needs a collision between two middles, and the terms in which it happens have squared weight at most $2s/M$. On the other terms $V_{K,x}$ writes a uniform value into $K[m]$, so the address $c$ is uniform, and it is an occupied $F$ address on a fraction $s/M$. On the remaining terms $V_{F,x}$ writes a uniform value into $F[c]$; this is the vector $\eta$. The proposed answer $y=\omega(c,u)$ is then uniform, and it is illegal or fails the tests of the extended record on a fraction at most $s/M+24e_n^2$. The surviving terms are exactly the terms of $\Jp C\xi$, and the two amplitudes differ by the factor $\sqrt{d_{I,x}\,p_Z(I,x)\,p_W(I,x,y)}/M$, which is close to one. Each discarded part can be bounded at the point where it is separated, because the old record can still be recovered there by erasing the cells just written (\cref{lem:fresh}).
\end{sketch}

\paragraph{An existing input}
Let $x$ be an input that is already in the record, so the two cells on its path are occupied, and consider a zero-sum vector. The reference query does not delete the pair at $x$ from such a vector, so the decompression in simulation $D$ must leave both cells almost unchanged. For the cell $K[m]$ this is easy to show: if we erase its value, the occupied $F$ addresses leave a short list of possible values. The cell $F[c]$ is different. If we erase its value, all $M$ values are possible, so the amplitudes of the answers with the same address have to be added before the norm is bounded.

\begin{lemma}\label{lem:defined}
Let $\zeta=\sum_I\sum_{y\in Y_{I,x}}\beta_{I,y}\ket{I_{x\mapsto y}}$, in these sectors, satisfy $\sum_y\beta_{I,y}=0$ for every $I$. Then
\begin{equation}\label{eq:defined}
C\zeta=\zeta,\qquad\norm{(V_x-1)\Jp\zeta}\le14e_n\,\norm\zeta .
\end{equation}
\end{lemma}

\begin{sketch}{app:lr4-existing}
The identity is \cref{lem:sector}. For the estimate write $V_x-1=V_{F,x}(V_{K,x}-1)+(V_{F,x}-1)$. If the value of $K[m]$ is erased, at most $n$ values remain possible, since $a_0+K[m]$ must be an occupied $F$ address, and \cref{lem:cell} bounds the first term by $\sqrt{2n/M}$ (\cref{lem:K}). For the cell $F[c]$ all $M$ values are possible, and the amplitudes of the $M$ answers $y=\omega(c,u)$ with the same address $c$, a \emph{fibre}, add up. \Cref{lem:gram} computes the result exactly: the squared norm is $2/M$ times the expected sum, over the fibres, of the squared norms of the fibre sums. A fibre is spread over many output right halves, and when the squares are expanded the off-diagonal terms contribute at most $\frac1M\norm{\sum_y\beta_y}^2$, which vanishes by the zero-sum hypothesis. The conditioning on the tests changes the weights by $O(e_n)$.
\end{sketch}

\paragraph{The uniform extension and one complete query}
The reference query fixes a uniform extension, so the simulated query must almost fix the image of a uniform extension under the comparison map. Up to the terms discarded in \cref{lem:new}, this image is the state that the decompression $V_x$ produces at a new input. So, the simulated query decompresses this state a second time. We show that the second decompression almost never leaves a complete path at $x$: after the first decompression the cell $F[c]$ is in its uniform state, and the second decompression empties it again.

\begin{lemma}\label{lem:twice}
For $\xi$ as in \cref{lem:new},
\[
\norm{Q_xV_x^2\Jp\xi}\le5e_n\,\norm\xi .
\]
\end{lemma}

\begin{sketch}{app:lr4-one}
By \cref{lem:new}, $V_x\Jp\xi$ is within $3e_n\norm\xi$ of the vector $\eta=V_{F,x}\eta_0$. Applying $V_{F,x}$ again returns $\eta_0$, in which the selected $F$ cell is empty, so no path at $x$ is complete. The reflection $V_{K,x}$ moves $\eta$ by at most $\sqrt{2n/M}\norm\xi$, since the path at $x$ is complete in $\eta$ (\cref{lem:K}). So $V_x^2\Jp\xi$ is close to a vector that $Q_x$ annihilates.
\end{sketch}

We can now compare a complete query. We split the input vector into the uniform extensions and a part that is orthogonal to them (\cref{fig:sector}b). The two parts are treated differently. On the orthogonal part, the decompression is matched with the first reflection $C$ and the compression with the second. On the uniform extensions, the whole simulated query is shown to act almost as the identity.

\begin{lemma}\label{lem:one}
For $v\in\R_\Lambda(S)$ supported on records of size at most $t$,
\begin{equation}\label{eq:one}
\norm{(\phys_x\Jp-\Jp\Orb_x)v}\le54e_n\,\norm v .
\end{equation}
\end{lemma}

\begin{sketch}{app:lr4-one}
Split $v$ into its component $v_+$ along the uniform extensions and the rest, $v_\perp$, which is the sum of an undefined vector and a defined zero-sum vector. On $v_\perp$, \cref{lem:new,lem:defined} show that decompression matches the first reflection, $V_x\Jp v_\perp\approx\Jp Cv_\perp$. The result is defined, and on defined vectors the simulation and the record give the same answer, $\tilde L_x\Jp=\Jp L_x$. The same two lemmas, read backwards, match the recompression $V_x^\dagger$ with the second reflection, and the total cost is $2(9+14)e_n$. On $v_+=C\xi$ the reference query does nothing, and $(\tilde L_x-1)V_x\Jp C\xi$ is bounded through~\eqref{eq:Apiece} by \cref{lem:new,lem:twice}, at a cost of $2(9+5)e_n$. The two costs combine to $\sqrt{46^2+28^2}\,e_n<54e_n$.
\end{sketch}

\subsection{Proof of Theorem 1}\label{sec:lr4-hybrid}\label{sec:lr4-global}\label{sec:lr4-proof}

\Cref{lem:one} compares the two queries on one enlarged space, at a fixed input $x$ and with the exception set $\{a_0\}$. To obtain the step error from it, we must do two things. We must recombine the character spaces, and we must pass between a map that depends on the query point and a map that does not. The second point arises because the adversary's gates can change the query point between two slots, so only a map that does not depend on the query point commutes with these gates.

\begin{definition}\label{def:Bmaps}
For a distribution $D$ of $\omega$, the \emph{global map} and the \emph{local map} at $x$ on the size cap are
\begin{equation}\label{eq:maps}
\Bmap:=JE,\qquad \Bmap_x:=\Jp\Ep\quad\text{for }x=(a_0,r_0),
\end{equation}
where the bar indicates the composition with the filter. The \emph{controlled local map} $\Bmap_{\rm loc}:=\sum_x\ket x\bra x\otimes\Bmap_x$ acts on a controlled input. When the distribution matters we write $\Bmap_D$ and $\Bmap_{D,x}$.
\end{definition}

By \cref{lem:iso}, $\Bmap^\dagger\Bmap=E$ and $\Bmap_x^\dagger\Bmap_x=\Ep$, so neither map increases norms. Only the global map $\Bmap$ is moved through the adversary's gates. The controlled local map $\Bmap_{\rm loc}$ is used only inside one query slot, where the next lemma compares the two queries.

\begin{lemma}\label{lem:controlled}
For every vector $v$ supported on records of size at most $t<q$,
\[
\norm{(\phys\Bmap_{\rm loc}-\Bmap_{\rm loc}\Orb)v}\le54\,e_{t+1}\norm v .
\]
\end{lemma}

\begin{sketch}{app:lr4-global}
Fix $x$. The spectator translations do not move class $a_0$, so the reference query at $x$ commutes with them and with $\Ep$, and the simulated query reads $h$ only at $a_0$. Hence the error operator $\phys_x\Jp-\Jp\Orb_x$ maps the character space of a spectator frequency $\nu$ on the records into the character space of $\nu$ on $h$. Each component $R_\nu\Ep v$ lies in a single enlarged space, where \cref{lem:one} applies. The errors for different frequencies are orthogonal, so their squares add up to at most $(54e_{t+1})^2\norm v^2$.
\end{sketch}

Passing from the local map to the global map has two costs. The first is the difference between the two tests, which is small by \cref{lem:iso}. The second is the weight that $E$ removes but $\Ep$ keeps, i.e., the weight on the components in which class $a_0$ is exceptional; it is at most the norm of the removed component, which is bounded in \cref{sec:lr4-marks}.

\begin{lemma}\label{lem:transfer}
For vectors $v$ supported on records of size at most $j\le q$,
\[
\norm{(\Bmap_{\rm loc}-\Bmap)v}\le\frac{3j}{\sqrt M}\norm v+\norm{(1-E)v}.
\]
\end{lemma}

\begin{sketch}{app:lr4-global}
For fixed $x$, write $\Bmap_x-\Bmap=(\Jp-J)E+\Jp(\Ep-E)$. The first term is the change of test, bounded by~\eqref{eq:testchange}. In the second term, $\Ep-E$ is a projector whose range lies in the range of $\Ep$, where $\Jp$ preserves norms; so this term has norm at most $\norm{(1-E)v}$.
\end{sketch}

The two lemmas together bound the step error. Recall that the step error is the difference between two orders of operation on the reference state: apply the global map and then a simulated query, or apply a reference query and then the global map. To bound it, we replace the global map by the controlled local map on both sides of the query. \Cref{lem:controlled} then compares the two queries, and \cref{lem:transfer} bounds the cost of each replacement.

\begin{proposition}\label{prop:step}
For the reference state $\psi_t$ just before slot $t+1$, with $t<q$,
\[
\norm{(\phys\Bmap-\Bmap\Orb)\psi_t}\le63\,e_{t+1}=63\,\frac{(t+1)^2}{\sqrt M}.
\]
\end{proposition}

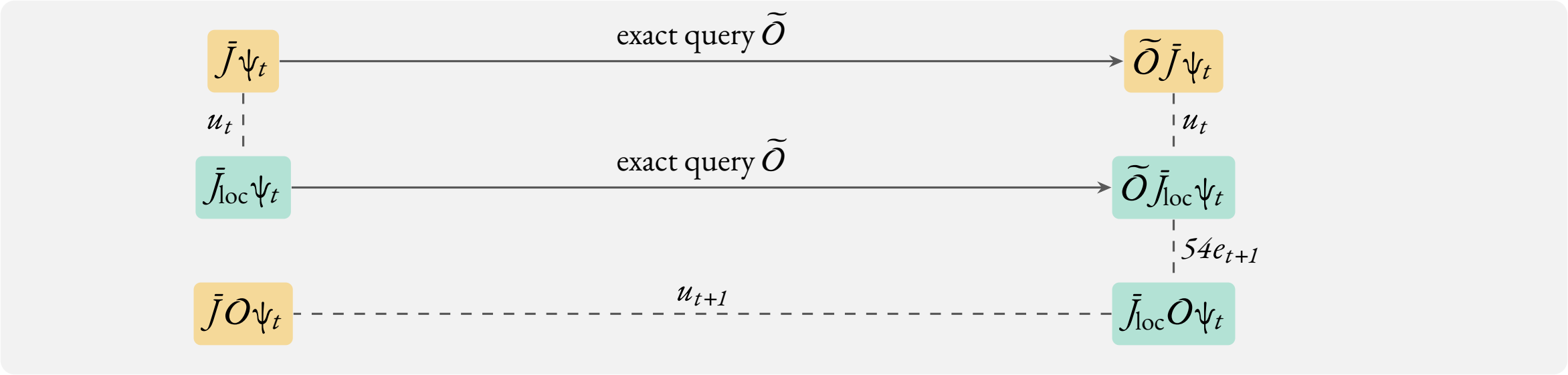
\begin{figure}[t]
\centering
\begin{tikzpicture}[
    font=\small,
    >={Stealth[length=4pt,width=3.4pt]},
    wire/.style={->,draw=black!65,line width=0.6pt},
    dist/.style={draw=black!65,line width=0.6pt,dashed},
    rd/.style={rounded corners=2pt,minimum height=6.2mm,inner sep=2.5pt},
    gs/.style={rd,fill=OIorange!40},
    ls/.style={rd,fill=OIgreen!30},
    panel/.style={fill=black!5,rounded corners=4pt},
    lab/.style={font=\footnotesize,inner sep=2pt},
  ]
\path[use as bounding box] (0,0.45) rectangle (\linewidth,-3.25);
\fill[panel] (0,0.45) rectangle (\linewidth,-3.25);
\def\ya{-0.15}\def\yb{-1.4}\def\yc{-2.65}
\def\xa{2.4}\def\xb{11.6}
\node[gs] (a) at (\xa,\ya) {$\Bmap\psi_t$};
\node[gs] (b) at (\xb,\ya) {$\phys\Bmap\psi_t$};
\node[ls] (c) at (\xa,\yb) {$\Bmap_{\rm loc}\psi_t$};
\node[ls] (d) at (\xb,\yb) {$\phys\Bmap_{\rm loc}\psi_t$};
\node[gs] (f) at (\xa,\yc) {$\Bmap\Orb\psi_t$};
\node[ls] (e) at (\xb,\yc) {$\Bmap_{\rm loc}\Orb\psi_t$};
\draw[wire] (a) -- (b) node[midway,lab,above] {exact query $\phys$};
\draw[wire] (c) -- (d) node[midway,lab,above] {exact query $\phys$};
\draw[dist] (a) -- (c) node[midway,lab,left] {$u_t$};
\draw[dist] (b) -- (d) node[midway,lab,right] {$u_t$};
\draw[dist] (d) -- (e) node[midway,lab,right] {$54e_{t+1}$};
\draw[dist] (e) -- (f) node[midway,lab,above] {$u_{t+1}$};
\end{tikzpicture}
\caption{One step of the four-round comparison (\cref{prop:step}). Here $u_j:=(3j+\sqrt2\,j^2)/\sqrt M$ bounds the change between the global map and the local map on the reachable reference state with sizes at most $j$ (\cref{lem:transfer,lem:progress}). The two occurrences of $u_t$ are the same error before and after a unitary, and it is counted once. Solid arrows are maps and dashed lines distances.}\label{fig:transfer}
\end{figure}

\begin{sketch}{app:lr4-global}
Insert the local map on both sides of the query, as in \cref{fig:transfer}:
\[
\phys\Bmap-\Bmap\Orb=\phys(\Bmap-\Bmap_{\rm loc})+(\phys\Bmap_{\rm loc}-\Bmap_{\rm loc}\Orb)+(\Bmap_{\rm loc}-\Bmap)\Orb .
\]
The middle term is bounded by \cref{lem:controlled}. The outer terms are bounded by \cref{lem:transfer}, applied to the reference states before and after the slot, with \cref{lem:progress} for their removed components. Together the outer terms are below $9e_{t+1}$.
\end{sketch}

We can now prove the theorem. For either $D$, we write
\[
\Delta_D(t):=\norm{\tilde\psi_{D,t}-\Bmap_D\psi_t}
\]
for the distance between the state of simulation $D$ and the image of the reference state under the global map; $\Delta_\phi(t)$ is the \emph{Feistel distance} and $\Delta_\upsilon(t)$ is the \emph{ideal distance}. The proof carries the global map through the adversary's gates and applies \cref{prop:step} at each query slot, which bounds $\Delta_D(q)$. It then compares the acceptance probabilities of the two simulations with a common quantity; this uses the \emph{bridge condition} that $\Bmap_D^\dagger\Bmap_D$ does not depend on $D$. Finally, \cref{lem:exact} identifies these probabilities with those of the two experiments.

\begin{proof}[Proof of \cref{thm:main}]
If $q=0$ the views coincide, and if $M<10^6(q+1)^6$ the claimed bound is $1$; so assume~\eqref{eq:range}. By \cref{lem:padding} the adversary makes exactly $q$ slots, and by \cref{lem:sector} the record sizes stay within the cap.

The filter $E$ fixes the empty record, and $J$ maps it to the initial environment of \cref{def:lr4-real}, so $\tilde\psi_{D,0}=\Bmap_D\psi_0$ for either distribution, i.e., $\Delta_D(0)=0$. The adversary's gates act on the workspace, so they commute with $\Bmap_D$ and preserve distances. At each slot we propagate the previous difference by the unitary $\phys$ and apply \cref{prop:step} to the reference state alone:
\[
\Delta_D(t+1)\le\norm{\phys(\tilde\psi_{D,t}-\Bmap_D\psi_t)}+\norm{(\phys\Bmap_D-\Bmap_D\Orb)\psi_t}\le\Delta_D(t)+63e_{t+1}.
\]
By induction,
\begin{equation}\label{eq:sum}
\Delta_D(q)=\norm{\tilde\psi_{D,q}-\Bmap_D\psi_q}\le\frac{63}{\sqrt M}\sum_{j=1}^qj^2\le\frac{63\,q^3}{\sqrt M}
\end{equation}
(item~\ref{num:lr4-sum} of \cref{app:constants}). The vector $\Bmap_D\psi_t$ need not be a state that simulation $D$ can reach: the exactness of the simulation is used only for its own initial state, and the unitary $\phys$ propagates the difference on the whole space.

Let $0\le\Gamma\le1$ be the adversary's acceptance effect. Both distributions give the same subnormalised quantity
\begin{equation}\label{eq:common}
\bra{\Bmap_D\psi_q}(\Gamma\otimes1)\ket{\Bmap_D\psi_q}=\bra{\psi_q}(\Gamma\otimes E)\ket{\psi_q},
\end{equation}
because $\Gamma$ acts on the workspace and commutes with $\Bmap_D$, $\Bmap_D^\dagger\Bmap_D=E$, and $E$ does not depend on the distribution. Since $\norm{\tilde\psi_{D,q}}=1$ and $\norm{\Bmap_D\psi_q}\le1$, \cref{lem:gap}(a) shows that each acceptance probability is within $2\Delta_D(q)\le2\cdot63q^3/\sqrt M$ of~\eqref{eq:common}. By \cref{lem:exact}, these are the acceptance probabilities with $\LR_4$ and with a uniform permutation, so they differ by at most $252q^3/\sqrt M$, which is at most $1000(q+1)^3/\sqrt M$.
\end{proof}

The error ledger, with all roundings, is \cref{tab:ledger4} in \cref{app:constants}. The degree of the step error in $t$ comes from the number of comparisons in the tests, which has degree four in the size of the record (\cref{lem:tests}). We have not tried to reduce this number.

\section{Proof for five rounds}\label{sec:lr5}

This section proves \cref{thm:five}. It can be read independently of \cref{sec:lr4}: the proof uses the cell reflection of \cref{sec:cells}, but none of the four-round estimates, and where an argument repeats one of \cref{sec:lr4} we say so. We use the names and the notation of the overview (\cref{sec:overview}), and the symbols $D$, $J$, $V_x$, $W_I$, $C_x$ and $L_x$ refer from here on to the five-round construction. As before, the section contains the definitions, the statements and a sketch of the proof of each lemma; the complete proofs of the lemmas are in \cref{app:lr5}, and the theorem is derived from the lemmas in \cref{sec:lr5-proof}.

\subsection{Structure of the proof}\label{sec:lr5-structure}\label{sec:lr5-forest}

In the five-round game the adversary may query the network and its inverse. We write $\LR_5$ as $\omega\circ\LR_3\circ\pi$, where $\LR_3$ consists of the three inner rounds, $\pi$ is the first round and $\omega$ is the last round. We write $D$ for the distribution of the pair $(\pi,\omega)$, which is either the Feistel distribution $\phi$ or the uniform distribution $\upsilon$. As for four rounds, the proof involves three experiments: \emph{simulation $D$} for each of the two distributions, and the \emph{reference experiment}, or \emph{experiment $\rho$}, whose oracle keeps a single database of input--output pairs and does not depend on $D$. Our aim is again to show that, for either $D$, the state of simulation $D$ stays close to the image of the state of experiment $\rho$ under a linear map, the \emph{comparison map} $J$ (\cref{fig:architecture}b).

The $\rho$-restriction of the four-round proof, that the right halves of the recorded outputs are distinct, cannot be used here. The reason is the following. With an inverse query, the adversary chooses the output $y$, and it can choose a new output whose right half is already the right half of a recorded output. Then no pair $x\mapsto y$ can be added to the database without violating the restriction, so the reference query has no legal answer. We resolve this by a $\rho$-restriction that treats inputs and outputs alike, the forest condition of \cref{sec:lr5-ref}.

\begin{figure}[t]
\centering
\begin{tikzpicture}[
    font=\footnotesize,
    >={Stealth[length=4pt,width=3.4pt]},
    use/.style={->,draw=black!65,line width=0.6pt,rounded corners=2pt},
    rd/.style={rounded corners=2pt,minimum height=9.4mm,inner sep=2.5pt,
      align=center,text width=0.205\linewidth},
    mp/.style={rd,fill=OIskyblue!35},
    qy/.style={rd,fill=OIgreen!30},
    ex/.style={rd,fill=black!14},
    th/.style={rd,fill=OIorange!40},
    panel/.style={fill=black!5,rounded corners=4pt},
    lab/.style={font=\footnotesize\itshape,anchor=west,inner sep=0pt},
  ]
\path[use as bounding box] (0,1.15) rectangle (\linewidth,-5.5);
\fill[panel] (0,1.15) rectangle (\linewidth,-5.5);
\def\xa{0.125\linewidth}\def\xb{0.375\linewidth}
\def\xc{0.625\linewidth}\def\xd{0.875\linewidth}
\def\ya{-0.05}\def\yb{-2.3}\def\yc{-4.55}
\node[lab] at (0.15,0.85) {the comparison map};
\node[mp] (a1) at (\xa,\ya) {\cref{lem:forestcount,lem:forestsector}\\forest records};
\node[mp] (a2) at (\xb,\ya) {\cref{lem:lr5-tests}\\the tests rarely fail};
\node[mp] (a3) at (\xc,\ya) {\cref{lem:cover}\\unique cover};
\node[mp] (a4) at (\xd,\ya) {\cref{lem:lr5-iso}\\norm preservation};
\draw[use] (a2) -- (a3);
\draw[use] (a3) -- (a4);
\draw[use] (a1.north) -- ++(0,0.2) -| (a4.north);
\node[lab] at (0.15,-1.45) {one forward query at a fixed point};
\node[qy] (b1) at (\xa,\yb) {\cref{lem:lr5-defined}\\existing input};
\node[qy] (b2) at (\xb,\yb) {\cref{lem:lr5-new}\\new input};
\node[qy] (b3) at (\xc,\yb) {\cref{lem:lr5-twice}\\uniform extension};
\node[qy] (b4) at (\xd,\yb) {forward query\\(first half of \cref{lem:fivequery})};
\draw[use] (b2) -- (b3);
\draw[use] (b3) -- (b4);
\draw[use] (b1.south) -- ++(0,-0.3) -| ([xshift=-7mm]b4.south);
\draw[draw=black!65,line width=0.6pt] (b2.south) -- ++(0,-0.3);
\draw[use] (a4) -- (b4);
\node[lab] at (0.15,-3.7) {the whole experiment};
\node[ex] (c1) at (\xa,\yc) {\cref{lem:lr5-exact}\\exact simulation};
\node[th] (c2) at (\xb,\yc) {\cref{thm:five}};
\node[mp] (c3) at (\xc,\yc) {\cref{lem:flipJ}\\flip identity};
\node[qy] (c4) at (\xd,\yc) {\cref{lem:fivequery}\\both directions};
\draw[use] (c1) -- (c2);
\draw[use] (c3) -- (c4);
\draw[use] ([xshift=7mm]b4.south) -- ([xshift=7mm]c4.north);
\draw[use] (c4.south) -- ++(0,-0.3) -| (c2.south);
\end{tikzpicture}
\caption{The lemmas of the five-round proof. An arrow means that a statement is used in the proof of the next one. The first row shows that the comparison map $J$ preserves norms on all forest records, so that no filter is needed. The second row compares one simulated forward query with one reference query, as for four rounds. In the third row the flip identity transfers the bound to inverse queries, and the proof of the theorem sums over the queries.}\label{fig:roadmap5}
\end{figure}
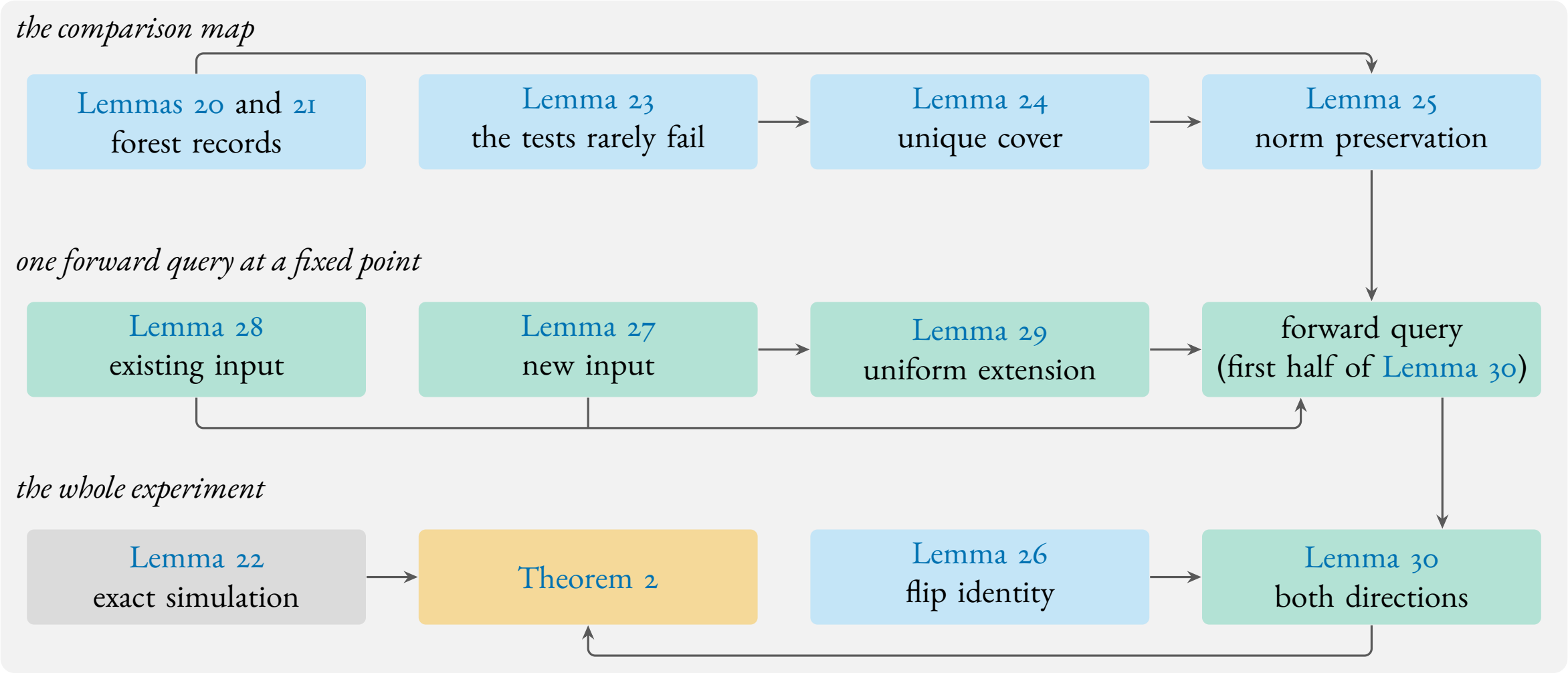

The argument has five steps, which are shown in \cref{fig:roadmap5}.
\begin{enumerate}
\item The database of experiment $\rho$ is a \emph{forest record}: its graph, which has one edge for each pair, is a forest. This condition is symmetric in inputs and outputs, and it leaves at least $M(M-s)$ legal answers in either direction for a record of size $s$ (\cref{lem:forestcount,lem:forestsector}).
\item Simulation $D$ compresses the three inner round functions, answers inverse queries by exchanging the roles of the first and the last table, and is exact (\cref{lem:lr5-exact}).
\item The comparison map writes one chain of three cells for each pair of the record. The tables may contain further chains, but the occupied cells can be divided into chains in only one way. So, the map preserves norms on all forest records, and no filter is needed (\cref{lem:lr5-tests,lem:cover,lem:lr5-iso}).
\item One simulated forward query applied after the comparison map is close to the comparison map applied after one reference query; the norm of the difference is the \emph{step error}. We bound it separately for the three kinds of vector in a sector (\cref{lem:lr5-new,lem:lr5-defined,lem:lr5-twice}). The comparison map turns the exchange of inputs and outputs into a symmetry of the simulation (\cref{lem:flipJ}), so the same bound holds for inverse queries (\cref{lem:fivequery}).
\item The step errors of the $q$ queries add up, and a comparison of norms turns the distance between the states into a bound on the advantage (\cref{sec:lr5-proof}).
\end{enumerate}

\paragraph{Range} For $q=0$ the two views coincide, and when $M<104^2q^4$ the bound of \cref{thm:five} follows from $\Adv^\pm_{\LR_5}(\Ac)\le1$. So, throughout this section and \cref{app:lr5} we assume
\begin{equation}\label{eq:fiveRange}
q\ge1,\qquad M\ge104^2q^4 .
\end{equation}
This implies $(q+1)/\sqrt M\le1/52$ and $2(q+1)^3/M\le1/2$ (item~\ref{num:lr5-range} of \cref{app:constants}). The first inequality keeps the step error of every query small, and the second bounds the probability that a test fails (\cref{lem:lr5-tests}).

\subsection{The outer rounds and chains}\label{sec:lr5-twirl}

We write the three inner rounds as $\LR_3:=\RoundRight_f\circ \RoundLeft_k\circ \RoundRight_h$, so the oracle is $\omega\circ\LR_3\circ\pi$. The first permutation $\pi$ changes the input of the three inner rounds, and the last permutation $\omega$ changes their output. We call the pair $\tau=(\pi,\omega)$ the \emph{twirl}; its distribution is $D$, and it is independent of the uniform functions $h,k,f$. When $D=\phi$, we have $(\pi,\omega)=(\RoundLeft_{G_1},\RoundLeft_{G_2})$ for independent uniform functions $G_1,G_2$; this is the Feistel experiment. When $D=\upsilon$, $\pi$ and $\omega$ are independent uniform permutations of $\D^2$; this is the ideal experiment. Put
\[
P_\tau:=\omega\circ\LR_3\circ\pi .
\]
When $D=\phi$, $P_\tau=\LR_5$. When $D=\upsilon$, $P_\tau$ is a uniform permutation, by the argument of \cref{lem:uniformouter} applied to $\omega$ with everything else fixed. For $\pi(x)=(a,r)$ and $\omega^{-1}(y)=(c,u)$, the three inner rounds compute
\begin{equation}\label{chain}
m=r+h(a),\qquad c=a+k(m),\qquad u=m+f(c),
\end{equation}
i.e., they map $(a,r)$ to $(a,m)$, then to $(c,m)$, and then to $(c,u)$.

\begin{definition}\label{def:chain5}
A \emph{chain} in three tables $H,K,F$ is a triple of occupied cells $H[a]$, $K[m]$, $F[c]$ with $c=a+K[m]$. It is the evaluation path from every input $(a,r)$ with $r+H[a]=m$, its \emph{endpoints} are $(a,r)$ and $(c,u)$ with $u=m+F[c]$, and $m$ is its \emph{middle}.
\end{definition}

\begin{figure}[t]
\centering
\begin{tikzpicture}[
    font=\small,
    >={Stealth[length=4pt,width=3.4pt]},
    wire/.style={->,draw=black!65,line width=0.6pt},
    dot/.style={circle,fill=black!65,inner sep=0pt,minimum size=2.6pt},
    rd/.style={rounded corners=2pt,minimum height=6.2mm,inner sep=2pt},
    cell/.style={rd,fill=OIorange!40,minimum width=13mm},
    op/.style={rd,fill=OIorange!40,minimum width=11mm},
    ev/.style={rd,fill=OIskyblue!40,minimum width=11mm},
    add/.style={circle,draw=black!70,fill=white,line width=0.5pt,minimum size=2.7mm,inner sep=0pt},
    title/.style={anchor=west,font=\normalsize},
    panel/.style={fill=black!5,rounded corners=4pt},
    brace/.style={decorate,decoration={brace,amplitude=4pt},draw=black!65},
    lab/.style={font=\footnotesize,inner sep=1pt},
  ]
\path[use as bounding box] (0,0.9) rectangle (\linewidth,-7.0);
\newcommand{\plus}{\small$\boldsymbol{+}$}
\newcommand{\panel}[2]{\fill[panel] (0,0.9) rectangle (\linewidth,#1);
  \node[title] at (0.15,0.55) {#2};}
\begin{scope}
  \panel{-2.45}{(a)\ \ chain}
  \def\yt{-0.2}\def\yb{-1.95}
  \node[lab,anchor=east] at (1.05,\yt) {$a$};
  \node[lab,anchor=east] at (1.05,\yb) {$r$};
  \node[cell] (h) at (3.6,-1.075) {$H[a]$};
  \node[add] (ah) at (3.6,\yb) {\plus};
  \node[cell] (k) at (7.4,-1.075) {$K[m]$};
  \node[add] (ak) at (7.4,\yt) {\plus};
  \node[cell] (f) at (11.2,-1.075) {$F[c]$};
  \node[add] (af) at (11.2,\yb) {\plus};
  \draw[wire] (1.15,\yt) -- (ak.west);
  \draw[wire] (ak.east) -- (13.9,\yt) node[lab,anchor=west] {$c$};
  \draw[wire] (1.15,\yb) -- (ah.west);
  \draw[wire] (ah.east) -- (af.west);
  \draw[wire] (af.east) -- (13.9,\yb) node[lab,anchor=west] {$u$};
  \node[lab,anchor=south] at (5.5,\yb) {$m$};
  \draw[wire] (3.6,\yt) -- (h.north); \node[dot] at (3.6,\yt) {};
  \draw[wire] (h.south) -- (ah.north);
  \draw[wire] (7.4,\yb) -- (k.south); \node[dot] at (7.4,\yb) {};
  \draw[wire] (k.north) -- (ak.south);
  \draw[wire] (11.2,\yt) -- (f.north); \node[dot] at (11.2,\yt) {};
  \draw[wire] (f.south) -- (af.north);
\end{scope}
\begin{scope}[yshift=-3.6cm]
  \panel{-3.4}{(b)\ \ simulated queries}
  \def\y{-0.75}\def\yy{-2.15}
  \node[lab,anchor=west] at (0.15,\y) {$\phys_x$, five rounds};
  \foreach \i/\s/\t in {0/op/{V_{H,x}},1/op/{V_{K,x}},2/op/{V_{F,x}},3/ev/{\tilde L_x},4/op/{V_{F,x}},5/op/{V_{K,x}},6/op/{V_{H,x}}}
    \node[\s] (o\i) at ({3.9+1.6*\i},\y) {$\t$};
  \foreach \i [evaluate=\i as \j using int(\i+1)] in {0,...,5} \draw[wire] (o\i.east) -- (o\j.west);
  \draw[brace] ([yshift=1.5mm]o0.north west) -- ([yshift=1.5mm]o2.north east) node[midway,lab,above=4pt] {$V_x$};
  \draw[brace] ([yshift=1.5mm]o4.north west) -- ([yshift=1.5mm]o6.north east) node[midway,lab,above=4pt] {$V_x^\dagger$};
  \node[lab,anchor=west] at (0.15,\yy) {$\phys_x$, four rounds};
  \foreach \i/\s/\t in {1/op/{V_{K,x}},2/op/{V_{F,x}},3/ev/{\tilde L_x},4/op/{V_{F,x}},5/op/{V_{K,x}}}
    \node[\s] (p\i) at ({3.9+1.6*\i},\yy) {$\t$};
  \foreach \i [evaluate=\i as \j using int(\i+1)] in {1,...,4} \draw[wire] (p\i.east) -- (p\j.west);
  \node[lab,anchor=north,align=center] at ({3.9+1.6*0},\yy+0.35) {$h(a_0)$\\read};
\end{scope}
\end{tikzpicture}
\caption{(a) A chain of three tables (\cref{def:chain5}): its entries sit at the input left half $a$, the middle $m=r+H[a]$ and the output left half $c=a+K[m]$, and $u=m+F[c]$. In the four-round proof the first table is the truth table of $h$, which is not compressed, and only $K[m]$ and $F[c]$ are compressed (\cref{def:path}). (b) The simulated forward queries of \cref{def:lr4-real,def:lr5-real}, in the order in which their factors act: each selected reflection applies $T$ to the cell that the previous ones select, $\tilde L_x$ answers the query if the chain from the input is complete, and the reflections are undone in the opposite order.}\label{fig:chain}
\end{figure}
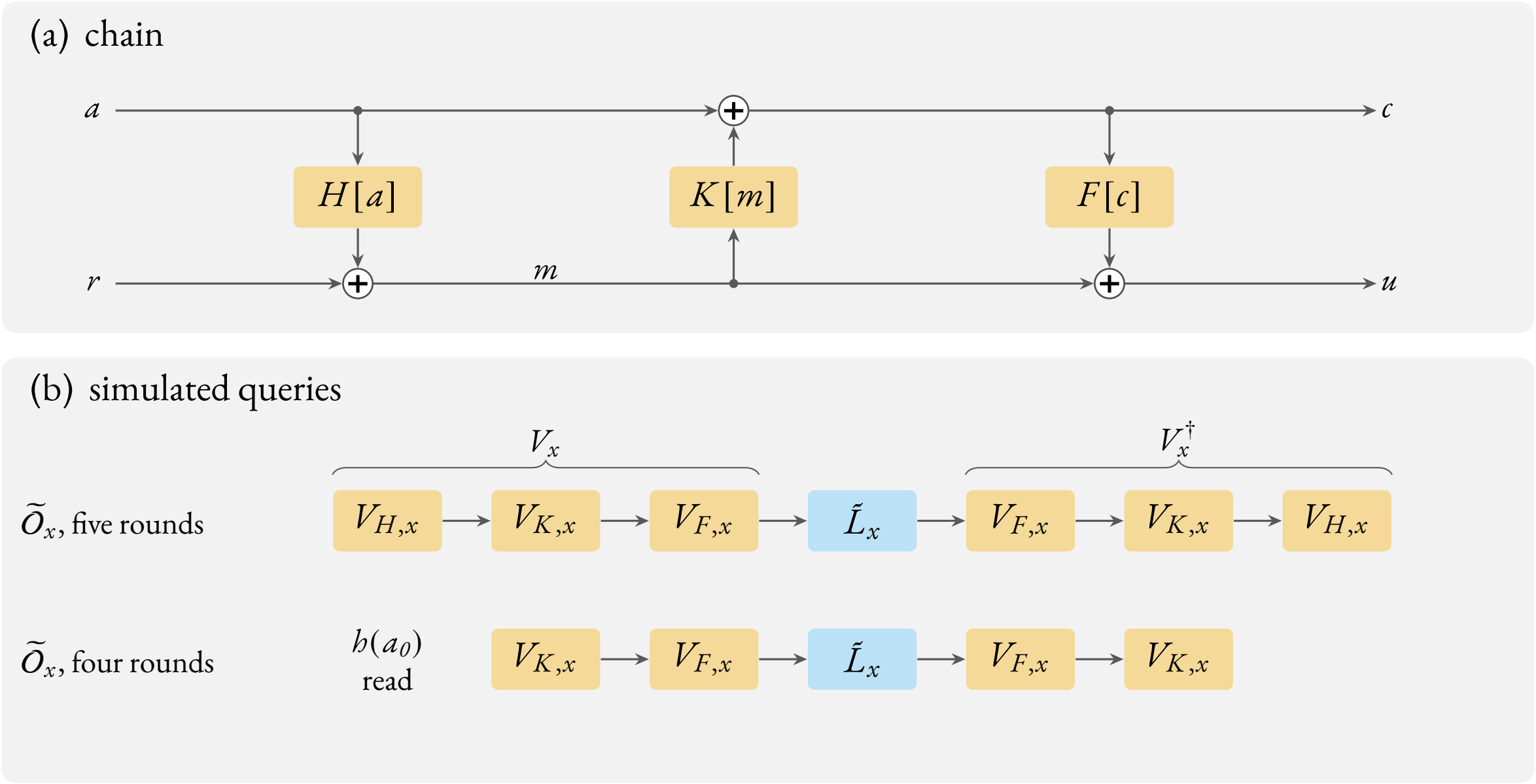

All three inner round functions are compressed in this proof, with respective tables $H$, $K$ and $F$ (\cref{fig:feistel}b, \cref{fig:chain}a). So, a chain consists of the three cells that one evaluation of $\LR_3$ uses, and it plays the role of the path of \cref{def:path}. When $D=\phi$, we have $\pi(x)=(x_L+G_1(x_R),x_R)$ and $\omega^{-1}(y)=(y_L+G_2(y_R),y_R)$, since $\RoundLeft_{G_1}$ and $\RoundLeft_{G_2}$ are involutions. Thus, when $D=\phi$ the twirl does not change right halves. We use this fact in \cref{sec:lr5-tests}, both for the probabilities of the tests and for an example of a chain that the tests cannot exclude.

\subsection{Forest records and the reference experiment}\label{sec:lr5-ref}

Our aim is a $\rho$-restriction that is unchanged when inputs and outputs are exchanged, and that leaves many legal answers in either direction. We define it through a graph. We associate one edge with each pair of the database, between the right half of its input and the right half of its output. A repeated right half then gives two edges at the same vertex. We allow this, and we exclude cycles instead.

\begin{definition}\label{def:forest}
The \emph{graph} of a partial injection $I=\{x_i\mapsto y_i\}$ on $\D^2$ has two disjoint copies of $\D$ as vertex sets, the input side and the output side, and one edge for each pair, between $x_{i,R}$ on the input side and $y_{i,R}$ on the output side. A \emph{forest record} is a partial injection whose graph is a forest, counting parallel edges as a cycle; this condition is the $\rho$-restriction for five rounds. For a forest record $I$ and a point $x\notin\dom(I)$, an answer $y$ is \emph{$(I,x)$-legal} if $I_{x\mapsto y}:=I[x\mapsto y]$ is a forest record, and $I_{x\mapsto y}$ is then called an \emph{extension} of $I$ at $x$. As for four rounds, we just say `legal' when $(I,x)$ is clear from the context. The set of $(I,x)$-legal answers and its size are
\[
Y_{I,x}:=\bigl\{y\in\D^2:\ I_{x\mapsto y}\text{ is a forest record}\bigr\},\qquad d_{I,x}:=|Y_{I,x}| .
\]
\end{definition}

\begin{figure}[t]
\centering
\begin{tikzpicture}[
    font=\small,
    vertex/.style={circle,fill=OIblue!25,minimum size=6.5mm,inner sep=1pt},
    edge/.style={draw=black!65,line width=0.7pt},
    title/.style={anchor=west,font=\normalsize},
    panel/.style={fill=black!5,rounded corners=4pt},
    lab/.style={font=\footnotesize,inner sep=1.5pt},
  ]
\path[use as bounding box] (0,0.9) rectangle (\linewidth,-2.75);
\newcommand{\panel}[1]{\fill[panel] (0,0.9) rectangle (7.6,-2.75);
  \node[title] at (0.15,0.55) {#1};}
\newcommand{\recgraph}{\node[lab] at (1.8,0.1) {input right halves};
  \node[lab] at (5.8,0.1) {output right halves};
  \node[vertex] (a) at (1.8,-0.65) {$r$};
  \node[vertex] (b) at (1.8,-2.05) {$r'$};
  \node[vertex] (c) at (5.8,-0.65) {$u$};
  \node[vertex] (d) at (5.8,-2.05) {$u'$};
  \draw[edge] (a) -- node[lab,above] {$i$} (c);
  \draw[edge] (a) -- node[lab,pos=0.8,above] {$j$} (d);
  \draw[edge] (b) -- node[lab,pos=0.2,above] {$k$} (c);}
\begin{scope}
  \panel{(a)\ \ path}
  \recgraph
\end{scope}
\begin{scope}[xshift={\linewidth-7.6cm}]
  \panel{(b)\ \ cycle}
  \recgraph
  \draw[edge,draw=OIvermillion,dashed] (b) -- node[lab,below] {new edge} (d);
\end{scope}
\end{tikzpicture}
\caption{The graph of a record (\cref{def:forest}), with one edge per recorded pair between its input and output right halves. Edge $i$ shares its input vertex with $j$ and its output vertex with $k$. (a) A path, allowed: the two leaf edges $j$ and $k$ force their planted chains (\cref{lem:cover}), after which $i$ becomes a leaf. (b) A fourth edge closes a cycle and is excluded. Crossing lines do not denote a vertex.}\label{fig:forest}
\end{figure}
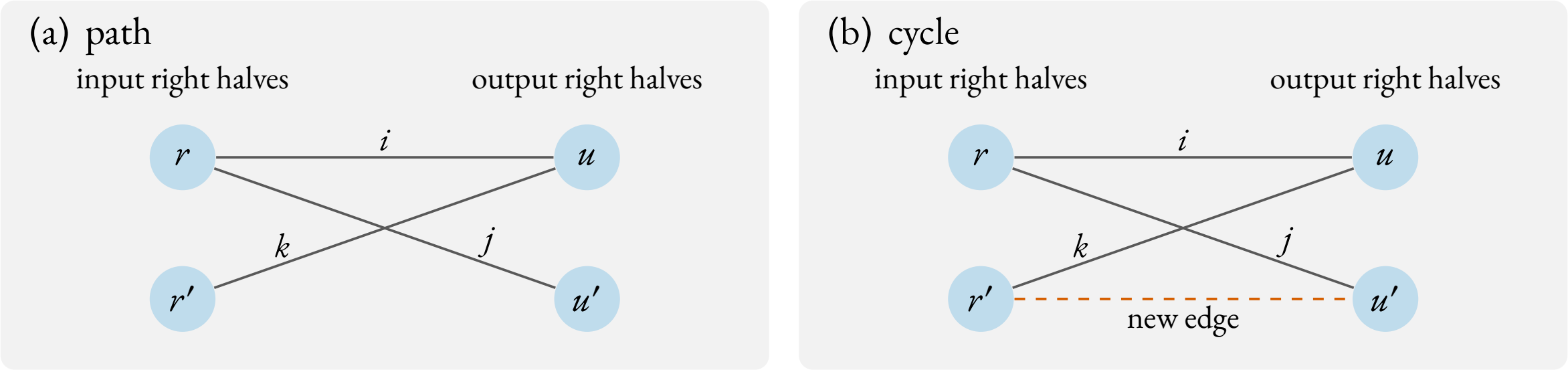

In this section, a record is always a forest record. The forest condition is preserved when a pair is deleted, since deleting an edge from a forest leaves a forest. It is also preserved by the reversal $I\mapsto I^{-1}$, which exchanges the two sides of the graph. Repeated right halves on either side are allowed; only cycles are excluded (\cref{fig:forest}). Unlike for four rounds, the set $Y_{I,x}$ depends on the point $x$, through the vertex $x_R$ of the new edge. The next lemma shows that most answers are legal.

\begin{lemma}\label{lem:forestcount}
For a forest record $I$ with $s:=|I|$ pairs and $x\notin\dom(I)$,
\begin{equation}\label{d}
d_{I,x}\ge M(M-s).
\end{equation}
The same bound holds for an inverse query at an output $y\notin\im(I)$, i.e., the number $d_{I^{-1},y}$ of $(I^{-1},y)$-legal inputs is at least $M(M-s)$.
\end{lemma}

\begin{sketch}{app:lr5-oracles}
At most $s$ vertices on the output side carry an edge. An answer whose right half is one of the other $M-s$ vertices adds an edge that ends at a vertex of degree zero, so it closes no cycle, and its left half is arbitrary. Applying this to the reversed record gives the statement for inverse queries.
\end{sketch}

The reference experiment is defined as for four rounds, with forest records in place of the records of \cref{def:record}, and with a reference query in each direction. The forward reference query has the same three steps as before. The inverse reference query is obtained from it by reversing the record before and after the query.

\begin{definition}\label{def:lr5-ref}
The \emph{forest record register} has the forest records as an orthonormal basis, initially $\ket\emptyset$; the oracle that holds it is the \emph{auxiliary oracle}. For a point $x$, the \emph{sector} with base $I$, where $x\notin\dom(I)$, is the span of $\ket I$ and the $\ket{I_{x\mapsto y}}$ for $y\in Y_{I,x}$, and the \emph{uniform extension} is $\ket{+_{I,x}}:=d_{I,x}^{-1/2}\sum_{y\in Y_{I,x}}\ket{I_{x\mapsto y}}$. Let $C_x$ exchange $\ket I$ and $\ket{+_{I,x}}$ in each sector, fixing their orthogonal complement, and act as the identity if $d_{I,x}=0$. Let $L_x$ add $I(x)$ to the response register when $x\in\dom(I)$, and act as the identity otherwise. The \emph{forward reference query} is $\Orb_x:=C_xL_xC_x$, the \emph{reversal} is $\FI\ket I:=\ket{I^{-1}}$, the \emph{inverse reference query} is $\Orb^-_x:=\FI\Orb_x\FI$, and
\[
\Orb^\pm:=\sum_{d,x}\ket{d,x}\bra{d,x}\otimes\Orb^{(d)}_x,\qquad\Orb^{(0)}_x:=\Orb_x,\ \Orb^{(1)}_x:=\Orb^-_x .
\]
The \emph{reference experiment}, or \emph{experiment $\rho$}, starts in $\psi_0:=A_0\ket0\otimes\ket\emptyset$ and alternates the adversary's unitaries with $\Orb^\pm$; $\psi_t$ is its state after $t$ query slots, or after any adversary gates before the next slot.
\end{definition}

Thus, a forward reference query at $x$ adds a pair $x\mapsto y$ in uniform superposition over the legal answers $y$ if there is no pair at $x$, answers the query from the record, and applies $C_x$ again. An inverse reference query at $x$ does the same in the reversed record, where $x$ is an input. So, in the record itself it adds a pair $z\mapsto x$ in uniform superposition over the $(I^{-1},x)$-legal inputs $z$, and it returns $I^{-1}(x)$. Undefined vectors, defined vectors and zero-sum vectors are defined as in \cref{def:zerosum}, with the legal answers of \cref{def:forest}, and \cref{fig:sector} applies unchanged.

\begin{lemma}\label{lem:forestsector}
The sectors at $x$ partition the forest record basis. The reference queries are unitary and change the record size by at most one. In every sector used through query slot $q$, $d_{I,x}>0$, $C_x$ sends an undefined vector to the uniform extension and fixes every defined zero-sum vector, and $\Orb_x$ fixes the uniform extension.
\end{lemma}

\begin{sketch}{app:lr5-oracles}
Deleting the pair at $x$ from a forest record leaves a forest record, which is the base of its sector, so the argument of \cref{lem:sector} applies. Reversal permutes the record basis and preserves sizes; so the inverse queries are unitary as well, and all sizes after $t$ slots are at most $t$. Then $d_{I,x}>0$ by \cref{lem:forestcount}.
\end{sketch}

As for four rounds, the auxiliary oracle need not implement a permutation, and the proof does not use such a property. In particular, we do not claim that experiment $\rho$ simulates a random permutation. What the proof uses is that experiment $\rho$ is the same unitary process in the comparison with simulation $\phi$ and in the comparison with simulation $\upsilon$.

\subsection{The two simulations}\label{sec:lr5-real}

Simulation $D$ keeps the twirl in an ordinary register, and the three functions $h,k,f$ in the compressed tables $H$, $K$ and $F$ (\cref{def:cells}). Recall that $T$ is the reflection that exchanges the empty state $\ket\bot$ of a cell with its uniform state $\ket+$. A simulated forward query at $x$ acts in three steps. It applies $T$ to the three cells on the chain from $\pi(x)$, one after the other, which decompresses them; it adds the answer to the response register; and it applies $T$ to the three cells again, in the opposite order, which compresses them. A simulated inverse query is obtained from a forward query by a symmetry of the environment, called the flip, which exchanges the tables $H$ and $F$. Throughout, a tilde marks an object of the simulations whose counterpart in experiment $\rho$ is written without the tilde.

\begin{definition}\label{def:lr5-real}
Let $D$ be one of the two distributions $\phi$ and $\upsilon$ of the twirl. The \emph{environment} consists of a register holding the twirl $\tau=(\pi,\omega)$ and three tables $H,K,F$ (\cref{def:cells}). Its initial state is $\sum_\tau\sqrt{D(\tau)}\ket\tau\ket{\emptyset,\emptyset,\emptyset}$. For a query point $x$, with $\pi(x)=(a,r)$, let $V_{H,x}$ apply $T$ to the cell $H[a]$; if $H[a]$ is occupied, let $V_{K,x}$ apply $T$ to $K[m]$ with $m:=r+H[a]$, and otherwise act as the identity; if also $K[m]$ is occupied, let $V_{F,x}$ apply $T$ to $F[c]$ with $c:=a+K[m]$, and otherwise act as the identity. Put $V_x:=V_{F,x}V_{K,x}V_{H,x}$. Let $\tilde L_x$ add $\omega(c,m+F[c])$ to the response register if the chain from $\pi(x)$ is complete, that is, if all three selected cells are occupied, and act as the identity otherwise, and let $Q_x$ be the projector onto the tables in which this chain is complete. The \emph{simulated forward query} is
\[
\phys_x:=V_x^\dagger\tilde L_xV_x .
\]
The \emph{flip} is the basis permutation
\[
\Theta\ket{\pi,\omega}\ket{H,K,F}:=\ket{\omega^{-1},\pi^{-1}}\ket{F,K,H},
\]
the \emph{simulated inverse query} is $\phys^{(1)}_x:=\Theta\phys_x\Theta$, and $\phys^\pm:=\sum_{d,x}\ket{d,x}\bra{d,x}\otimes\phys^{(d)}_x$ with $\phys^{(0)}_x:=\phys_x$. \emph{Simulation $D$} alternates the adversary's unitaries with $\phys^\pm$; $\tilde\psi_{D,t}$ is its state at the same points as $\psi_t$. We call it the \emph{Feistel simulation} when $D=\phi$ and the \emph{ideal simulation} when $D=\upsilon$.
\end{definition}

We first check that these operators are unitary. Each of $V_{H,x},V_{K,x},V_{F,x}$ is a selected reflection in the sense of \cref{def:selector}: its selector reads the query point, the twirl and the cells decompressed before it, and none of these is its target cell. So, each of them is a Hermitian involution, and $V_x$ is unitary. The operators $\tilde L_x$ and $\Theta$ permute the computational basis, and $\Theta^2=1$. So, all simulated queries are unitary. As in~\eqref{eq:Apiece}, $\tilde L_x$ acts as the identity off the range of $Q_x$, so $\tilde L_x-1=(\tilde L_x-1)Q_x$ and $\norm{\tilde L_x-1}\le2$.

\begin{lemma}\label{lem:lr5-exact}
For each choice of $D$, simulation $D$ gives the adversary the same output probability as the bidirectional oracle of the random permutation $P_\tau$ with $\tau\sim D$ and $h,k,f$ uniform, both directions being answered by the same permutation. For $D=\phi$ this is $\LR_5$, and for $D=\upsilon$ it is a uniform permutation.
\end{lemma}

\begin{sketch}{app:lr5-oracles}
As in \cref{lem:exact}, the simulated forward query is the ordinary query to $P_\tau$ conjugated by the unitary $T_{\rm all}$ that applies $T$ to every cell of the three tables: on truth tables, the three selected reflections expose $h(a)$, $k(m)$ and $f(c)$ in turn. The flip exchanges the tables $H$ and $F$ and replaces the twirl by $(\omega^{-1},\pi^{-1})$. This turns the network into its inverse, because every round is an involution. So $\Theta\phys_x\Theta$ answers $P_\tau^{-1}(x)$, from the same registers as the forward query.
\end{sketch}

Both distributions are invariant under the flip of the twirl, $\tau\mapsto(\omega^{-1},\pi^{-1})$. When $D=\phi$, the flip maps $(\RoundLeft_{G_1},\RoundLeft_{G_2})$ to $(\RoundLeft_{G_2},\RoundLeft_{G_1})$, since each round is an involution, and $G_1$ and $G_2$ are independent with the same distribution. When $D=\upsilon$, the flip maps a pair of independent uniform permutations to another such pair. This invariance is not needed for \cref{lem:lr5-exact}. We use it in \cref{lem:flipJ}, where it lets one comparison map serve both directions.

\subsection{Tests and extra chains}\label{sec:lr5-cover}\label{sec:lr5-tests}

The comparison map of \cref{sec:lr5-plant} writes one chain for each pair of the record, which we call the \emph{planted chain} of the pair. The same tables may also contain a chain that is formed by cells of the planted chains of different pairs. We call a chain in the tables that is not a planted chain an \emph{extra chain}. Our aim in this subsection is to define a test on the twirl that excludes as many extra chains as possible. Not all of them can be excluded, and in \cref{sec:lr5-plant} we show that the remaining ones do no harm: the occupied cells can be divided into chains in only one way.

For a forest record $I=\{x_i\mapsto y_i\}$ and a twirl $\tau$ we write
\[
\pi(x_i)=(a_i,r_i),\qquad\omega^{-1}(y_i)=(c_i,u_i).
\]
So, $(a_i,r_i)$ is the input of the three inner rounds for pair $i$, and $(c_i,u_i)$ is their output. The planted chain of pair $i$ has these two endpoints. By~\eqref{chain}, it consists of the cells $H[a_i]$, $K[m_i]$ and $F[c_i]$ for some middle $m_i$, and the entry of its $K$ cell is $a_i+c_i$.

\begin{definition}\label{def:lr5-tests}
The \emph{test} $W_I$ on the twirl requires:
\begin{enumerate}[label=(\roman*)]
\item the $a_i$ are distinct, and the $c_i$ are distinct;
\item for all $i$ and all $j,k$ different from $i$, $a_i+c_i\ne a_j+c_k$, unless
\begin{equation}\label{exempt}
x_{i,R}=x_{j,R}\qquad\text{and}\qquad y_{i,R}=y_{k,R}.
\end{equation}
\end{enumerate}
An equality excused by~\eqref{exempt} is \emph{exempt}.
\end{definition}

Condition~(i) makes the planted chains of different pairs use different cells of $H$ and different cells of $F$. Condition~(ii) concerns the extra chains. The cells $H[a_j]$, $K[m_i]$ and $F[c_k]$ form a chain when $c_k=a_j+K[m_i]$, i.e., when $a_i+c_i=a_j+c_k$. If $j=i$, this equality gives $c_k=c_i$, and so $k=i$ by condition~(i); in the same way, $k=i$ gives $j=i$. So, an extra chain through $K[m_i]$ has $j\ne i$ and $k\ne i$, and condition~(ii) forbids it unless the equality is exempt.

The exemption is needed because some extra chains cannot be excluded. The reason is the following. Suppose that the adversary has learned a pair $x_i\mapsto y_i$. It then queries forward at $x_j:=x_i+(\delta,0)$ and inversely at $y_k:=y_i+(\delta,0)$, for some $\delta\ne0$. When $D=\phi$ the twirl does not change right halves, so $a_j=a_i+\delta$ and $c_k=c_i+\delta$, and thus $a_i+c_i=a_j+c_k$ for every choice of $G_1,G_2$. The three edges form the path of \cref{fig:forest}a, so the record is a forest record. We therefore tolerate this extra chain instead of trying to make it unlikely, and the exemption~\eqref{exempt} describes this situation: pair $j$ shares its input right half, and pair $k$ its output right half, with pair $i$. For $j=k$ the exemption would need two parallel edges, which a forest record does not have, so $a_i+c_i=a_j+c_j$ is always forbidden.

\begin{lemma}\label{lem:lr5-tests}
The tests are preserved when a pair is deleted, and invariant under simultaneous reversal of the record and flip of the twirl. Every forbidden equality has probability at most $2/M$ for either distribution $D$. For a forest record of size $n\le q+1$, $\Pr_D[W_I]\ge1/2$; and for a forest record $I$ of size $s=n-1$, a point $x\notin\dom(I)$ and an $(I,x)$-legal answer $y$,
\begin{equation}\label{prob}
p_W(I,x,y):=\Pr_D[W_{I_{x\mapsto y}}\mid W_I]\ge1-12n^2/M .
\end{equation}
We write $p_W(y)$ when $(I,x)$ is clear from the context.
\end{lemma}

\begin{sketch}{app:lr5-map}
Deleting a pair removes conditions. Reversal together with the flip exchanges $a_i$ and $c_i$ for every $i$, which maps the conditions, and the exemption~\eqref{exempt}, to themselves. When $D=\phi$, a nonexempt equality involves one of the values $G_1(x_{i,R})$, $G_2(y_{i,R})$ exactly once, so it holds with probability $1/M$; when $D=\upsilon$ the bound is $2/M$. A record of size $n$ has at most $n^3$ conditions, and its last pair is involved in at most $3n^2$ of them, which gives the two bounds after conditioning on an event of probability at least $1/2$.
\end{sketch}

We condition on the test of a fixed record, and not on a transcript observed by the adversary. The conditioning is part of the definition of the comparison map, and it does not change either simulation. The forest condition alone would not guarantee positive conditional probabilities for records of every size. The range~\eqref{eq:fiveRange} does, since it gives $\Pr_D[W_I]\ge1/2$ for every record of size at most $q+1$.

\subsection{The comparison map and its unique cover}\label{sec:lr5-plant}

We can now define the comparison map. For fixed $D$, it draws the twirl from $D$ conditioned on the test, and it writes the planted chain of each pair of the record. The pair does not determine the middle of its chain, since $m_i=r_i+h(a_i)$ and $h(a_i)$ is uniform. So, the map takes the middles in uniform superposition over distinct values. To prove that the map preserves norms we recover the record from the tables, and for this we divide the occupied cells into chains.

\begin{definition}\label{def:cover}
A \emph{cover} of three tables is a partition of all their occupied cells into complete chains, each using one cell from each table. It need not include every complete chain present in the tables.
\end{definition}

\begin{definition}\label{def:lr5-J}
The \emph{comparison map} $J=J_D$ is the linear map on the span of forest records of size at most $q+1$ given, for a record $I$ of size $s$, by
\[
J\ket I:=\sum_\tau\sqrt{\Pr_D[\tau\mid W_I]}\;\ff Ms^{-1/2}\sum_{(m_i)}\ket\tau\ket{H,K,F},
\]
where the inner sum runs over the $\ff Ms$ assignments of distinct middles $m_i$ to the labelled pairs of $I$, and the tables contain exactly the \emph{planted} entries
\begin{equation}\label{plant}
H[a_i]=r_i+m_i,\qquad K[m_i]=a_i+c_i,\qquad F[c_i]=m_i+u_i .
\end{equation}
\end{definition}

For each pair $i$, the planted entries form the planted chain of the pair: by~\eqref{chain}, they form a chain with middle $m_i$ whose endpoints are $\pi(x_i)$ and $\omega^{-1}(y_i)$. The tables are well defined because the $a_i$, the $m_i$ and the $c_i$ are each distinct on the support of the test. We call a triple of tables $(H,K,F)$ that is obtained in this way, from a record $I$, a twirl that passes the test $W_I$ and distinct middles, a \emph{planted triple} of $I$. The planted chains use every occupied cell of a planted triple once, so they form a cover of it. The map $J$ acts as the identity on the adversary's registers, and the image of the empty record is the initial environment of \cref{def:lr5-real}. The next lemma shows that a planted triple has no other cover.

\begin{lemma}\label{lem:cover}
On every planted triple there is exactly one cover. There may be other complete chains outside that cover.
\end{lemma}

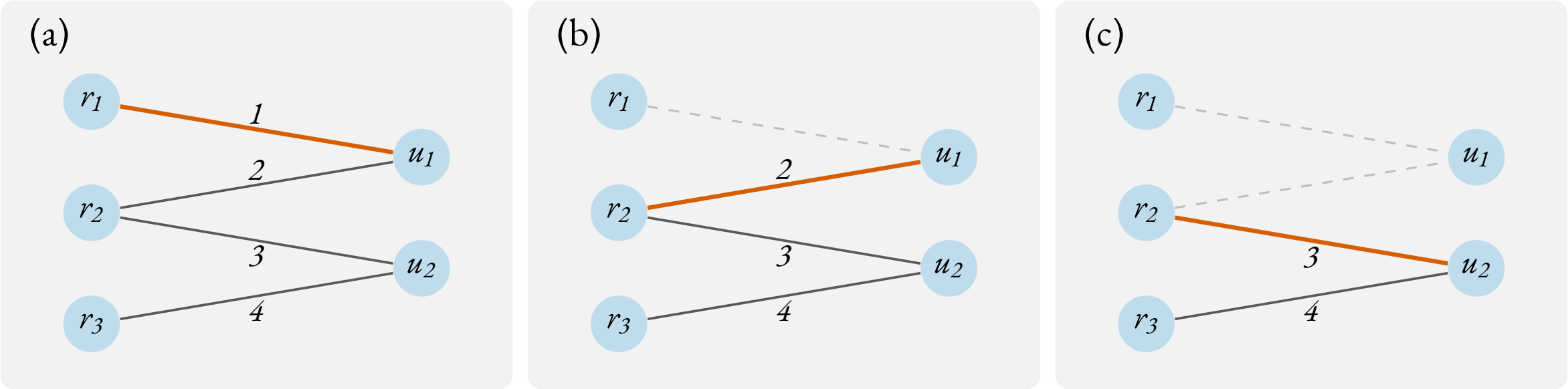
\begin{figure}[t]
\centering
\begin{tikzpicture}[
    font=\small,
    vertex/.style={circle,fill=OIblue!25,minimum size=5.6mm,inner sep=0.5pt,font=\footnotesize},
    edge/.style={draw=black!65,line width=0.7pt},
    leaf/.style={draw=OIvermillion,line width=1.2pt},
    gone/.style={draw=black!25,line width=0.6pt,dashed},
    title/.style={anchor=west,font=\normalsize},
    panel/.style={fill=black!5,rounded corners=4pt},
    lab/.style={font=\footnotesize,inner sep=1pt},
  ]
\path[use as bounding box] (0,0.9) rectangle (\linewidth,-2.95);
\pgfmathsetmacro{\pw}{(\linewidth/1cm-0.3)/3}
\newcommand{\panel}[1]{\fill[panel] (0,0.9) rectangle (\pw,-2.95);
  \node[title] at (0.15,0.55) {#1};}
\newcommand{\vertices}{\node[vertex] (r1) at (0.9,-0.1) {$r_1$};
  \node[vertex] (r2) at (0.9,-1.2) {$r_2$};
  \node[vertex] (r3) at (0.9,-2.3) {$r_3$};
  \node[vertex] (u1) at ({\pw-0.9},-0.65) {$u_1$};
  \node[vertex] (u2) at ({\pw-0.9},-1.75) {$u_2$};}
\begin{scope}
  \panel{(a)}
  \vertices
  \draw[leaf] (r1) -- node[lab,above] {$1$} (u1);
  \draw[edge] (r2) -- node[lab,above] {$2$} (u1);
  \draw[edge] (r2) -- node[lab,below] {$3$} (u2);
  \draw[edge] (r3) -- node[lab,below] {$4$} (u2);
\end{scope}
\begin{scope}[xshift={(\pw+0.15)*1cm}]
  \panel{(b)}
  \vertices
  \draw[gone] (r1) -- (u1);
  \draw[leaf] (r2) -- node[lab,above] {$2$} (u1);
  \draw[edge] (r2) -- node[lab,below] {$3$} (u2);
  \draw[edge] (r3) -- node[lab,below] {$4$} (u2);
\end{scope}
\begin{scope}[xshift={(2*\pw+0.3)*1cm}]
  \panel{(c)}
  \vertices
  \draw[gone] (r1) -- (u1);
  \draw[gone] (r2) -- (u1);
  \draw[leaf] (r2) -- node[lab,below] {$3$} (u2);
  \draw[edge] (r3) -- node[lab,below] {$4$} (u2);
\end{scope}
\end{tikzpicture}
\caption{Peeling a forest record with four pairs, as in the proof of \cref{lem:cover}. (a) Edge $1$ is a leaf at its input vertex $r_1$: no other pair shares $r_1$, so no exempt equality can involve it as in~\eqref{exempt}, and every cover contains its planted chain. (b) After its three cells are removed, edge $2$ is a leaf at $u_1$. (c) Then edge $3$ is a leaf at $r_2$, and finally edge $4$ is alone. The forced chain at each stage is drawn thick; removed pairs are dashed.}\label{fig:peel}
\end{figure}

\begin{sketch}{app:lr5-map}
In any cover, the chain through $K[m_i]$ uses some $H[a_j]$ and some $F[c_k]$ with $a_i+c_i=a_j+c_k$. Unless $j=k=i$, the test allows this only if the equality is exempt, that is, if pair $j$ shares its input right half, and pair $k$ its output right half, with pair $i$. Now take a pair whose edge ends at a leaf of the forest (\cref{fig:peel}). No other pair shares that right half, so no exemption applies, and every cover contains the planted chain of this pair. Removing the pair leaves a smaller forest record with its planted tables, and induction on the size forces every chain of the cover to be planted.
\end{sketch}

The unique cover lets us recover the record. Given the twirl and the tables, we read the cells along each chain of the cover, which gives the two endpoints and the middle of the chain. We then undo the twirl, which gives the pair. So, the comparison map sends different records to orthogonal vectors.

\begin{lemma}\label{lem:lr5-iso}
The comparison map $J$ preserves norms on the span of forest records of size at most $q+1$.
\end{lemma}

\begin{sketch}{app:lr5-map}
By \cref{lem:cover}, a basis state in the support of $J\ket I$ determines the cover of its tables. Reading the cells along each chain of the cover gives its endpoints and its middle, and undoing the twirl gives the recorded pair. So different records, and different assignments of the middles, give disjoint supports, and each column has norm one.
\end{sketch}

Thus, $J_D^\dagger J_D$ is the identity on the span of forest records of size at most $q+1$, for either $D$. So, the bridge condition of the overview holds on this whole space. No filter is needed and no component of the reference state is removed, i.e., the third obstacle of the overview does not arise for five rounds. The last property of the comparison map relates the two directions of a query. The reversal $\FI$ acts on the record register, and the flip $\Theta$ acts on the environment; the next lemma shows that $J$ turns the first into the second.

\begin{lemma}\label{lem:flipJ}
$\Theta J=J\FI$.
\end{lemma}

\begin{sketch}{app:lr5-map}
Reverse the record and flip the twirl, keeping the middles. The two endpoints of each chain are exchanged, so the planted entries~\eqref{plant} of $I^{-1}$ are those of $I$ with the tables $H$ and $F$ exchanged. The test and both distributions of the twirl are invariant under the flip (\cref{lem:lr5-tests}), so the amplitudes agree.
\end{sketch}

\subsection{One query}\label{sec:lr5-est}

Our aim in this subsection is to bound the step error of one query. As in \cref{sec:lr4-local}, we first fix a forward query point $x$ and compare the two queries separately on the three kinds of vector in a sector: undefined vectors, zero-sum vectors and uniform extensions. In each sector write $s:=|I|$ for the number of old pairs and $n:=s+1$. Throughout this subsection and \cref{app:lr5} we restrict to sectors with $s\le s_{\max}\le q$ and put
\[
n_{\max}:=s_{\max}+1,\qquad e:=n_{\max}/\sqrt M,
\]
so that $e\le1/52$ by the range~\eqref{eq:fiveRange}. Every record $I_{x\mapsto y}$ in these sectors has size at most $n_{\max}\le q+1$, so it lies in the domain of $J$. All estimates hold for sums over these sectors, with coefficients that may be vectors on the whole workspace except the fixed query registers.

\paragraph{A new input}
When the record has no pair at $x$, the simulated query should use a new cell in each of $H$, $K$ and $F$, as the comparison map does for a new pair. However, the absence of $x$ from the record does not guarantee that the three addresses on the chain from $\pi(x)$ are new. We resolve this as for four rounds. We check each address before its cell is written, and then we check the proposed answer (\cref{fig:discards}b). The terms that fail a check are discarded, and their norm is part of the bound.

\begin{lemma}\label{lem:lr5-new}
For every undefined vector $\xi=\sum_I\beta_I\ket I$ in these sectors,
\[
\norm{V_xJ\xi-JC_x\xi}\le9e\,\norm\xi .
\]
\end{lemma}

\begin{sketch}{app:lr5-new}
The argument follows \cref{lem:new}, with three writes instead of two. Before each write we discard the terms in which the selected address is already occupied: the address $a$ in $H$, then the new, uniform middle $m$ in $K$, then the new, uniform address $c$ in $F$. These discards cost $2\sqrt{s/M}$, $\sqrt{s/M}$ and $\sqrt{s/M}$. After the third write the proposed answer is uniform, and it is illegal or fails the test on a fraction at most $s/M+12e^2$. The remaining terms are those of $JC_x\xi$, with amplitude $M^{-3/2}$ in the simulation against $[d_{I,x}(M-s)\,p_W(I,x,y)]^{-1/2}$ in the reference, and $d_{I,x}\ge M(M-s)$ keeps the ratio close to one (\cref{lem:forestcount}). The discards are orthogonal at the points where they are made, because deleting the cells just written recovers the old tables and, by \cref{lem:cover}, the old record.
\end{sketch}

\paragraph{An existing input}
When the record has a pair at $x$, the three cells of its planted chain are occupied, and we show that $V_x$ changes the image of a zero-sum vector only slightly. The reflection $T$ changes an occupied cell only through its uniform component, i.e., through the sum of the amplitudes over the values of the cell. For the cells $H[a]$ and $K[m]$, few values are consistent with the rest of the tables, so this sum is small. As for four rounds, the difficulty is the last cell: for $F[c]$ all $M$ values may be possible, and the amplitudes of different answers add. The zero-sum hypothesis controls this sum.

\begin{lemma}\label{lem:lr5-defined}
If $\zeta=\sum_I\sum_{y\in Y_{I,x}}\beta_{I,y}\ket{I_{x\mapsto y}}$, in these sectors, satisfies $\sum_y\beta_{I,y}=0$ in every sector, then $C_x\zeta=\zeta$ and $\norm{(V_x-1)J\zeta}\le11e\,\norm\zeta$.
\end{lemma}

\begin{sketch}{app:lr5-existing}
The reflection fixes zero-sum vectors by \cref{lem:forestsector}. Write $V_x-1$ as a telescoping sum over the three selected reflections. Once the value of $H[a]$ or of $K[m]$ is erased, at most $n_{\max}$ values remain possible, since the next address on the chain must be occupied, and \cref{lem:cell} bounds each of these two terms by $\sqrt{2n_{\max}/M}$. For the $F$ cell, the answers $y$ with the same address $\omega^{-1}(y)_L$ interfere, and \cref{lem:lr5-gram} computes their Gram matrix exactly. As in \cref{lem:defined}, the zero-sum hypothesis makes the off-diagonal contribution nonpositive, and the conditioning on the test changes the weights by $O(e)$.
\end{sketch}

\paragraph{The uniform extension and a query in either direction}
The third kind of vector is the uniform extension. By \cref{lem:lr5-new}, its image under $J$ is close to $V_xJ\xi$ for an undefined vector $\xi$, so the simulated query decompresses the three cells a second time. As for four rounds, decompressing twice almost never leaves a complete chain from $\pi(x)$: after the first decompression the selected $F$ cell is uniform, and the second one empties it again. So, the answer step $\tilde L_x$ acts almost as the identity. This matches experiment $\rho$, where $\Orb_x$ fixes the uniform extension (\cref{lem:forestsector}).

\begin{lemma}\label{lem:lr5-twice}
For every undefined $\xi$ in these sectors, $\norm{Q_xV_x^2J\xi}\le7e\,\norm\xi$. Here the range of $Q_x$ contains every basis state with a complete chain from $\pi(x)$, including the basis states in which this chain is an extra chain.
\end{lemma}

\begin{sketch}{app:lr5-one}
The proof of \cref{lem:lr5-new} gives a vector $\eta=V_{F,x}\eta_0$, within $4e\norm\xi$ of $V_xJ\xi$, such that the selected $F$ cell is empty in every term of $\eta_0$. Applying $V_{F,x}$ again returns $\eta_0$. No term of $\eta_0$ has a complete chain from $\pi(x)$, planted or extra, because every such chain would use that cell. The reflections $V_{H,x}$ and $V_{K,x}$ move $\eta$ by at most $2\sqrt{2n_{\max}/M}\,\norm\xi$ in total.
\end{sketch}

It remains to combine the three lemmas into a bound for a complete query, in either direction. An inverse query is a forward query in the flipped network, so the main work is the forward query, and \cref{lem:flipJ} then transfers the bound. Moreover, the comparison map does not depend on the query point. So, the bound for a fixed direction and a fixed query point extends to a query whose direction and point are in superposition.

\begin{lemma}\label{lem:fivequery}
For every reference vector $\psi$ supported on forest records of size at most $t<q$, and coherent choices of the direction and the query point,
\[
\norm{(\phys^\pm J-J\Orb^\pm)\psi}\le52\,\frac{t+1}{\sqrt M}\,\norm\psi .
\]
\end{lemma}

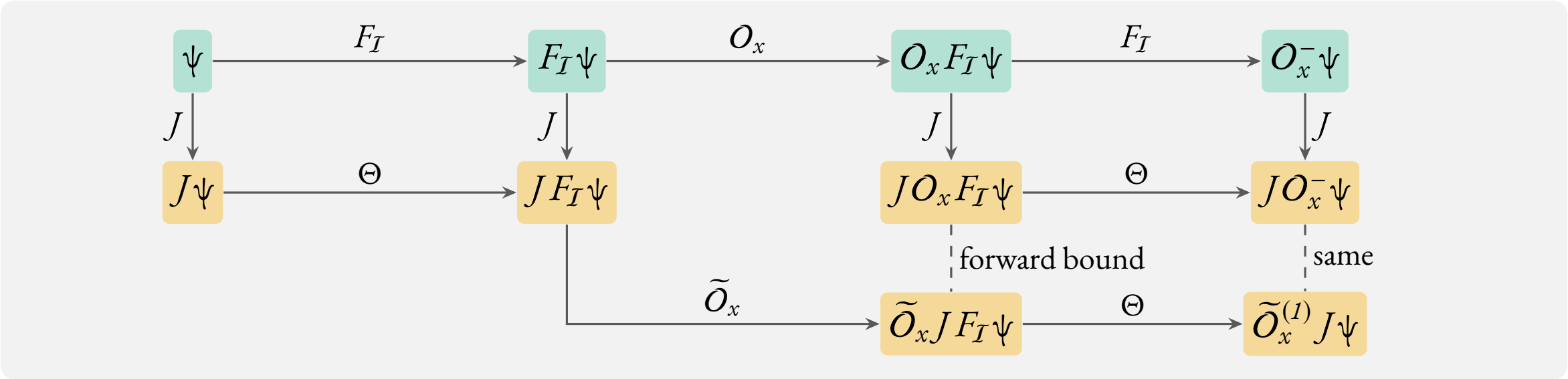
\begin{figure}[t]
\centering
\begin{tikzpicture}[
    font=\small,
    >={Stealth[length=4pt,width=3.4pt]},
    wire/.style={->,draw=black!65,line width=0.6pt},
    dist/.style={draw=black!65,line width=0.6pt,dashed},
    rd/.style={rounded corners=2pt,minimum height=6.2mm,inner sep=2.5pt},
    rs/.style={rd,fill=OIgreen!30},
    qs/.style={rd,fill=OIorange!40},
    panel/.style={fill=black!5,rounded corners=4pt},
    lab/.style={font=\footnotesize,inner sep=2pt},
  ]
\path[use as bounding box] (0,0.45) rectangle (\linewidth,-3.3);
\fill[panel] (0,0.45) rectangle (\linewidth,-3.3);
\def\ya{-0.15}\def\yb{-1.45}\def\yc{-2.75}
\def\xa{1.9}\def\xb{5.6}\def\xc{9.4}\def\xd{12.9}
\node[rs] (a1) at (\xa,\ya) {$\psi$};
\node[rs] (b1) at (\xb,\ya) {$\FI\psi$};
\node[rs] (c1) at (\xc,\ya) {$\Orb_x\FI\psi$};
\node[rs] (d1) at (\xd,\ya) {$\Orb^-_x\psi$};
\node[qs] (a2) at (\xa,\yb) {$J\psi$};
\node[qs] (b2) at (\xb,\yb) {$J\FI\psi$};
\node[qs] (c2) at (\xc,\yb) {$J\Orb_x\FI\psi$};
\node[qs] (d2) at (\xd,\yb) {$J\Orb^-_x\psi$};
\node[qs] (c3) at (\xc,\yc) {$\phys_xJ\FI\psi$};
\node[qs] (d3) at (\xd,\yc) {$\phys^{(1)}_xJ\psi$};
\draw[wire] (a1) -- (b1) node[midway,lab,above] {$\FI$};
\draw[wire] (b1) -- (c1) node[midway,lab,above] {$\Orb_x$};
\draw[wire] (c1) -- (d1) node[midway,lab,above] {$\FI$};
\draw[wire] (a1) -- (a2) node[midway,lab,left] {$J$};
\draw[wire] (b1) -- (b2) node[midway,lab,left] {$J$};
\draw[wire] (c1) -- (c2) node[midway,lab,left] {$J$};
\draw[wire] (d1) -- (d2) node[midway,lab,right] {$J$};
\draw[wire] (a2) -- (b2) node[midway,lab,above] {$\Theta$};
\draw[wire] (c2) -- (d2) node[midway,lab,above] {$\Theta$};
\draw[wire] (b2) |- (c3) node[pos=0.75,lab,above] {$\phys_x$};
\draw[wire] (c3) -- (d3) node[midway,lab,above] {$\Theta$};
\draw[dist] (c2) -- (c3) node[midway,lab,right] {forward bound};
\draw[dist] (d2) -- (d3) node[midway,lab,right] {same};
\end{tikzpicture}
\caption{Inverse queries for five rounds (\cref{lem:fivequery}), for a unit reference vector $\psi$. The top row is the inverse reference query $\Orb^-_x=\FI\Orb_x\FI$, and the path through the bottom row is the simulated inverse query $\phys^{(1)}_x=\Theta\phys_x\Theta$. The comparison map turns the reversal into the flip, $\Theta J=J\FI$ (\cref{lem:flipJ}), so the only error is that of a forward query, and $\Theta$ carries it unchanged to the inverse query. Solid arrows are maps and dashed lines distances.}\label{fig:flipq}
\end{figure}

\begin{sketch}{app:lr5-one}
For a forward query the argument is that of \cref{lem:one}. On the component orthogonal to the uniform extensions, \cref{lem:lr5-new,lem:lr5-defined} match the decompression with the first reflection, the two answers agree on defined vectors (\cref{lem:inter}), and the same lemmas match the recompression with the second reflection, at a cost of $2(9+11)e$. On the uniform extensions, \cref{lem:lr5-new,lem:lr5-twice} give $2(9+7)e$, and the two costs combine to at most $52e$. For an inverse query, \cref{lem:flipJ} gives
\[
\Theta\phys_x\Theta J-J\FI\Orb_x\FI=\Theta\bigl(\phys_xJ-J\Orb_x\bigr)\FI,
\]
and the involutions $\Theta$ and $\FI$ preserve norms and record sizes (\cref{fig:flipq}). So the inverse block satisfies the same bound, and the controlled query costs no factor for the direction.
\end{sketch}

\subsection{Proof of Theorem 2}\label{sec:lr5-proof}

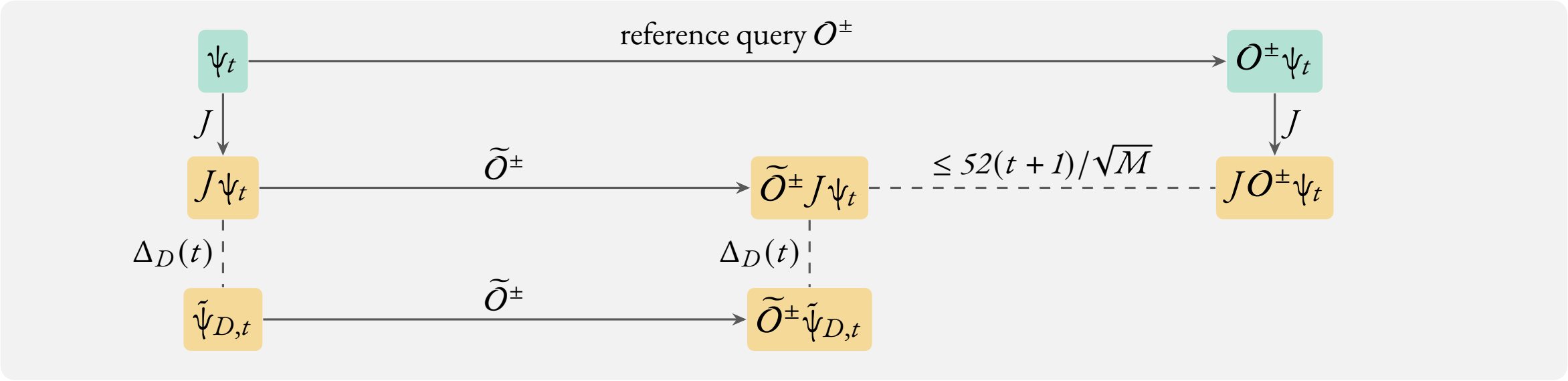
\begin{figure}[t]
\centering
\begin{tikzpicture}[
    font=\small,
    >={Stealth[length=4pt,width=3.4pt]},
    wire/.style={->,draw=black!65,line width=0.6pt},
    dist/.style={draw=black!65,line width=0.6pt,dashed,rounded corners=3pt},
    rd/.style={rounded corners=2pt,minimum height=6.2mm,inner sep=2.5pt},
    rs/.style={rd,fill=OIgreen!30},
    qs/.style={rd,fill=OIorange!40},
    panel/.style={fill=black!5,rounded corners=4pt},
    lab/.style={font=\footnotesize,inner sep=2pt},
  ]
\path[use as bounding box] (0,0.45) rectangle (\linewidth,-3.3);
\fill[panel] (0,0.45) rectangle (\linewidth,-3.3);
\def\ya{-0.15}\def\yb{-1.4}\def\yc{-2.7}
\def\xa{2.2}\def\xb{8.0}\def\xc{12.6}
\node[rs] (p0) at (\xa,\ya) {$\psi_t$};
\node[rs] (p1) at (\xc,\ya) {$\Orb^\pm\psi_t$};
\node[qs] (j0) at (\xa,\yb) {$J\psi_t$};
\node[qs] (q0) at (\xb,\yb) {$\phys^\pm J\psi_t$};
\node[qs] (j1) at (\xc,\yb) {$J\Orb^\pm\psi_t$};
\node[qs] (r0) at (\xa,\yc) {$\tilde\psi_{D,t}$};
\node[qs] (r1) at (\xb,\yc) {$\phys^\pm\tilde\psi_{D,t}$};
\draw[wire] (p0) -- (p1) node[midway,lab,above] {reference query $\Orb^\pm$};
\draw[wire] (p0) -- (j0) node[midway,lab,left] {$J$};
\draw[wire] (p1) -- (j1) node[midway,lab,right] {$J$};
\draw[wire] (j0) -- (q0) node[midway,lab,above] {$\phys^\pm$};
\draw[wire] (r0) -- (r1) node[midway,lab,above] {$\phys^\pm$};
\draw[dist] (q0) -- (j1) node[midway,lab,above] {$\le52(t+1)/\sqrt M$};
\draw[dist] (j0) -- (r0) node[midway,lab,left] {$\Delta_D(t)$};
\draw[dist] (q0) -- (r1) node[midway,lab,left] {$\Delta_D(t)$};
\end{tikzpicture}
\caption{One query slot of the five-round proof (\cref{sec:lr5-proof}). The reference state $\psi_t$ is a unit vector with record sizes at most $t$, $J=J_D$, and $\Delta_D(t)=\norm{\tilde\psi_{D,t}-J\psi_t}$. The simulated query applied to the image of the reference state is within $52(t+1)/\sqrt M$ of the image of the reference query (\cref{lem:fivequery}); this is the step error. Since $\phys^\pm$ is unitary, it keeps the state of simulation $D$ at distance $\Delta_D(t)$, so the distance grows by at most $52(t+1)/\sqrt M$ per slot. Solid arrows are maps and dashed lines distances.}\label{fig:structure5}
\end{figure}

We now derive \cref{thm:five} from the lemmas. As for four rounds, the step errors of the query slots add up. The argument is simpler in two respects: the comparison map preserves norms on all forest records of size at most $q+1$, and it does not depend on the query point. So, there is no filter, no removed component, and no change of map inside a slot (\cref{fig:structure5}). For each of the two distributions $D$, we write
\[
\Delta_D(t):=\norm{\tilde\psi_{D,t}-J_D\psi_t}
\]
for the distance between the state of simulation $D$ and the image of the state of experiment $\rho$ after $t$ query slots; $\Delta_\phi(t)$ is the Feistel distance and $\Delta_\upsilon(t)$ is the ideal distance. The proof uses \cref{lem:fivequery} at each query slot and \cref{lem:lr5-exact} for the two simulations.

\begin{proof}[Proof of \cref{thm:five}]
If $q=0$ the views coincide, and if $M<104^2q^4$ the claimed upper bound exceeds $1$; so assume~\eqref{eq:fiveRange}. By \cref{lem:padding} the adversary makes exactly $q$ slots; for the auxiliary oracle of \cref{def:lr5-ref}, the answer step $L_x$ fixes the uniform response, and the two reflections $C_x$ cancel in either direction.

The comparison map $J_D$ sends the empty record to the initial environment of \cref{def:lr5-real}, so $\tilde\psi_{D,0}=J_D\psi_0$ for either distribution, i.e., $\Delta_D(0)=0$. The adversary's gates act on the workspace, so they commute with $J_D$ and preserve distances. At slot $t+1$, the reference state $\psi_t$ is a unit vector with record sizes at most $t$ (\cref{lem:forestsector}). We propagate the previous difference by the unitary $\phys^\pm$ and apply \cref{lem:fivequery} to the reference state alone (\cref{fig:structure5}):
\[
\Delta_D(t+1)\le\norm{\phys^\pm(\tilde\psi_{D,t}-J_D\psi_t)}+\norm{(\phys^\pm J_D-J_D\Orb^\pm)\psi_t}\le\Delta_D(t)+52\,\frac{t+1}{\sqrt M}.
\]
By induction, for each distribution,
\[
\Delta_D(q)\le\sum_{t=0}^{q-1}52\,\frac{t+1}{\sqrt M}=\frac{26\,q(q+1)}{\sqrt M}.
\]

The maps $J_\phi$ and $J_\upsilon$ may differ, but each of them preserves norms (\cref{lem:lr5-iso}) and acts on the record register alone. So, the acceptance probability of $J_D\psi_q$ is the same for both distributions, and equal to that of experiment $\rho$; this is the bridge condition. Both $\tilde\psi_{D,q}$ and $J_D\psi_q$ are unit vectors, so by \cref{lem:gap}(b) the acceptance probability of simulation $D$ differs from that of experiment $\rho$ by at most $\Delta_D(q)\le26q(q+1)/\sqrt M$. With \cref{lem:lr5-exact}, $\Adv^\pm_{\LR_5}(\Ac)\le\Delta_\phi(q)+\Delta_\upsilon(q)\le52q(q+1)/\sqrt M\le104q^2/\sqrt M$.
\end{proof}

The error terms of the five-round proof are listed in \cref{tab:ledger5} in \cref{app:constants}. Two features of the bound differ from four rounds. First, the comparison map preserves the norm of the whole reference state, so the conversion from distances to probabilities loses a factor two less than in~\eqref{eq:common}. Second, the extra factor $t+1$ of the four-round step error is absent: a new edge adds at most $3(t+1)^2$ test conditions, and we do not switch comparison maps between queries.

\section{Discussion and open problems}\label{sec:conclusions}

We proved that four rounds of the Luby--Rackoff construction are a quantum PRP against adaptive forward queries, up to about $2^{b/6}=N^{1/12}$ queries, and that five rounds are a quantum strong PRP against queries in both directions, up to about $2^{b/4}=N^{1/8}$ queries. The two proofs differ in how the record is recovered from the tables. In four rounds the same first-round value may be used in many evaluations. Counting the occurrences of $K[m]+c$ identifies each first half used at least three times. For one or two occurrences we also need the Fourier argument of \cref{sec:lr4-chars,sec:lr4-marks}. In five rounds the difficulty is different: forward and inverse queries can force extra chains. The forest condition lets us recover the recorded chains anyway (\cref{lem:cover}). It also leaves at least $M(M-s)$ possible answers at a new point in either direction (\cref{lem:forestcount}).

The two bounds depend on the number of queries in different ways, and the difference comes from the tests. In four rounds we bound the probability of a failed test after an insertion by counting all the tests on the extended record. The largest contribution comes from comparing two unordered pairs of indices in condition (iii) of \cref{def:lr4-tests}. There are $O((t+1)^4)$ such comparisons at query $t+1$. Taking a square root to bound the norm and summing over queries gives $O(q^3/\sqrt M)$. For five rounds we count only the tests introduced by the new edge, at most $3(t+1)^2$, and obtain $O(q^2/\sqrt M)$. Neither argument gives a matching lower bound on the advantage.

Our bounds hold for computationally unbounded adversaries, so we compare them with the number of queries of the known distinguishers. For four rounds, Hosoyamada and Iwata \cite{HI19} gave a quantum chosen-plaintext distinguisher with $O(2^{b/3})$ forward queries, a quantum version of the classical distinguisher that searches for collisions. Security against forward queries therefore ends between about $2^{b/6}$ and about $2^{b/3}$ queries. For five rounds, the non-adaptive quantum chosen-plaintext attack of \cite{CPT22} uses forward superposition queries and has quantum complexity $\Theta(2^{2b/3})$, so security against two-sided queries ends between about $2^{b/4}$ and about $2^{2b/3}$ queries. We do not know where in these ranges it ends.
\paragraph{Open problems} The following questions remain open:
\begin{itemize}[nosep]
\item better exponents for four and five rounds, through fewer comparisons per query or an addition of the errors in quadrature;
\item a four-round bound quadratic in $q$, as for five rounds, for instance through a decoder that does not need the frequency restriction;
\item quantum distinguishers for four rounds with fewer than about $2^{b/3}$ forward queries, and for five rounds with fewer queries than the attack of \cite{CPT22};
\item security of four rounds against forward in-place queries $\ket x\mapsto\ket{\varphi(x)}$, which \cref{rem:inplace} does not reduce to \cref{thm:main}.
\end{itemize}

\subsubsection{AI Disclosure} Large language models contributed substantially to this work. The author used GPT-6.3 Astra for much of the technical work on the proofs of \cref{thm:main,thm:five} and the keyed corollaries, and Claude Fable 5.2 to audit the proofs and technical results. In an earlier unpublished version, which proved that $\LR_5$ is a qPRP and $\LR_6$ is a qSPRP, Claude Opus 5.5 contributed substantially to the technical work, and GPT-6 Astra and Claude Fable 5.1 were used to audit it. Claude Opus 5.5 also helped edit the preliminary research notes and prepare the first draft of this manuscript. The author revised the manuscript with assistance from Claude Fable 5.2 and GPT-6.3 Astra. At the time of this first public posting, the author has not yet verified all the technical details.

\clearpage
\phantomsection\addcontentsline{toc}{section}{References}
\bibliographystyle{alpha}
\bibliography{refs}

@article{LR88,
  author    = {Michael Luby and Charles Rackoff},
  title     = {How to Construct Pseudorandom Permutations from Pseudorandom Functions},
  journal   = {SIAM Journal on Computing},
  volume    = {17},
  number    = {2},
  pages     = {373--386},
  year      = {1988},
  doi       = {10.1137/0217022}
}

@article{NR99,
  author    = {Moni Naor and Omer Reingold},
  title     = {On the Construction of Pseudorandom Permutations: {L}uby--{R}ackoff Revisited},
  journal   = {Journal of Cryptology},
  volume    = {12},
  number    = {1},
  pages     = {29--66},
  year      = {1999},
  doi       = {10.1007/PL00003817}
}

@inproceedings{Pat04,
  author    = {Jacques Patarin},
  title     = {Security of Random {F}eistel Schemes with 5 or More Rounds},
  booktitle = {Advances in Cryptology -- {CRYPTO} 2004},
  series    = {Lecture Notes in Computer Science},
  volume    = {3152},
  pages     = {106--122},
  publisher = {Springer},
  year      = {2004},
  doi       = {10.1007/978-3-540-28628-8_7}
}

@inproceedings{Pat03,
  author    = {Jacques Patarin},
  title     = {{L}uby--{R}ackoff: 7 Rounds Are Enough for $2^{n(1-\epsilon)}$ Security},
  booktitle = {Advances in Cryptology -- {CRYPTO} 2003},
  series    = {Lecture Notes in Computer Science},
  volume    = {2729},
  pages     = {513--529},
  publisher = {Springer},
  year      = {2003},
  doi       = {10.1007/978-3-540-45146-4_30}
}

@inproceedings{MP03,
  author    = {Ueli Maurer and Krzysztof Pietrzak},
  title     = {The Security of Many-Round {L}uby--{R}ackoff Pseudo-Random Permutations},
  booktitle = {Advances in Cryptology -- {EUROCRYPT} 2003},
  series    = {Lecture Notes in Computer Science},
  volume    = {2656},
  pages     = {544--561},
  publisher = {Springer},
  year      = {2003},
  doi       = {10.1007/3-540-39200-9_34}
}

@inproceedings{HR10,
  author    = {Viet Tung Hoang and Phillip Rogaway},
  title     = {On Generalized {F}eistel Networks},
  booktitle = {Advances in Cryptology -- {CRYPTO} 2010},
  series    = {Lecture Notes in Computer Science},
  volume    = {6223},
  pages     = {613--630},
  publisher = {Springer},
  year      = {2010},
  doi       = {10.1007/978-3-642-14623-7_33},
  note      = {Full version: Cryptology ePrint Archive, Paper 2010/301}
}

@inproceedings{KM10,
  author    = {Hidenori Kuwakado and Masakatu Morii},
  title     = {Quantum Distinguisher Between the 3-Round {F}eistel Cipher and the Random Permutation},
  booktitle = {2010 IEEE International Symposium on Information Theory ({ISIT} 2010)},
  pages     = {2682--2685},
  publisher = {IEEE},
  year      = {2010},
  doi       = {10.1109/ISIT.2010.5513654}
}

@inproceedings{KLLN16,
  author    = {Marc Kaplan and Ga{\"e}tan Leurent and Anthony Leverrier and Mar{\'i}a Naya-Plasencia},
  title     = {Breaking Symmetric Cryptosystems Using Quantum Period Finding},
  booktitle = {Advances in Cryptology -- {CRYPTO} 2016, Part {II}},
  series    = {Lecture Notes in Computer Science},
  volume    = {9815},
  pages     = {207--237},
  publisher = {Springer},
  year      = {2016},
  doi       = {10.1007/978-3-662-53008-5_8},
  note      = {Full version: arXiv:1602.05973}
}

@inproceedings{IHMSI19,
  author    = {Gembu Ito and Akinori Hosoyamada and Ryutaroh Matsumoto and Yu Sasaki and Tetsu Iwata},
  title     = {Quantum Chosen-Ciphertext Attacks Against {F}eistel Ciphers},
  booktitle = {Topics in Cryptology -- {CT-RSA} 2019},
  series    = {Lecture Notes in Computer Science},
  volume    = {11405},
  pages     = {391--411},
  publisher = {Springer},
  year      = {2019},
  doi       = {10.1007/978-3-030-12612-4_20},
  note      = {Full version: Cryptology ePrint Archive, Paper 2018/1193}
}

@inproceedings{HI19,
  author    = {Akinori Hosoyamada and Tetsu Iwata},
  title     = {4-Round {L}uby--{R}ackoff Construction is a {qPRP}},
  booktitle = {Advances in Cryptology -- {ASIACRYPT} 2019, Part {I}},
  series    = {Lecture Notes in Computer Science},
  volume    = {11921},
  pages     = {145--174},
  publisher = {Springer},
  year      = {2019},
  doi       = {10.1007/978-3-030-34578-5_6},
  note      = {Full version: Cryptology ePrint Archive, Paper 2019/243}
}

@inproceedings{BCEJ24,
  author    = {Ritam Bhaumik and Beno{\^i}t Cogliati and Jordan Ethan and Ashwin Jha},
  title     = {Mind the Bad Norms: Revisiting Compressed Oracle-Based Quantum Indistinguishability Proofs},
  booktitle = {Advances in Cryptology -- {ASIACRYPT} 2024},
  series    = {Lecture Notes in Computer Science},
  volume    = {15492},
  pages     = {215--247},
  publisher = {Springer},
  year      = {2024},
  doi       = {10.1007/978-981-96-0947-5_8},
  note      = {Full version: Cryptology ePrint Archive, Paper 2024/1478}
}

@inproceedings{Zha12,
  author    = {Mark Zhandry},
  title     = {How to Construct Quantum Random Functions},
  booktitle = {53rd Annual {IEEE} Symposium on Foundations of Computer Science ({FOCS} 2012)},
  pages     = {679--687},
  publisher = {IEEE},
  year      = {2012},
  doi       = {10.1109/FOCS.2012.37},
  note      = {Full version: Cryptology ePrint Archive, Paper 2012/182}
}

@inproceedings{Zha12b,
  author    = {Mark Zhandry},
  title     = {Secure Identity-Based Encryption in the Quantum Random Oracle Model},
  booktitle = {Advances in Cryptology -- {CRYPTO} 2012},
  series    = {Lecture Notes in Computer Science},
  volume    = {7417},
  pages     = {758--775},
  publisher = {Springer},
  year      = {2012},
  doi       = {10.1007/978-3-642-32009-5_44},
  note      = {Full version: Cryptology ePrint Archive, Paper 2012/076}
}

@article{Zha16,
  author    = {Mark Zhandry},
  title     = {A Note on Quantum-Secure {PRPs}},
  journal   = {Quantum},
  volume    = {9},
  pages     = {1696},
  year      = {2025},
  doi       = {10.22331/q-2025-04-08-1696},
  note      = {Full version: Cryptology ePrint Archive, Paper 2016/1076; arXiv:1611.05564}
}

@inproceedings{Zha19,
  author    = {Mark Zhandry},
  title     = {How to Record Quantum Queries, and Applications to Quantum Indifferentiability},
  booktitle = {Advances in Cryptology -- {CRYPTO} 2019},
  series    = {Lecture Notes in Computer Science},
  volume    = {11693},
  pages     = {239--268},
  publisher = {Springer},
  year      = {2019},
  doi       = {10.1007/978-3-030-26951-7_9},
  note      = {Full version: Cryptology ePrint Archive, Paper 2018/276}
}

@inproceedings{Unr23,
  author    = {Dominique Unruh},
  title     = {Towards Compressed Permutation Oracles},
  booktitle = {Advances in Cryptology -- {ASIACRYPT} 2023},
  series    = {Lecture Notes in Computer Science},
  volume    = {14441},
  pages     = {369--400},
  publisher = {Springer},
  year      = {2023},
  doi       = {10.1007/978-981-99-8730-6_12},
  note      = {Full version: Cryptology ePrint Archive, Paper 2023/770}
}

@inproceedings{MMW24,
  author    = {Christian Majenz and Giulio Malavolta and Michael Walter},
  title     = {Permutation Superposition Oracles for Quantum Query Lower Bounds},
  booktitle = {Proceedings of the 57th Annual {ACM} Symposium on Theory of Computing ({STOC} 2025)},
  pages     = {1508--1519},
  publisher = {ACM},
  year      = {2025},
  doi       = {10.1145/3717823.3718266},
  note      = {Full version: arXiv:2407.09655}
}

@inproceedings{ABKM22,
  author    = {Gorjan Alagic and Chen Bai and Jonathan Katz and Christian Majenz},
  title     = {Post-Quantum Security of the {E}ven--{M}ansour Cipher},
  booktitle = {Advances in Cryptology -- {EUROCRYPT} 2022},
  series    = {Lecture Notes in Computer Science},
  volume    = {13277},
  pages     = {458--487},
  publisher = {Springer},
  year      = {2022},
  doi       = {10.1007/978-3-031-07082-2_17},
  note      = {Full version: arXiv:2112.07530}
}

@inproceedings{Car25,
  author    = {Joseph Carolan},
  title     = {Compressed Permutation Oracles},
  booktitle = {Proceedings of the 58th Annual {ACM} Symposium on Theory of Computing ({STOC} 2026)},
  pages     = {150--161},
  publisher = {ACM},
  year      = {2026},
  doi       = {10.1145/3798129.3800736},
  note      = {Full version: arXiv:2509.18586; Cryptology ePrint Archive, Paper 2025/1734}
}

@misc{CM26,
  author       = {Joseph Carolan and Christian Majenz},
  title        = {Compressed Permutation Oracles Revisited},
  howpublished = {arXiv preprint arXiv:2609.28469},
  year         = {2026}
}

@misc{Kim26,
  author       = {Sunyeop Kim},
  title        = {Improved Soundness for Compressed Permutation Oracles and Tight Quantum Preimage and Collision Bounds for the Sponge},
  howpublished = {Cryptology ePrint Archive, Paper 2026/2135},
  year         = {2026}
}

@misc{BH26,
  author       = {Ritam Bhaumik and Yu-Hsuan Huang},
  title        = {Indistinguishability Lifting for Keyed Oracles, Compressed Ideal Cipher, and More Applications},
  howpublished = {Cryptology ePrint Archive, Paper 2026/2324},
  year         = {2026},
  note         = {Also arXiv:2610.04674}
}

@inproceedings{BBCJ25,
  author    = {Jyotirmoy Basak and Ritam Bhaumik and Amit Kumar Chauhan and Ravindra Jejurikar and Ashwin Jha and Anandarup Roy and Andr{\'e} Schrottenloher and Suprita Talnikar},
  title     = {Post-quantum Security of Key-Alternating {F}eistel Ciphers},
  booktitle = {Advances in Cryptology -- {ASIACRYPT} 2025, Part {I}},
  series    = {Lecture Notes in Computer Science},
  volume    = {16245},
  pages     = {446--478},
  publisher = {Springer},
  year      = {2025},
  doi       = {10.1007/978-981-95-5018-0_15},
  note      = {Full version: Cryptology ePrint Archive, Paper 2025/1603}
}

@inproceedings{SI26,
  author    = {Rentaro Shiba and Tetsu Iwata},
  title     = {Post-Quantum Security of Tweakable Key-Alternating {F}eistel Ciphers in the Multi-Key Setting},
  booktitle = {Security and Cryptography for Networks ({SCN} 2026)},
  series    = {Lecture Notes in Computer Science},
  volume    = {16810},
  pages     = {285--307},
  publisher = {Springer},
  year      = {2026},
  doi       = {10.1007/978-3-032-36264-3_15},
  note      = {Full version: Cryptology ePrint Archive, Paper 2026/1312}
}

@misc{HHMRS26,
  author       = {Yu-Hsuan Huang and Andreas H{\"u}lsing and Varun Maram and Silvia Ritsch and Abishanka Saha},
  title        = {{F}eistel Tools: Reprogramming and Query-Recording for {QRPs}},
  howpublished = {Cryptology ePrint Archive, Paper 2026/146},
  year         = {2026}
}

@misc{FLMNW26,
  author       = {Ben Foxman and Alex Lombardi and Fermi Ma and Barak Nehoran and John Wright},
  title        = {Quantum Lazy Sampling and Path Recording for Any Group},
  howpublished = {arXiv preprint arXiv:2606.30281},
  year         = {2026},
  note         = {Also Cryptology ePrint Archive, Paper 2026/1510}
}

@inproceedings{GWJML26,
  author    = {Tingting Guo and Peng Wang and Jiwu Jing and Shuping Mao and Gang Liu},
  title     = {Classical and Quantum Full Plaintext Recovery for Low-Round {F}eistel-Type Designs},
  booktitle = {Advances in Cryptology -- {CRYPTO} 2026},
  series    = {Lecture Notes in Computer Science},
  volume    = {16804},
  pages     = {468--498},
  publisher = {Springer},
  year      = {2026},
  doi       = {10.1007/978-3-032-35409-9_16},
  note      = {Full version: Cryptology ePrint Archive, Paper 2026/1040}
}

@inproceedings{CPT22,
  author    = {Maya Chartouny and Jacques Patarin and Ambre Toulemonde},
  title     = {Quantum Cryptanalysis of 5 Rounds {F}eistel Schemes and {B}enes Schemes},
  booktitle = {Codes, Cryptology and Information Security ({C2SI} 2023)},
  series    = {Lecture Notes in Computer Science},
  volume    = {13874},
  pages     = {196--203},
  publisher = {Springer},
  year      = {2023},
  doi       = {10.1007/978-3-031-33017-9_13},
  note      = {Full version: Cryptology ePrint Archive, Paper 2022/1015}
}

@inproceedings{MH25,
  author    = {Fermi Ma and Hsin-Yuan Huang},
  title     = {How to Construct Random Unitaries},
  booktitle = {Proceedings of the 57th Annual {ACM} Symposium on Theory of Computing ({STOC} 2025)},
  pages     = {806--809},
  publisher = {ACM},
  year      = {2025},
  doi       = {10.1145/3717823.3718254},
  note      = {Full version: arXiv:2410.10116}
}

@inproceedings{LM17,
  author    = {Gregor Leander and Alexander May},
  title     = {{G}rover Meets {S}imon -- Quantumly Attacking the {FX}-construction},
  booktitle = {Advances in Cryptology -- {ASIACRYPT} 2017},
  series    = {Lecture Notes in Computer Science},
  volume    = {10625},
  pages     = {161--178},
  publisher = {Springer},
  year      = {2017},
  doi       = {10.1007/978-3-319-70697-9_6},
  note      = {Full version: Cryptology ePrint Archive, Paper 2017/427}
}

@article{DW18,
  author    = {Xiaoyang Dong and Xiaoyun Wang},
  title     = {Quantum Key-Recovery Attack on {F}eistel Structures},
  journal   = {Science China Information Sciences},
  volume    = {61},
  number    = {10},
  pages     = {102501},
  year      = {2018},
  doi       = {10.1007/s11432-017-9468-y}
}

@article{Sim97,
  author    = {Daniel R. Simon},
  title     = {On the Power of Quantum Computation},
  journal   = {SIAM Journal on Computing},
  volume    = {26},
  number    = {5},
  pages     = {1474--1483},
  year      = {1997},
  doi       = {10.1137/S0097539796298637}
}

@book{NC10,
  author    = {Michael A. Nielsen and Isaac L. Chuang},
  title     = {Quantum Computation and Quantum Information},
  edition   = {10th Anniversary},
  publisher = {Cambridge University Press},
  year      = {2010},
  isbn      = {978-1-107-00217-3},
  doi       = {10.1017/CBO9780511976667}
}

\clearpage
\section*{Index of notation}\phantomsection\label{app:notation}
\addcontentsline{toc}{section}{Index of notation}

The symbols below are listed by the part of the paper that introduces them, with the place of their definition. The four-round and five-round parts reset some symbols with the same role, such as $J$, $V_x$, $C_x$ and $W_I$.

The classes of symbols have the following roles. Small Roman letters denote half-blocks, blocks, integers, and the round functions $h,k,f$; the outer round functions $G$, $G_1$, $G_2$ are capital. Capital Roman letters denote databases, tables, operators, tests, and the distribution $D$. Small Greek letters denote the outer permutations $\omega$, $\pi$ and the twirl $\tau$, the vectors $\psi,\xi,\zeta,\eta$, the two distributions $\phi$, $\upsilon$ of the outer permutation, the label $\rho$ of the reference experiment, and shifts and frequencies such as $\delta$ and $\nu$. Capital Greek letters denote operators, such as the rounds $\RoundRight_g$, $\RoundLeft_g$ and the translations $\Upsilon_\delta$, and also the exception set $\Lambda$ and a generic random permutation $\Pi$. Calligraphic letters denote sets and spaces, and the reference query $\Orb$; sans-serif letters denote registers and the networks $\LR_r$. Three decorations are used. A tilde marks the counterpart, in a simulation, of an object of the reference experiment ($\tilde\psi_{D,t}$, $\phys$, $\tilde L_x$). A plus marks an object that is defined with the exception set $\{a_0\}$ ($\Jp$, $\Wp_I$, $\Ep$). A bar marks a comparison map composed with its filter ($\Bmap$, $\Bmap_x$). An object that depends on the query point $x$, on a record $I$ or on an answer $y$ carries them as indices or arguments, as in $C_x$, $V_x$, $Y_{I,x}$, $\ket{+_{I,x}}$, $I_{x\mapsto y}$ and $p_W(I,x,y)$. Running times are written $T$ with the name of the algorithm as a subscript ($T_\Ac$, $T_{\mathcal B}$, $T_F$).

\newcommand{\nrow}[3]{#1 & #2 & #3\\}
\newcommand{\ngroup}[1]{\midrule\multicolumn{3}{l}{\textbf{#1}}\\\midrule}
\newcommand{\at}[1]{\cref{#1}, \cpageref{#1}}

{\small\crefname{page}{p.}{pp.}\setlength{\tabcolsep}{4pt}
\setlength{\LTpre}{0.5\baselineskip}\setlength{\LTpost}{0pt}
\begin{longtable}{>{\raggedright\arraybackslash}p{0.25\textwidth}>{\raggedright\arraybackslash}p{0.44\textwidth}>{\raggedright\arraybackslash}p{0.25\textwidth}}\toprule
\emph{Symbol} & \emph{Meaning} & \emph{Defined in}\\
\endfirsthead
\toprule
\emph{Symbol} & \emph{Meaning} & \emph{Defined in}\\\midrule
\endhead
\ngroup{General (\cref{sec:prelim})}
\nrow{$\D$, $b$, $M$, $N$}{$\FF_2^b$; half-block length; $2^b$; $M^2$}{\at{sec:notation}}
\nrow{$x=(a,r)$, $x_L$, $x_R$; $S_R$}{a point and its halves; right halves of a set}{\at{sec:notation}}
\nrow{$\dom(I)$, $\im(I)$, $|I|$, $I[x\mapsto y]$}{domain, image, size and extension of a database}{\at{def:database}}
\nrow{$\ff Ms$; $D\mid W$}{falling factorial; conditioned distribution}{\cref{sec:notation}, \eqref{eq:transfer}, \cpageref{eq:transfer}}
\nrow{$\RoundRight_g$, $\RoundLeft_g$; $\LR_4$, $\LR_5$; $\sw$}{the two kinds of round; the networks; swap of halves}{\cref{sec:feistel}, \eqref{eq:lr}, \cpageref{eq:lr}}
\nrow{$O_P$, $O^\pm_P$; $\reg X,\reg Y,\reg B$}{forward and bidirectional oracles; their registers}{\at{sec:model}}
\nrow{$\Pi$; $\Adv_\Pi$, $\Adv^\pm_\Pi$}{a random permutation; its forward and two-sided advantages}{\at{def:adv}}
\nrow{$\Hc_A$, $A_0,\dots,A_q$, $\Gamma$}{workspace; adversary unitaries; acceptance effect}{\at{sec:model}}
\nrow{$\ket+$, $\bot$, $T$}{uniform cell state, absent symbol, cell reflection}{\at{def:cells}}
\nrow{$V_*$}{selected reflection}{\at{def:selector}}
\nrow{$F_\kappa$, $\Adv^{\mathrm{qprf}}_F$, $\LR_r[F]$}{keyed family; qPRF advantage; keyed network}{\at{def:qprf}}
\nrow{$T_\Ac$, $T_{\mathcal B}$, $T_F$, $T_b$; $q'$}{running times of $\Ac$, of the reduction, of $F$ and of a field operation; number of queries to $F$}{\cref{def:qprf,cor:lr4-prf}, \cpageref{def:qprf,cor:lr4-prf}}
\ngroup{Four rounds (\cref{sec:lr4,app:lr4})}
\nrow{$e_n$}{error unit $n^2/\sqrt M$ of the four-round proof}{\cref{sec:lr4-structure}, \eqref{eq:en}, \cpageref{eq:en}}
\nrow{$\omega$, $D$; $\phi$, $\upsilon$}{outer permutation and its distribution; the Feistel and the uniform distribution}{\at{sec:lr4-structure}}
\nrow{$h,k,f,G$; $\LR_3$}{round functions; the first three rounds}{\at{sec:lr4-paths}}
\nrow{$m$, $c$, $u$; class $a$}{path values; the pairs whose input has left half $a$}{\at{def:path}}
\nrow{$Y_{I,x}$, $I_{x\mapsto y}$, $d_{I,x}$, $\ket{+_{I,x}}$}{$(I,x)$-legal answers; extension of $I$ at $x$; number of legal answers; uniform extension}{\at{def:record}}
\nrow{$C_x$, $L_x$, $\Orb_x$, $\Orb$}{reference reflection, answer step and query}{\at{def:lr4-ref}}
\nrow{$\rho$; $\psi_t$}{label of the reference experiment; its state}{\at{def:lr4-ref}}
\nrow{$K$, $F$; $V_{K,x}$, $V_{F,x}$, $V_x$, $\tilde L_x$}{compressed tables; selected reflections at $x$ and their product; simulated answer step}{\at{def:lr4-real}}
\nrow{$\phys_x$, $Q_x$; $\tilde\psi_{D,t}$}{simulated query; complete-path projector; state of simulation $D$}{\at{def:lr4-real}}
\nrow{$\Cl(I)$, $s_a(I)$; $m_i$, $c_i$, $u_i$}{active classes; class size; path values of pair $i$}{\at{sec:lr4-tests}}
\nrow{$\theta_{ij}$, $U_{ij}$}{wrong candidates; the set $\{\theta_{ij},\theta_{ji}\}$}{\at{sec:lr4-tests}}
\nrow{$Z_I$, $W^\Lambda_I$, $W_I$, $\Wp_I$; $\Lambda$, $a_0$}{tests on $h$ and $\omega$; exception set; queried class}{\at{def:lr4-tests}}
\nrow{$p_Z(I,x)$, $p_W(I,x,y)$; $p_Z$, $p_W(y)$}{conditional success probabilities of the two tests for an extension; their short forms}{\at{lem:tests}}
\nrow{$J^\Lambda$, $J$, $\Jp$}{comparison maps}{\at{def:lr4-J}}
\nrow{$\Upsilon_\delta$, $X_\delta$, $\ch_\nu$}{translations of records and of $h$; characters}{\at{def:translations}}
\nrow{$R_\nu$, $H_\nu$}{character projectors on records and on $h$}{\cref{lem:enlarged,lem:iso}, \cpageref{lem:enlarged,lem:iso}}
\nrow{$P_a$, $B_a$, $E^\Lambda$, $E$, $\Ep$}{class average; exceptional projector; filters}{\at{def:filters}}
\nrow{$\R_\Lambda(S)$}{enlarged decoding space}{\at{def:enlarged}}
\nrow{$U$, $\ket{U,I'}$; $\Mk$, $P_{\rm m}$, $\mathcal L$}{mark; marked basis vector; lift, mark average, averaged lift}{\at{def:marks}}
\nrow{$\Orb_{\res,x}$; $\Mk_{\hit}$, $\Mk_{\miss}$}{residual query; marks meeting and avoiding $x$}{\at{def:residual}}
\nrow{$\eta$, $\eta_0$}{decompressed prefix and its prefix before the last write}{\at{lem:new}}
\nrow{$\Xi_F$, $\lambda(y)$}{final-cell perturbation; left half of $\omega^{-1}(y)$}{\at{lem:gram}}
\nrow{$\Bmap$, $\Bmap_x$, $\Bmap_{\rm loc}$}{global, local and controlled local maps}{\at{def:Bmaps}}
\nrow{$\Delta_D(t)$}{the distance $\norm{\tilde\psi_{D,t}-\Bmap_D\psi_t}$}{\at{sec:lr4-proof}}
\ngroup{Five rounds (\cref{sec:lr5,app:lr5})}
\nrow{$\tau=(\pi,\omega)$, $D$; $G_1,G_2$; $P_\tau$}{twirl and its distribution; outer round functions; network}{\at{sec:lr5-twirl}}
\nrow{chain; $m$}{complete path in three tables; its middle}{\at{def:chain5}}
\nrow{$Y_{I,x}$, $I_{x\mapsto y}$, $d_{I,x}$}{$(I,x)$-legal answers of a forest record; extension; number of legal answers}{\at{def:forest}}
\nrow{$C_x$, $L_x$, $\Orb_x$, $\Orb^\pm$, $\FI$}{forest reference queries; reversal of records}{\at{def:lr5-ref}}
\nrow{$H$, $K$, $F$; $V_{H,x}$, $V_{K,x}$, $V_{F,x}$, $V_x$, $\tilde L_x$, $Q_x$}{tables; selected reflections at $x$ and their product; simulated answer; complete chain}{\at{def:lr5-real}}
\nrow{$\phys_x$, $\phys^\pm$, $\Theta$}{simulated queries; the flip}{\at{def:lr5-real}}
\nrow{$a_i$, $r_i$, $c_i$, $u_i$; $W_I$, $p_W(I,x,y)$}{transported endpoints; test on the twirl; conditional success of an extension}{\cref{def:lr5-tests,lem:lr5-tests}, \cpageref{def:lr5-tests,lem:lr5-tests}}
\nrow{$J=J_D$; $m_i$}{comparison map; planted middles}{\at{def:lr5-J}}
\nrow{$s_{\max}$, $n_{\max}$, $e$}{size bounds; error unit $n_{\max}/\sqrt M$ of the five-round proof}{\at{sec:lr5-est}}
\nrow{(N1)--(N13)}{numerical evaluations}{\at{app:constants}}
\bottomrule
\end{longtable}\addtocounter{table}{-1}}

\clearpage
\section*{Glossary of terms}\phantomsection\label{app:glossary}
\addcontentsline{toc}{section}{Glossary of terms}

The terms below are introduced in this paper, or used here in a specific sense. Each entry points to the definition.

\newcommand{\grow}[3]{#1 & #2 & #3\\}
{\small\crefname{page}{p.}{pp.}\setlength{\tabcolsep}{4pt}
\setlength{\LTpre}{0.5\baselineskip}
\begin{longtable}{>{\raggedright\arraybackslash}p{0.24\textwidth}>{\raggedright\arraybackslash}p{0.47\textwidth}>{\raggedright\arraybackslash}p{0.23\textwidth}}\toprule
\emph{Term} & \emph{Meaning} & \emph{Defined in}\\\midrule
\endfirsthead
\toprule
\emph{Term} & \emph{Meaning} & \emph{Defined in}\\\midrule
\endhead
\grow{advantage; qPRP, qSPRP}{absolute difference of acceptance probabilities}{\at{def:adv}}
\grow{auxiliary oracle}{the oracle of the reference experiment, which keeps the record}{\at{def:lr4-ref}}
\grow{bridge condition}{$J_D^\dagger J_D$ is the same for both distributions of the outer permutations}{\at{eq:bridge}}
\grow{candidate matrix; candidate}{matrix of the values $K[m]+c$ over the occupied addresses; one of its entries, correct on a path of the record and wrong otherwise}{\at{sec:lr4-tests}}
\grow{cell; occupied}{entry of a table; holding a value}{\at{def:cells}}
\grow{chain}{a complete evaluation path in three tables}{\at{def:chain5}}
\grow{character; frequency}{the sign acquired under a translation; its Fourier label $\nu$}{\at{def:translations}}
\grow{class; size; active class}{the pairs of a record whose inputs have the same left half; their number; a class of nonzero size}{\cref{def:path,sec:lr4-tests}, \cpageref{def:path,sec:lr4-tests}}
\grow{comparison map}{linear map from records to superpositions of tables}{\cref{def:lr4-J,def:lr5-J}, \cpageref{def:lr4-J,def:lr5-J}}
\grow{controlled operator; block}{operator $\sum_w\ket w\bra w\otimes O_w$; the operator $O_w$}{\at{def:involution}}
\grow{cover}{partition of the occupied cells into chains}{\at{def:cover}}
\grow{database}{a partial function, identified with its set of pairs}{\at{def:database}}
\grow{enlarged space}{span of records obeying fixed class conditions}{\at{def:enlarged}}
\grow{exception set; spectator}{$\emptyset$ or the queried class; the classes outside it}{\cref{def:lr4-tests,def:translations}, \cpageref{def:lr4-tests,def:translations}}
\grow{exceptional class}{a class of size one or two with frequency zero}{\at{def:filters}}
\grow{exempt equality}{a tolerated extra chain, by~\eqref{exempt}}{\at{def:lr5-tests}}
\grow{Feistel distance; ideal distance}{distance from the state of a simulation to the image of the reference state}{\at{sec:overview}}
\grow{Feistel simulation; ideal simulation}{simulation $D$ for the Feistel distribution $\phi$; for the uniform distribution $\upsilon$}{\at{def:lr4-real}}
\grow{filter}{projector that removes the components with an exceptional class}{\at{def:filters}}
\grow{flip}{swap $H,F$ and replace $(\pi,\omega)$ by $(\omega^{-1},\pi^{-1})$}{\at{def:lr5-real}}
\grow{forest record}{a database with no cycle between input and output right halves}{\at{def:forest}}
\grow{global map; local map}{the comparison map composed with its filter, for the empty exception set; for the exception set $\{a_0\}$}{\at{def:Bmaps}}
\grow{Hermitian involution}{an operator $R$ with $R=R^\dagger$ and $R^2=1$}{\at{def:involution}}
\grow{keyed function family; qPRF}{a family $F_\kappa$; one with small qPRF advantage}{\at{def:qprf}}
\grow{legal answer, $(I,x)$-legal; extension}{an answer $y$ at $x$ that keeps the record $I$ valid; the enlarged record $I_{x\mapsto y}$}{\cref{def:record,def:forest}, \cpageref{def:record,def:forest}}
\grow{mark; lift}{one or two pairs of one class; sum over all marks}{\at{def:marks}}
\grow{multiplicity}{number of occurrences of a value in the candidate matrix}{\at{sec:lr4-tests}}
\grow{outer permutations}{how the first or last permutation is sampled}{\cref{sec:lr4-paths,sec:lr5-twirl}, \cpageref{sec:lr4-paths,sec:lr5-twirl}}
\grow{path; middle}{the values of an evaluation; its middle value $m$}{\at{def:path}}
\grow{planted chain; extra chain}{the chain written for a pair of the record; any other chain in the tables}{\at{sec:lr5-tests}}
\grow{planted entries}{the table entries written for a record}{\eqref{eq:plant}, \eqref{plant}, \cpageref{eq:plant,plant}}
\grow{planted triple}{the three tables written for a record}{\at{sec:lr5-plant}}
\grow{query slot}{one of the $q$ oracle calls after padding}{\at{lem:padding}}
\grow{record}{in four rounds, a database that satisfies the $\rho$-restriction}{\at{def:record}}
\grow{reference experiment; experiment $\rho$}{run of the adversary against the auxiliary oracle}{\cref{def:lr4-ref,def:lr5-ref}, \cpageref{def:lr4-ref,def:lr5-ref}}
\grow{register; computational basis}{a Hilbert space with a fixed orthonormal basis; that basis}{\at{def:register}}
\grow{removed component}{the part of the reference state outside the range of the filter}{\at{sec:lr4-marks}}
\grow{residual query}{reference query that also excludes marked outputs}{\at{def:residual}}
\grow{$\rho$-restriction}{the condition on the databases of experiment $\rho$; in four rounds, distinct output right halves}{\at{sec:lr4-paths}}
\grow{sector; uniform extension}{span of a base record and its extensions at $x$; $\ket{+_{I,x}}$}{\at{def:record}}
\grow{selected reflection; group}{$T$ on a cell chosen by other registers; retained data}{\at{def:selector}}
\grow{simulation; simulated query}{evaluation with compressed round functions; the operators $\phys_x$}{\cref{def:lr4-real,def:lr5-real}, \cpageref{def:lr4-real,def:lr5-real}}
\grow{step error}{the increase of either distance in one query}{\at{sec:overview}}
\grow{tests}{conditions for recovering pairs from the tables}{\cref{def:lr4-tests,def:lr5-tests}, \cpageref{def:lr4-tests,def:lr5-tests}}
\grow{translation}{addition of a common value to the input right halves of one class}{\at{def:translations}}
\grow{twirl}{the first and last permutations $(\pi,\omega)$}{\at{sec:lr5-twirl}}
\grow{undefined, defined; zero-sum}{without or with a pair at $x$; coefficients summing to zero}{\at{def:zerosum}}
\bottomrule
\end{longtable}\addtocounter{table}{-1}}

\clearpage
\appendix
\crefalias{section}{appendix}\crefalias{subsection}{appendix}
\section*{Appendix}\addcontentsline{toc}{section}{Appendix}
The appendices collect the standard background, the complete proofs of the lemmas of \cref{sec:lr4,sec:lr5}, the proofs of the keyed corollaries and the numerical evaluations.
\section{Background on quantum information and compressed oracles}\label{app:background}

This appendix recalls the standard material that \cref{sec:qtools,sec:cells} use, and it proves the lemmas that are stated there without proof. We assume familiarity with complex vector spaces, inner products and eigenvalues. \Cref{app:bg-linalg} covers linear algebra in Dirac notation. \Cref{app:bg-dist} covers effects, partial traces and output probabilities, and \cref{app:bg-purif} covers purification. \Cref{app:bg-compressed} explains Zhandry's compressed oracle for random functions, and \cref{app:bg-records} explains the record oracles of this paper; both follow a single query as an example. \Cref{app:bg-relabel} shows that the two conventions for a Feistel round give the same advantage. All of this material is standard, and Nielsen and Chuang \cite{NC10} is a reference for the first three subsections.

\subsection{Linear algebra in Dirac notation}\label{app:bg-linalg}

All spaces in this paper are finite-dimensional complex inner-product spaces. We write a vector as $\ket u$, or simply as $u$. The inner product $\braket uv$ is linear in its second argument and conjugate-linear in its first, and $\bra u$ denotes the linear functional $v\mapsto\braket uv$. The norm is $\norm u=\sqrt{\braket uu}$. For vectors $a,c$, the operator $\ket a\bra c$ maps $v$ to $\braket cv\,a$.

We next recall registers and tensor products. A register holding a point of $\D^2$ has the basis $\{\ket x:x\in\D^2\}$, and a register holding a record has one basis vector $\ket I$ for every record $I$. A system of several registers is described by their tensor product, and we write $\ket{z_1,z_2}:=\ket{z_1}\otimes\ket{z_2}$. The products of basis vectors form an orthonormal basis of the tensor product, and $\langle a\otimes c,a'\otimes c'\rangle=\braket a{a'}\braket c{c'}$.

Let $\{\ket z\}$ be the computational basis of $\Hc$. Every $\psi\in\Hc_A\otimes\Hc$ can be written in exactly one way as $\psi=\sum_z\beta_z\otimes\ket z$ with $\beta_z\in\Hc_A$. To see this, we expand $\psi$ in a product basis $\{\ket e\otimes\ket z\}$, where $\{\ket e\}$ is an orthonormal basis of $\Hc_A$, and collect the terms with the same $z$. The inner product of two such vectors is
\[
\Bigl\langle\sum_z\beta_z\otimes\ket z,\sum_{z'}\gamma_{z'}\otimes\ket{z'}\Bigr\rangle=\sum_{z,z'}\langle\beta_z,\gamma_{z'}\rangle\braket z{z'}=\sum_z\langle\beta_z,\gamma_z\rangle,
\]
which is the second formula of~\eqref{eq:pythag}. Taking $\gamma=\beta$ gives the first formula, for the norm. When we write $\beta\otimes\ket v$ for a vector $\ket v$ that is not a basis vector, the same computation applies with $\braket v{v'}$ in place of $\braket z{z'}$.

We next recall the kinds of operators that we use. The adjoint $O^\dagger$ of an operator $O$ is defined by $\langle O^\dagger u,v\rangle=\langle u,Ov\rangle$. An operator $U$ is called \emph{unitary} if $U^\dagger U=UU^\dagger=1$. Then $\langle Uu,Uv\rangle=\langle u,v\rangle$, so $U$ preserves norms and distances. A linear map $V:\Hc\to\Hc'$ is called an \emph{isometry} if $V^\dagger V=1$. An isometry also preserves inner products, but it need not be onto. A linear map that sends an orthonormal basis to an orthonormal family is an isometry, since it preserves the inner products of basis vectors and hence of all vectors. A \emph{contraction} satisfies $\norm{Vu}\le\norm u$ for all $u$.

A \emph{projector} $\Pi$ satisfies $\Pi=\Pi^\dagger=\Pi^2$. Then $u=\Pi u+(1-\Pi)u$ is a decomposition into orthogonal vectors, and $\norm{\Pi u}\le\norm u$. If two projectors commute and $\Pi\le\Pi'$, i.e., the range of $\Pi$ lies in the range of $\Pi'$, then $\Pi'-\Pi$ is a projector. An operator on one register acts on a tensor product as $O\otimes1$, and operators on different registers commute.

\begin{proof}[Proof of \cref{lem:reflect}]
We first check that $R$ is Hermitian. This is visible from the formula, since $(\ket a\bra c)^\dagger=\ket c\bra a$. We next compute $R$ on the plane $Q$ spanned by $a$ and $c$, and on its orthogonal complement. For $\chi$ orthogonal to $Q$, every term of $R$ other than $1$ vanishes on $\chi$, so $R\chi=\chi$. On $Q$, $R\ket a=\ket a-\ket a+\ket c=\ket c$ and likewise $R\ket c=\ket a$. So, in the basis $(a,c)$ the restriction of $R$ to $Q$ has the matrix $\bigl(\begin{smallmatrix}0&1\\1&0\end{smallmatrix}\bigr)$, which squares to the identity. Thus, $R^2$ is the identity on $Q$ and on its orthogonal complement, hence everywhere.
\end{proof}

\begin{proof}[Proof of \cref{lem:block}]
We first compute the norm. By the definition of a controlled operator, $O\Psi=\sum_w\ket w\otimes O_w\Psi_w$. By~\eqref{eq:pythag} with the register $\reg W$ in the role of $\Hc$, $\norm{O\Psi}^2=\sum_w\norm{O_w\Psi_w}^2$, and $\norm\Psi^2=\sum_w\norm{\Psi_w}^2$. The second statement follows by summing the inequalities $\norm{O_w\Psi_w}^2\le c^2\norm{\Psi_w}^2$ over $w$. For the last statement, if every $O_w$ is unitary, then $O^\dagger O=\sum_w\ket w\bra w\otimes O_w^\dagger O_w=\sum_w\ket w\bra w\otimes1=1$, and likewise $OO^\dagger=1$.
\end{proof}

\subsection{Effects, partial traces and output probabilities}\label{app:bg-dist}

An operator $X$ is called \emph{positive}, written $X\ge0$, if $\langle u,Xu\rangle\ge0$ for all $u$. For two Hermitian operators, $X\le Y$ means $Y-X\ge0$. A two-outcome measurement is given by an \emph{effect}, i.e., an operator $\Gamma$ with $0\le\Gamma\le1$. On a unit vector $\Psi$ of the workspace and an environment, the measurement gives outcome $1$ with probability $\bra\Psi(\Gamma\otimes1)\ket\Psi$. This probability is linear in the projector $\ket\Psi\bra\Psi$.

We next recall the partial trace. For an operator $X$ on $\Hc_A\otimes\Hc_B$ and an orthonormal basis $\{\ket z\}$ of $\Hc_B$, the \emph{partial trace} is the operator $\Tr_BX:=\sum_z(1\otimes\bra z)\,X\,(1\otimes\ket z)$ on $\Hc_A$. It does not depend on the choice of basis, and it is characterised by $\Tr\bigl((Y\otimes1)X\bigr)=\Tr(Y\,\Tr_BX)$ for all operators $Y$ on $\Hc_A$. So, an effect on $\Hc_A$ alone has the same probability on $\ket\Psi\bra\Psi$ and on $\Tr_B\ket\Psi\bra\Psi$. If $\Psi=\sum_z\beta_z\otimes\ket z$, then $\Tr_B\ket\Psi\bra\Psi=\sum_z\ket{\beta_z}\bra{\beta_z}$. The following fact says that an isometry on the environment alone leaves the partial trace unchanged.

\begin{fact}\label{fact:local}
Let $\Psi\in\Hc_A\otimes\Hc_B$ and let $V:\Hc_B\to\Hc_C$ be an isometry. Then $\Tr_C\bigl((1\otimes V)\ket\Psi\bra\Psi(1\otimes V)^\dagger\bigr)=\Tr_B\ket\Psi\bra\Psi$. In particular, a unitary or an isometry on the environment does not change the output probability of an effect on the workspace.
\end{fact}

\begin{proof}
Write $\Psi=\sum_z\beta_z\otimes\ket z$. Then $(1\otimes V)\Psi=\sum_z\beta_z\otimes V\ket z$, and the vectors $V\ket z$ are orthonormal. We extend them to an orthonormal basis of $\Hc_C$ and compute the partial trace in that basis. Both sides then equal $\sum_z\ket{\beta_z}\bra{\beta_z}$, which proves the first assertion. The second assertion follows, because the output probability of an effect on the workspace depends on the partial trace only.
\end{proof}

\begin{proof}[Proof of \cref{lem:gap}]
(a) Write $\Gamma$ for $\Gamma\otimes1$. Then $\bra u\Gamma\ket u-\bra v\Gamma\ket v=\langle u-v,\Gamma u\rangle+\langle v,\Gamma(u-v)\rangle$. Since $0\le\Gamma\le1$, we have $\norm{\Gamma u}\le\norm u\le1$ and $\norm{\Gamma v}\le1$. So, the Cauchy--Schwarz inequality bounds each of the two terms by $\norm{u-v}$.

(b) Let $X:=\ket u\bra u-\ket v\bra v$ and $z:=\braket uv$. We first determine the eigenvalues of $X$. The operator $X$ vanishes on the orthogonal complement of $\spn\{u,v\}$, so it has rank at most $2$. Its trace is $\norm u^2-\norm v^2=0$, so its nonzero eigenvalues are $\pm\lambda$ for some $\lambda\ge0$. Also $\Tr X^2=2-2|z|^2$, and $\Tr X^2=2\lambda^2$, so $\lambda=\sqrt{1-|z|^2}$. We next bound the difference of the two probabilities, which is $\Tr(\Gamma X)$. Write $X=\lambda(\ket e\bra e-\ket{e'}\bra{e'})$ with orthonormal eigenvectors $e,e'$. Then $\Tr(\Gamma X)=\lambda(\bra e\Gamma\ket e-\bra{e'}\Gamma\ket{e'})$, and both diagonal entries lie in $[0,1]$, so $|\Tr(\Gamma X)|\le\lambda$. It remains to compare $\lambda$ with $\norm{u-v}$. We have $\norm{u-v}^2=2-2\,\mathrm{Re}\,z$, and $2-2\,\mathrm{Re}\,z-(1-|z|^2)=|1-z|^2\ge0$, so $\lambda\le\norm{u-v}$.
\end{proof}

\subsection{Purification}\label{app:bg-purif}

We prove the claim of \cref{sec:qtools} that the purified experiment and the random-oracle experiment give the same output probabilities. Let the oracle be $O_{\varphi_g}$, where $g$ is drawn with probability $p(g)$, and let $u_g$ be the adversary's final state with this oracle. The probability of outcome $1$ in the random-oracle experiment is $\sum_gp(g)\bra{u_g}\Gamma\ket{u_g}$.

The purified experiment adds the purification register, whose basis is $\{\ket g\}$. It starts in the state $\sum_g\sqrt{p(g)}\,A_0\ket0\otimes\ket g$, and each call is implemented by the operator $\sum_gO_{\varphi_g}\otimes\ket g\bra g$. Every operator in this experiment is controlled by the purification register, and its block at $g$ is the corresponding operator of the experiment with the oracle $O_{\varphi_g}$. So, by induction over the calls, the final state is $\sum_g\sqrt{p(g)}\,u_g\otimes\ket g$. Its partial trace over the purification register is $\sum_gp(g)\ket{u_g}\bra{u_g}$. Thus, the purified experiment and the random-oracle experiment give the same output probability for every effect.

All simulations in this paper are of this form, with additional unitaries on the purification register. An example of such a unitary is the compression of all cells. By \cref{fact:local}, these unitaries do not change the output probability.

\subsection{Compressed oracles for random functions}\label{app:bg-compressed}

The compressed oracle of Zhandry \cite{Zha19} makes it possible to reason about a quantum random function as a database of the queries made so far, as one does classically with lazy sampling. We recall it for a uniform random function $g:\D\to\D$, purified as in \cref{app:bg-purif}. The purification register then consists of $M$ cells, one for each input, and starts in $\ket+^{\otimes M}$ with $\ket+=M^{-1/2}\sum_z\ket z$. A query $\ket{a,w}$ acts as $\ket w\ket z_a\mapsto\ket{w+z}\ket z_a$ on the response and the cell at $a$. A cell that has never been queried is still in the state $\ket+$, whereas a cell that has been queried is in general entangled with the adversary. The compressed view makes this difference visible by renaming $\ket+$ to $\ket\bot$. The renaming is done by the reflection $T$ of \cref{def:cells}, applied to every cell.

We follow a single query as an example. Let the input hold the basis state $\ket a$, and let the response hold the Fourier state $\ket{\hat w}:=M^{-1/2}\sum_w(-1)^{\hat w\cdot w}\ket w$, where $\hat w\cdot w$ is the inner product of the bit strings $\hat w$ and $w$ modulo $2$. The XOR query acts on $\ket{\hat w}\ket z_a$ as a phase, $\ket{\hat w}\ket z_a\mapsto(-1)^{\hat w\cdot z}\ket{\hat w}\ket z_a$. The reason is that replacing $w$ by $w+z$ in the sum changes the sign by $(-1)^{\hat w\cdot z}$.

We start from the empty compressed table, and the compressed query has three steps. First, decompressing the cell at $a$ turns $\ket\bot$ into $\ket+$. Second, the query turns $\ket+$ into $\ket{\hat w}_a:=M^{-1/2}\sum_z(-1)^{\hat w\cdot z}\ket z$. Third, compressing again applies $T$ to the cell. The result depends on $\hat w$. If $\hat w=0$, the cell is back in $\ket+$, and $T$ maps it to $\ket\bot$. So, a query whose answer is not used leaves no entry in the table.

If $\hat w\ne0$, then $\sum_z(-1)^{\hat w\cdot z}=0$, so $\ket{\hat w}_a$ is orthogonal to $\ket+$ and to $\ket\bot$, and $T$ fixes it. The compressed table now records the input $a$, and the value at $a$ is in the superposition $\ket{\hat w}_a$ of defined values, whose coefficients sum to zero. Such vectors are the \emph{zero-sum} vectors of \cref{def:zerosum}, and a single compression acts on them as the identity. A later query can still remove the entry.

In general, the compressed query on input $a$ applies $T$ to the cell at $a$, answers the query from the table, and applies $T$ again. Since $T$ is a unitary on the purification register, the compressed experiment gives the adversary the same view as the uncompressed one (\cref{fact:local}). The simulations of \cref{sec:lr4-real,sec:lr5-real} apply this to the inner round functions, cell by cell along the path of the evaluation. \Cref{lem:exact,lem:lr5-exact} are the corresponding statements.

\subsection{Record oracles}\label{app:bg-records}

For a random permutation the entries are not independent, so the construction of \cref{app:bg-compressed} does not apply directly. The reference experiments of this paper therefore keep a record, which is a database of input--output pairs, and they replace the single-cell reflection $T$ by a reflection $C_x$ that depends on the rest of the record. Fix a query point $x$. Each record $I$ with $x\notin\dom(I)$ is the base of a sector, which is spanned by $\ket I$ and its legal extensions $\ket{I_{x\mapsto y}}$. The reflection $C_x$ exchanges $\ket I$ with the uniform superposition $\ket{+_{I,x}}$ of the legal extensions, which we call the uniform extension.

As an example, take $I=\emptyset$. The sector is spanned by $\ket\emptyset$ and the $N$ records $\ket{\{x\mapsto y\}}$, and $C_x$ exchanges $\ket\emptyset$ with $N^{-1/2}\sum_y\ket{\{x\mapsto y\}}$. Let the response be in a nonzero Fourier state $\ket{\hat w}$ on $\D^2$. The same computation as in \cref{app:bg-compressed} takes the empty record to $N^{-1/2}\sum_y(-1)^{\hat w\cdot y}\ket{\{x\mapsto y\}}$. This vector is defined at $x$ and zero-sum, so a second compression leaves it in place. This is the computation behind the translation-invariant example of \cref{sec:lr4-obstacles}.

The legal extensions differ between the two proofs. For four rounds, a legal answer must have a right half that is not yet recorded (\cref{def:record}). This gives exactly $M(M-|I|)$ legal answers, and it keeps the outputs of the record distinguishable by their right halves. For five rounds, a legal answer must keep the graph of the record a forest (\cref{def:forest}), which gives at least $M(M-|I|)$ legal answers in either direction.

In both proofs, simulation $\phi$ and simulation $\upsilon$ are compared with the same auxiliary oracle. So, the auxiliary oracle only needs to be a fixed unitary that both simulations stay close to. In particular, it need not simulate a uniform permutation, and we make no such claim for either auxiliary oracle.

\subsection{Relabelling the halves}\label{app:bg-relabel}

\Cref{sec:feistel} uses the following lemma to pass between the two conventions for a Feistel round, which differ by swaps of halves. A swap is a linear permutation of the block. The lemma holds for every such relabelling, with the oracles and advantages of \cref{sec:model}.

\begin{lemma}\label{lem:relabel}
Let $S_{\rm in},S_{\rm out}$ be fixed permutations of $\D^2$ and $\Pi$ a random permutation. Then:
\begin{enumerate}[label=(\alph*)]
\item if $S_{\rm out}$ is $\FF_2$-linear, every forward adversary against $S_{\rm out}\circ\Pi\circ S_{\rm in}$ can be converted into a forward adversary against $\Pi$ with the same number of queries and the same output distribution, and conversely;
\item if both $S_{\rm in}$ and $S_{\rm out}$ are linear, the same holds for bidirectional adversaries.
\end{enumerate}
Since $S_{\rm out}\circ P\circ S_{\rm in}$ is uniform when $P$ is, the advantages against $\Pi$ and against $S_{\rm out}\circ\Pi\circ S_{\rm in}$ are equal.
\end{lemma}

\begin{proof}
We first treat forward queries. Let $V$ be the permutation $\ket{x,z}\mapsto\ket{S_{\rm in}x,\,S_{\rm out}^{-1}z}$ of the basis of the query registers. Then $V^\dagger O_\Pi V$ maps $\ket{x,z}$ to $\ket{x,\ S_{\rm out}(S_{\rm out}^{-1}z+\Pi(S_{\rm in}x))}$, and since $S_{\rm out}$ is linear this is $\ket{x,z+S_{\rm out}\Pi S_{\rm in}(x)}$. So, one query to $S_{\rm out}\Pi S_{\rm in}$ is simulated by one query to $\Pi$ between the unitaries $V$ and $V^\dagger$, which the adversary absorbs into its own unitaries.

We next treat inverse queries, for which the answer must be $z+S_{\rm in}^{-1}\Pi^{-1}S_{\rm out}^{-1}(x)$. The map $\ket{x,z}\mapsto\ket{S_{\rm out}^{-1}x,\,S_{\rm in}z}$ gives this answer by the same computation, which now needs $S_{\rm in}^{-1}$ to be linear; it is linear when $S_{\rm in}$ is. Choosing the map according to the direction qubit gives a permutation of the basis of all three query registers, so directions in superposition are handled as well. The converse uses the inverse maps. Finally, $S_{\rm out}\circ P\circ S_{\rm in}$ is uniform when $P$ is, so the two ideal experiments are the same.
\end{proof}
\section{Deferred proofs for four rounds}\label{app:lr4}

This appendix proves the lemmas of \cref{sec:lr4}. The proofs appear in the order in which the lemmas are stated there, and they use the definitions, the names and the notation of that section. The range~\eqref{eq:range} is assumed throughout. Some proofs need auxiliary statements that are used only inside this appendix, and we state them here: \cref{lem:uniformouter} on the outer permutation, the lemmas on marks in \cref{app:lr4-marks}, and \cref{lem:fresh,lem:K,lem:gram} for the comparison of one query.

\subsection{The two oracles}\label{app:lr4-oracles}

We prove \cref{lem:sector,lem:exact}. The proof of \cref{lem:exact} uses the following fact about the outer permutation $\omega$ in the ideal simulation. It says that a uniform permutation, composed with the three inner rounds, is again a uniform permutation.

\begin{lemma}\label{lem:uniformouter}
If $\omega$ is a uniform permutation of $\D^2$ independent of $h,k,f$, then $\omega\circ \RoundRight_f\circ \RoundLeft_k\circ \RoundRight_h$ is a uniform permutation.
\end{lemma}

\begin{proof}
We first fix $h,k,f$, and recall that $\LR_3=\RoundRight_f\circ \RoundLeft_k\circ \RoundRight_h$. The map $\omega\mapsto\omega\circ\LR_3$ is a bijection of the permutations of $\D^2$, with inverse $\sigma\mapsto\sigma\circ\LR_3^{-1}$. So, it sends the uniform distribution to itself, i.e., $\omega\circ\LR_3$ is uniform for every fixed $h,k,f$. Since $\omega$ is independent of $h,k,f$, averaging over $h,k,f$ keeps the result uniform.
\end{proof}

\begin{proof}[Proof of \cref{lem:sector}]
We prove the assertions in the order of the statement. For the first assertion, let $I$ be a basis record. If $x\in\dom(I)$, deleting the pair at $x$ gives the unique base of the sector of $I$, and the deletion preserves distinct right halves, so the result is a record. If $x\notin\dom(I)$, the record itself is the base. So, every basis record lies in exactly one sector.

For the second assertion, we consider one sector. On each sector $C_x$ is a reflection, and $L_x$ permutes the response basis without changing the record. So, $\Orb_x$ is unitary, and $\Orb$ is unitary by \cref{lem:block}. The query keeps each record in its sector, and the sizes of the records of one sector differ by at most one.

For the third assertion, recall that the experiment starts from the empty record. By the second assertion, all sizes after $t$ slots are at most $t$. Thus, every base used at slot $t+1\le q$ has $|I|<M$, and $d_{I,x}=M(M-|I|)>0$.

For the last assertion, fix such a sector with base $I$. We have $\braket{+_{I,x}}{I_{x\mapsto y}}=d_{I,x}^{-1/2}$ for every $y\in Y_{I,x}$, so a defined vector in the sector is zero-sum exactly when it is orthogonal to $\ket{+_{I,x}}$. A defined vector is also orthogonal to $\ket I$. So, \cref{lem:reflect} shows that $C_x$ fixes every defined zero-sum vector, and the same lemma shows that $C_x$ sends $\ket I$ to $\ket{+_{I,x}}$. It remains to apply $\Orb_x$ to a uniform extension. The first $C_x$ gives the undefined base, $L_x$ does nothing there, and the second $C_x$ restores the uniform extension.
\end{proof}

\begin{proof}[Proof of \cref{lem:exact}]
We compare simulation $D$ with an \emph{uncompressed experiment}, in which the tables $K$ and $F$ hold truth tables of $k$ and $f$. The idea is that decompressing the two selected cells of a compressed truth table recovers the values of the truth table. So, a simulated query acts on a compressed truth table as an ordinary query acts on the truth table, and the two experiments differ only by a unitary on the environment.

Let $T_{\rm all}$ apply $T$ to every cell of $K$ and $F$; it maps the uniform superposition of all pairs of truth tables $(k,f)$ to the empty tables. Our first aim is to describe $\phys_xT_{\rm all}$ on truth tables. By linearity it suffices to consider a basis state $\ket\mu$ in which $K$ and $F$ hold truth tables $k$ and $f$, with every cell occupied. Here $\mu$ also records the adversary's basis state, $h$ and $\omega$.

We first apply $V_x$ to $T_{\rm all}\ket\mu$. Write $T_{\rm all}=T_{K[m]}\,T'$, where $T'$ applies $T$ to every cell other than $K[m]$. Then $V_{K,x}T_{\rm all}\ket\mu=T_{K[m]}T_{K[m]}T'\ket\mu=T'\ket\mu$, because $T$ is an involution and $T'$ does not act on that cell. In $T'\ket\mu$ the cell $K[m]$ still holds $k(m)$, so the selector of $V_{F,x}$ reads $c=a_0+k(m)$, and in the same way $V_{F,x}$ cancels the factor of $T'$ at $F[c]$. Hence $V_xT_{\rm all}\ket\mu=T''\ket\mu$, where $T''$ applies $T$ to every cell except $K[m]$ and $F[c]$, which hold $k(m)$ and $f(c)$.

We next apply the answer step $\tilde L_x$. On every basis state in the support of $T''\ket\mu$ both selected cells are occupied with these values, so $\tilde L_x$ adds $\omega(c,m+f(c))$, which is the value of the network at $x$ by~\eqref{eq:path}. Let $L^{\rm tt}_x$ add this value on $\ket\mu$; it is the answer step of an ordinary query to the truth tables. This shift changes only the response register, so it commutes with $T''$ and with the selectors, and $\tilde L_xV_xT_{\rm all}=V_xT_{\rm all}L^{\rm tt}_x$ on truth tables. Applying $V_x^\dagger$ gives $\phys_xT_{\rm all}=T_{\rm all}L^{\rm tt}_x$ on the span of truth tables.

It remains to compare the two experiments. The uncompressed experiment starts in the uniform superposition of truth tables, with $h$ and $\omega$ as in the initial environment, and it answers each query with $\sum_x\ket x\bra x\otimes L^{\rm tt}_x$. This is the purification of the experiment in which the adversary queries $\omega\circ \RoundRight_f\circ \RoundLeft_k\circ \RoundRight_h$ (\cref{sec:qtools}). The adversary's unitaries act on the workspace and commute with $T_{\rm all}$. So, by induction over the slots, the state of simulation $D$ is $T_{\rm all}$ applied to the state of the uncompressed experiment. Since $T_{\rm all}$ acts only on the environment, it does not change the output probability (\cref{fact:local}). When $D=\phi$ the queried permutation is $\LR_4$, and when $D=\upsilon$ it is uniform by \cref{lem:uniformouter}.
\end{proof}

\subsection{The tests and the comparison map}\label{app:lr4-map}

\begin{proof}[Proof of \cref{lem:tests}]
We prove the four assertions in turn. For the first assertion, deleting a pair removes comparisons from the tests, and it can only shrink the set of active classes. So, deletion preserves the tests.

For the second assertion, we bound the probability that one comparison fails, and then we count the comparisons. Consider first the test on $h$. If $a_i=a_j$, distinct inputs have $r_i\ne r_j$, so $m_i\ne m_j$. If $a_i\ne a_j$, the values $h(a_i)$ and $h(a_j)$ are independent and uniform, and $m_i=m_j$ has probability $1/M$.

Consider next the test on $\omega$ when $D=\phi$. Here $\omega^{-1}=\RoundLeft_G$ gives $c_i=y_{i,L}+G(y_{i,R})$, and the $c_i$ are independent and uniform because the right halves $y_{i,R}$ are distinct. A forbidden equality in (i) or (ii), and an equality between elements of two different sets $U_{ij}$ in (iii), contains some $c_i$ an odd number of times; in (iii) this is because the two unordered pairs differ. That $c_i$ is uniform and independent of the other terms, so the equality has probability $1/M$. When $D=\upsilon$, we expose the other images $\omega^{-1}(y_j)$ in the equality, at most three of them. The remaining image is uniform over at least $M^2-3$ points, at most $M$ of which have the required left half. So, each comparison fails with probability at most $M/(M^2-3)\le2/M$ for either $D$.

We now count the comparisons at size $n$. There are at most $n^2$ collision comparisons for $Z_I$ and (i) together. There are at most $n(n-1)(n+1)$ comparisons in (ii), one for each ordered pair $i\ne j$ and each element of $\Cl(I)\cup\Lambda$. There are at most $4\binom{\binom n2}{2}\le n^4$ equalities in (iii), four for each pair of different unordered pairs. The total is at most $n^2+n^3+n^4\le6n^4$, and the union bound gives $12n^4/M$, also for the empty record.

For the third assertion, this failure probability is below $1/2$ by~\eqref{eq:range} (item~\ref{num:lr4-range}). Since deletion preserves the tests, $Z_{I_{x\mapsto y}}$ implies $Z_I$ and $W^\Lambda_{I_{x\mapsto y}}$ implies $W^\Lambda_I$. So, the transfer inequality~\eqref{eq:transfer} bounds the conditional failure probabilities by $(12n^4/M)/(1/2)=24e_n^2$. The test on $h$ depends only on the set of inputs, which is the same for every legal $y$, so $p_Z(I,x)$ does not depend on $y$. For the last assertion, $\Wp_I$ adds to $W_I$ at most $s(s-1)$ comparisons $\theta_{ij}\ne a_0$, each of which fails with probability at most $2/M$. Dividing by $\Pr[W_I]\ge1/2$ gives~\eqref{eq:pluscost}.
\end{proof}

\begin{proof}[Proof of \cref{lem:characters}]
We first prove the identity. Translating the pairs of class $a$ and $h(a)$ together leaves every middle unchanged, hence also the tables~\eqref{eq:plant}. It preserves both tests, since the test on $h$ only compares middles and the test on $\omega$ involves only outputs and classes. Since $X_\delta$ preserves the uniform distribution of $h$ and maps $Z_I$ to $Z_{\Upsilon_\delta I}$, it is a bijection between the conditional assignments of $h$ for $I$ and for $\Upsilon_\delta I$, with the same probabilities. This proves the identity.

We next prove the splitting. For a group $\mathcal G$ of translations, $|\mathcal G|^{-1}\sum_{\delta\in\mathcal G}\ch_\nu(\delta)\Upsilon_\delta$ is the projector onto the character space of $\nu$. It is self-adjoint, because $\Upsilon_\delta$ is an involution and $\ch_\nu$ is real. Projectors for two different characters multiply to zero, because $\sum_\delta\ch_\nu(\delta)\ch_{\nu'}(\delta)=0$ for $\nu\ne\nu'$, and the projectors sum to the identity by the same orthogonality in $\nu$. The same holds for $X_\delta$.

It remains to prove the last assertion. On a record in which class $a$ is absent, every translation at $a$ acts as the identity. So, averaging with a character that is nontrivial at $a$ gives zero on such a record. Thus, the projector onto the character space of a frequency $\nu$ with $\nu_a\ne0$ keeps only records on which class $a$ is active.
\end{proof}

\begin{proof}[Proof of \cref{lem:enlarged}]
The projectors $R_\nu$ and $E^\Lambda$ commute, so we check the two conditions that define $\R_\Lambda(S)$ on the range of each projector. By \cref{lem:characters}, every class in $S$ is active on the range of $R_\nu$, which is condition (a). For condition (b), let $a\notin S$ be a spectator class. The frequency vanishes at $a$, so $P_a$ is the identity on the range of $R_\nu$, and $B_a$ is the projector onto $s_a(I)\in\{1,2\}$. The factor $1-B_a$ of $E^\Lambda$ removes exactly these sizes. So, class $a$ is either absent or has at least three pairs, which is condition (b).
\end{proof}

\begin{proof}[Proof of \cref{lem:decode}]
We show how to recover the record $I$ from any basis state in the support of its column. Take a basis state $\ket{h,\omega,K_I,F_I}$ in the support of $J^\Lambda\ket I$, and form the candidate matrix: its rows are indexed by the occupied $K$ addresses $m$, its columns by the occupied $F$ addresses $c$, and its entries are $K[m]+c$. Up to permutations of rows and columns, it has $a_i$ on the diagonal and $\theta_{ij}$ off it (\cref{fig:matrix}).

We first find the classes of size at least three. Let $H_3$ be the set of values that occur at least three times in the candidate matrix. An active class $a$ occurs exactly $s_a(I)$ times, since by (ii) it does not occur off the diagonal. Any other value occurs only off the diagonal, and by (iii) within one set $U_{ij}$, so at most twice. Hence $H_3$ is the set of classes of size at least three.

We now select an entry exactly when
\begin{equation}\label{eq:match}
K[m]+c\in S\cup H_3\cup\Lambda.
\end{equation}
Every diagonal entry is selected: its class lies in $S$, or has size at least three by (b), or lies in $\Lambda$. No off-diagonal entry is selected, because $S\cup H_3$ consists of active classes by (a), and by (ii) no off-diagonal value lies in $\Cl(I)\cup\Lambda$. In particular, a class in $\Lambda$ that is not active cannot create a false match. So, the selected entries are exactly the planted bijection, and they are determined by the data in the statement. From $h$, $\omega$ and each matched pair $(m,c)$ we recover $a=K[m]+c$, $r=m+h(a)$ and $y=\omega(c,m+F[c])$, hence the whole record $I$. So, columns for different records have disjoint supports.
\end{proof}

\begin{proof}[Proof of \cref{lem:iso}]
For the first assertion, we decompose $E^\Lambda v=\sum_\nu R_\nu E^\Lambda v$ over the spectator frequencies. By \cref{lem:enlarged} each component lies in an enlarged space, where the columns of $J^\Lambda$ have disjoint supports by \cref{lem:decode}. Each column has norm one by~\eqref{eq:J}, so $J^\Lambda$ preserves the norm of each component. By \cref{lem:characters}, $J^\Lambda R_\nu=H_\nu J^\Lambda$, where $H_\nu$ is the character projector for the spectator translations of $h$. So, the images of different components are orthogonal, and $\norm{J^\Lambda E^\Lambda v}=\norm{E^\Lambda v}$.

For the second assertion, we use the full translation group, with $\Lambda=\emptyset$, and fix a full frequency with support $S$. The stronger test $\Wp_I$ only removes labels from the support of $J\ket I$. So, on $\R_\emptyset(S)$ the union of the supports of $J\ket I$ and $\Jp\ket I$ is disjoint from that union for any other record. Put $p:=\Pr[\Wp_I\mid W_I]$. The two columns differ only in the conditional amplitude of $\omega$, and their inner product is $\sqrt p$. The squared norm of their difference is therefore $2(1-\sqrt p)\le2(1-p)\le8t^2/M$ by~\eqref{eq:pluscost}. We sum over the records of the enlarged space, and then over the full characters, using that both maps turn a translation of the record into the same translation of $h$ (\cref{lem:characters}). This gives $\norm{(\Jp-J)Ev}\le\sqrt8\,(t/\sqrt M)\norm v$, and $\sqrt8<3$.
\end{proof}

\subsection{The removed component}\label{app:lr4-marks}\label{sec:lr4-marked}\label{sec:lr4-residual}

We prove \cref{lem:progress}. The filter removes the components in which some class has size one or two and frequency zero, and our aim is to bound the norm of the removed component $(1-E)\psi_t$ of the reference state. To follow such classes through deletions we mark one or two pairs of a class, also inside larger classes, as explained in \cref{sec:lr4-marks}. The proof has three steps. We first show that the norm of the marked state bounds the norm of the removed component (\cref{lem:dominate}). We then show that the marks that avoid the queried input pass through a query without error (\cref{lem:miss}), and that the marks that contain the queried input have a small norm (\cref{lem:hit}).

\begin{definition}\label{def:marks}
A \emph{mark} $U$ is a set of one or two pairs of a record that belong to the same class. A \emph{marked basis vector} is $\ket{U,I'}$, for a mark $U$ and a record $I'$, the \emph{residual record}, such that each of $U$ and $I'$ has distinct inputs, and the output right halves are distinct across $U$ and $I'$ together. An input of $U$ may also occur in $I'$. The \emph{lift} of a record is
\begin{equation}\label{eq:lift}
\Mk\ket I:=\sum_{U\subseteq I:\ U\text{ a mark}}\ket{U,\,I\setminus U},
\end{equation}
extended linearly. The \emph{mark average} $P_{\rm m}$ averages over the operations of adding a common $\delta\in\D$ to the input right halves of the pairs of $U$ only, leaving $I'$ and all outputs fixed, and $\mathcal L:=P_{\rm m}\Mk$.
\end{definition}

We keep the lift unnormalised, since the number of marks of a record can change during a query. After a translation of the mark, a marked input can coincide with a residual input. The pair of registers is still a valid marked basis vector, although its union need not be a record, and on the marked space every such translation permutes the basis. Their average $P_{\rm m}$ is an orthogonal projector, by the character calculation in the proof of \cref{lem:characters}. The first step is the following lemma.

\begin{lemma}\label{lem:dominate}
For every reference vector $v$,
\[
\norm{(1-E)v}^2\le\sum_a\norm{B_av}^2\le\norm{\mathcal Lv}^2 .
\]
\end{lemma}

\begin{proof}
We first prove the first inequality. The projectors $B_a$ commute, so the space splits into joint eigenspaces on which every $B_a$ is $0$ or $1$. On each of them $1-E=1-\prod_a(1-B_a)$ is the indicator that some $B_a$ is $1$, which is at most $\sum_aB_a$. Hence $1-E\le\sum_aB_a$, and taking the expectation in $v$ gives the first inequality.

For the second inequality, let $Q_a$ project the marked space onto the vectors whose mark lies in class $a$ and whose residual record has no pair of class $a$. Mark translations preserve this condition, so $Q_a$ commutes with $P_{\rm m}$. In the lift~\eqref{eq:lift} of a record $I$, the condition keeps exactly the term in which $U$ is the whole class $a$, which exists when $s_a(I)\in\{1,2\}$. Moving the whole class into the mark register preserves norms, since the union recovers the record, and the translations of the whole class then act as the mark translations. So, $\norm{Q_a\mathcal Lv}=\norm{B_av}$. The projectors $Q_a$ for different classes are orthogonal, since a mark lies in one class, and $\sum_a\norm{B_av}^2=\sum_a\norm{Q_a\mathcal Lv}^2\le\norm{\mathcal Lv}^2$.
\end{proof}

We next describe how a reference query acts on the marked space. There, the reference query acts through a modified query, which answers from the residual record. The modified query sees the mark only through its output right halves, which it excludes from the legal extensions.

\begin{definition}\label{def:residual}
For a fixed mark $U$, the \emph{residual query} $\Orb_{\res,x}$ acts on the residual record $I'$ by the same reflection, answer and reflection as $\Orb_x$, except that the output right halves of $U$ are also excluded from the legal extensions. It answers from $I'$ alone; in particular, the presence of the queried input in $U$ does not constrain the residual input. Taking the direct sum over $U$ defines $\Orb_{\res,x}$ on the marked space.
\end{definition}

As in \cref{lem:sector}, deleting the pair at $x$ partitions the residual basis into sectors. Some of these sectors have no legal extensions, and on them the reflection is the identity. So, the residual query is unitary. It commutes with $P_{\rm m}$, because it reads the output right halves of the mark but not its inputs (\cref{fig:marks}). For fixed $x$ we write $\Mk=\Mk_{\hit}+\Mk_{\miss}$, where $\Mk_{\hit}$ keeps the marks that contain a pair with input $x$, and $\Mk_{\miss}$ keeps those that do not. The decomposition depends on $x$, but $\Mk$ and $\mathcal L$ do not. The next two lemmas treat the two parts in turn.

\begin{lemma}\label{lem:miss}
On the whole reference space,
\[
\Mk_{\miss}\Orb_x=\Orb_{\res,x}\Mk_{\miss}.
\]
\end{lemma}

\begin{proof}
Fix a sector at $x$ with base $I$, so $x\notin\dom(I)$. The marks avoiding $x$ in $I$ and in every extension $I_{x\mapsto y}$ are exactly the marks contained in $I$. For each such mark $U$, we relabel the sector basis by
\[
\ket I\mapsto\ket{U,I\setminus U},\qquad
\ket{I_{x\mapsto y}}\mapsto\ket{U,(I\setminus U)_{x\mapsto y}}.
\]
We check that the relabelling turns the reference query into the residual query. The right halves excluded for the extensions of $I$ are those of $I\setminus U$ together with those of $U$, so this relabelling sends $\ket{+_{I,x}}$ to the residual uniform extension, with the same normalisation $d_{I,x}$. It also preserves the answer at $x$, including the case in which $x$ is undefined. So, both reflections and the answer commute with the relabelling; in particular, the coefficient of the base record after a deletion agrees. Summing over $U$ gives $\Mk_{\miss}$ on this sector, and the sectors span the space.
\end{proof}

\begin{lemma}\label{lem:hit}
For $v$ supported on records of size at most $t$,
\[
\norm{P_{\rm m}\Mk_{\hit}v}\le\sqrt{2t/M}\,\norm v .
\]
\end{lemma}

\begin{proof}
We first bound the norm before the mark average. A record of size at most $t$ with a pair at $x$ has at most $t$ marks containing that pair: the pair alone, and at most $t-1$ marks that consist of it and another pair of its class. A record without a pair at $x$ has none. Before averaging, the labels $\ket{U,I'}$ of the lift are all distinct, since $U$ and $I'$ determine the record and the mark. So, $\norm{\Mk_{\hit}v}^2\le t\norm v^2$.

We now apply the mark average. An orbit of a mark of size $j\in\{1,2\}$ under the mark translations has $M$ points. The reason is that a translation that fixes the marked basis vector fixes each marked pair, which its output distinguishes, so it is zero. At most $j\le2$ points of the orbit contain a pair at $x$. For coefficients $w_\delta$ supported on those points, the Cauchy--Schwarz inequality gives
\[
\frac1M\Bigl\|\sum_\delta w_\delta\Bigr\|^2\le\frac2M\sum_\delta\norm{w_\delta}^2 .
\]
Distinct orbits are orthogonal, so $\norm{P_{\rm m}\Mk_{\hit}v}^2\le(2/M)\norm{\Mk_{\hit}v}^2\le(2t/M)\norm v^2$.
\end{proof}

The bound of \cref{lem:hit} estimates a coherent sum over an orbit: the mark average spreads the at most two points that contain a pair at $x$ over the $M$ points of the orbit. The induction below controls $\norm{\mathcal L\psi_t}$, and \cref{lem:dominate} then bounds the removed component. With these three lemmas we can prove \cref{lem:progress}, in the slightly stronger form
\[
\norm{(1-E)\psi_t}\le\norm{\mathcal L\psi_t}\le\sqrt{2/M}\sum_{j=0}^{t-1}\bigl(\sqrt j+\sqrt{j+1}\bigr)\le t^2\sqrt{2/M},
\]
together with the bound $2\sqrt2\,t^{3/2}/\sqrt M$ for the same sum.

\begin{proof}[Proof of \cref{lem:progress}]
We first bound the error of one query. By \cref{lem:miss}, and since $\Orb_{\res,x}$ commutes with $P_{\rm m}$,
\begin{equation}\label{eq:comm}
\mathcal L\Orb_x-\Orb_{\res,x}\mathcal L
=P_{\rm m}\Mk_{\hit}\Orb_x-\Orb_{\res,x}P_{\rm m}\Mk_{\hit}.
\end{equation}
On a unit vector supported on sizes at most $j$, \cref{lem:hit} bounds the first term by $\sqrt{2(j+1)/M}$, since one query adds at most one pair, and the second by $\sqrt{2j/M}$, since the residual query is unitary. By \cref{lem:block} the same holds for the controlled queries on a coherent input.

We now add the errors of the query slots. The operator $\mathcal L$ acts only on the record register, so it commutes with the adversary's gates, even those that change the input register. The empty record has no marks, so $\mathcal L\psi_0=0$. Before slot $j+1$ the reference state has sizes at most $j$, so each slot increases $\norm{\mathcal L\psi}$ by at most $\sqrt{2/M}(\sqrt j+\sqrt{j+1})$. Summing over $j<t$ and applying \cref{lem:dominate} gives the first two inequalities. The last two follow from $\sqrt j+\sqrt{j+1}\le2j+1$, with $\sum_{j<t}(2j+1)=t^2$, and from $\sqrt j+\sqrt{j+1}\le2\sqrt t$.
\end{proof}

\subsection{A new input}\label{app:lr4-new}\label{sec:lr4-new}

We prove \cref{lem:new}, which concerns a vector that is undefined at $x$. Even if $x$ is absent from the record, its middle may already be an occupied address of $K$. We bound this event first, and only then use a fresh value of $k$. If both selected addresses are new, the simulation writes two cells. The next lemma shows that the old record can still be recovered after these writes; the recovery uses the old tables, and it never recovers a record from the augmented tables.

\begin{lemma}\label{lem:fresh}
On a basis state in the support of $\Jp\ket I$ with $x\notin\dom(I)$, suppose that the middle $m=r_0+h(a_0)$ is not an occupied $K$ address. After $T$ is applied at $K[m]$, the old basis state and the new value of $K[m]$ can be recovered. If, in addition, $c=a_0+K[m]$ is not an occupied $F$ address, the same holds after $T$ is applied at $F[c]$, whether or not the augmented record passes the tests.
\end{lemma}

\begin{proof}
The registers $x$ and $h$ give $m$. We read $K[m]$ to obtain $c$ before erasing anything. If $F[c]$ was written, we read and erase it first, and then we erase $K[m]$. The checks guarantee that exactly these cells were empty before the writes, so the erasures recover the old tables. These passed the old tests, so \cref{lem:decode} recovers the old record from them. The recovery is injective across old records and across their sizes, and it uses no matching on the augmented tables.
\end{proof}

\begin{proof}[Proof of \cref{lem:new}]
We follow the vector $\Jp\xi$ through the two steps $V_{K,x}$ and $V_{F,x}$ of $V_x$, and then compare the result with $\Jp C\xi$. At each of three points we split the current vector by a diagonal projection, without renormalising, and call the discarded vectors $r_1,r_2,r_3$ (\cref{fig:discards}). All norms below are relative to $\norm\xi$.

The first discard is made before $V_{K,x}$: we discard the terms in which $m=r_0+h(a_0)$ is already an occupied $K$ address. An old pair of class $a_0$ has a different input right half, so its middle differs from $m$. For an old pair of another class, the two values of $h$ are independent, so the middles collide with probability $1/M$ before conditioning. Conditioning on $Z_I$ costs at most a factor two (\cref{lem:tests}), and $\Wp_I$ does not involve $h$. So, the squared fraction discarded is at most $2s/M$, and since the columns are disjoint (\cref{lem:decode}), $\norm{r_1}\le\sqrt{2s/M}$. This charges the collision to the conditional distribution of $h$; it does not treat $h(a_0)$ as fresh.

We next apply $V_{K,x}$ to the remaining terms. The cell $K[m]$ is empty, so it becomes uniform, and so does $c=a_0+K[m]$. The second discard consists of the terms in which $c$ is an occupied $F$ address, a fraction $s/M$ for each old term. By \cref{lem:fresh} the terms are orthogonal, so $\norm{r_2}\le\sqrt{s/M}$. We call the remaining vector $\eta_0$. Now $V_{F,x}$ writes a uniform value into the empty cell $F[c]$, equivalently a uniform $u=m+F[c]$, and we set $\eta:=V_{F,x}\eta_0$. Since $\Jp$ preserves norms on $\R_\Lambda(S)$ (\cref{lem:iso,lem:decode}), and projections and unitaries do not increase norms, $\norm{\eta}\le\norm\xi$.

For the third discard, we set $y:=\omega(c,u)$ and keep only the terms with $y\in Y_{I,x}$ and $\Wp_{I_{x\mapsto y}}$. We call the result $\eta'$, so $\eta=\eta'+r_3$. The two new addresses differ from all old ones, so $Z_{I_{x\mapsto y}}$ holds. By \cref{lem:fresh}, the squared weight of each surviving $(c,u)$ is the old squared weight divided by $M^2$. To bound the last discard, we enlarge this sum of nonnegative numbers to all $(c,u)$ by dropping the earlier success indicators. For fixed $\omega$ the endpoint is then uniform, so the illegal fraction is $s/M$, and for each fixed legal $y$ the remaining failure probability, averaged over $\omega\mid\Wp_I$, is at most $24e_n^2$ by \cref{lem:tests}. Thus, $\norm{r_3}^2\le s/M+24e_n^2$. We enlarge only after orthogonality is established, and we never assume that a new test depends on the final fresh value.

We now collect the three discards. The exact decomposition is $V_x\Jp\xi=\eta'+r_3+V_{F,x}r_2+V_xr_1$. The propagated discards need not be orthogonal, so we use the triangle inequality: $\norm{V_x\Jp\xi-\eta}\le\norm{r_1}+\norm{r_2}$ and $\norm{V_x\Jp\xi-\eta'}\le\norm{r_1}+\norm{r_2}+\norm{r_3}$.

It remains to compare $\eta'$ with $\Jp C\xi$. The two vectors have the same support. Indeed, every reference label in $\Jp C\xi$ occurs in $\eta'$, since deleting the pair at $x$ preserves the tests and frees both selected addresses; conversely, the accepted writes give exactly the entries~\eqref{eq:plant} of the extended record. We compare the amplitudes on this support. For fixed $I$, $y$, $h$, $\omega$ on the common support, let $p_Z=p_Z(I,x)$ and $p_W(y)=p_W(I,x,y)$ be as in \cref{lem:tests} with $W^\Lambda=\Wp$. Relative to the old amplitude, the two writes contribute $M^{-1/2}$ each, so $1/M$ in total. The reference contributes $d_{I,x}^{-1/2}$ from the uniform extension and $p_Z^{-1/2}p_W(y)^{-1/2}$ from the further conditioning in~\eqref{eq:J}; there is no factor for a fresh cell of $h$, since the whole table is retained. \Cref{lem:decode} separates the different extended records and their old bases, so
\[
\norm{\eta'-\Jp C\xi}^2=\sum_I\norm{\beta_I}^2\frac1{d_{I,x}}\sum_{y\in Y_{I,x}}\Bigl(1-\sqrt{\frac{d_{I,x}\,p_Z(I,x)\,p_W(I,x,y)}{M^2}}\Bigr)^2 .
\]
Since $d_{I,x}=M(M-s)$, the argument of the square root lies between $(1-s/M)(1-24e_n^2)^2$ and $1$, and $1-\sqrt u\le1-u$ on $[0,1]$. So, each squared difference is at most $(s/M+48e_n^2)^2$, and $\norm{\eta'-\Jp C\xi}\le s/M+48e_n^2$.

Collecting the four contributions, $\norm{V_x\Jp\xi-\Jp C\xi}$ is at most
\[
\Bigl(\sqrt{2s/M}+\sqrt{s/M}+\sqrt{s/M+24e_n^2}+s/M+48e_n^2\Bigr)\norm\xi,
\]
and $\norm{V_x\Jp\xi-\eta}\le(\sqrt{2s/M}+\sqrt{s/M})\norm\xi$. In the range~\eqref{eq:range} these are at most $9e_n\norm\xi$ and $3e_n\norm\xi$ (item~\ref{num:lr4-new} of \cref{app:constants}). This proves~\eqref{eq:new} and~\eqref{eq:prefix}, and the vectors $\eta_0$ and $\eta$ have the stated properties by their construction.
\end{proof}

\subsection{An existing input}\label{app:lr4-existing}\label{sec:lr4-existing}

We prove \cref{lem:defined}, which concerns a zero-sum vector that is defined at $x$. We first bound the effect of the reflection on the selected $K$ cell (\cref{lem:K}), and then compute the Gram matrix for the selected $F$ cell (\cref{lem:gram}). The two are combined in the proof of \cref{lem:defined} at the end of this subsection. \Cref{lem:K} is used again for the uniform extension in \cref{app:lr4-one}.

\begin{lemma}\label{lem:K}
Let $v$ be a table vector supported on basis states with a complete path at $x$ and at most $n$ occupied $F$ addresses. Then
\begin{equation}\label{eq:K}
\norm{(V_{K,x}-1)v}\le\sqrt{2n/M}\,\norm v .
\end{equation}
\end{lemma}

\begin{proof}
The address $m$ of the selected cell is determined by $x$ and $h$, which $V_{K,x}$ does not modify. Once the value of $K[m]$ is erased, at most $n$ values remain possible on the support, because $a_0+K[m]$ must be one of the occupied $F$ addresses. \Cref{lem:cell} gives the bound.
\end{proof}

This bound holds for all such tables, including tables from which no record can be recovered. For the $F$ cell the situation is different: the erased value can be anything in $\D$, and the multiplicity bound of \cref{lem:cell} would be useless. We resolve this by grouping the terms exactly. After erasure, two terms interfere only if they come from the same old record and agree on the address $c$; for a fixed $\omega$, these are the answers $y$ with the same left half of $\omega^{-1}(y)$.

For each possible last address $c$, the $M$ outputs $\omega(c,u)$ as $u$ varies form a \emph{fibre}. If we erase $F[c]$ but remember its address, different outputs in this fibre can give the same remaining tables. The next lemma identifies precisely which amplitudes can add. Its Gram matrix lists the inner products of the vectors obtained by applying $V_{F,x}-1$ to the images of the defined basis records.

\begin{lemma}\label{lem:gram}
Let $\Xi_F:=(V_{F,x}-1)\Jp$, restricted to the defined basis columns $\ket{I_{x\mapsto y}}$ of $\R_\Lambda(S)$ in these sectors. Then $\Xi_F^\dagger\Xi_F$ is block diagonal in the base $I$. Writing $\lambda(y):=\omega^{-1}(y)_L$ and $p_W(y)=p_W(I,x,y)$ for the probability of \cref{lem:tests} with $W^\Lambda=\Wp$, its entry in the block of $I$ is
\begin{equation}\label{eq:gram}
\bigl(\Xi_F^\dagger\Xi_F\bigr)_{y,y'}=\frac2M\,\frac{\Pr_D\bigl[\Wp_{I_{x\mapsto y}}\cap\Wp_{I_{x\mapsto y'}}\cap\{\lambda(y)=\lambda(y')\}\bigm|\Wp_I\bigr]}{\sqrt{p_W(y)\,p_W(y')}}.
\end{equation}
\end{lemma}

\begin{proof}
We first show that the Gram matrix is block diagonal. Erase the selected $F$ value, keeping its address. The retained registers $x$, $h$ and $K$ determine $m$ and $c$. The matrix of \cref{lem:decode} uses only the $K$ values and the occupied addresses, so the matching is still determined. The pair at $x$ uses exactly the two selected cells, since evaluation from a fixed input has a unique path and the planted one exists. Delete both cells. The residual record stays in $\R_\Lambda(S)$, since only class $a_0$ changed, and removing the pair preserves the old tests. So, the retained label determines $I$, even if the deletion removed class $a_0$ entirely, and different old records cannot interfere in~\eqref{eq:cell}.

We next compute the entries of one block, so fix $I$, $h$ and $\omega$. Two admissible extensions with the same $c$ have identical retained labels, because their new $m$ and $K[m]$ agree and all other cells are unchanged; different $y$ in such a fibre give different erased values. Any two legal endpoints have the same input set, so the tests on $h$ coincide, and identical full $h$ labels pair one-to-one:
\[
Z_{I_{x\mapsto y}}=Z_{I_{x\mapsto y'}},\qquad\sum_h\sqrt{\Pr[h\mid Z_{I_{x\mapsto y}}]\Pr[h\mid Z_{I_{x\mapsto y'}}]}=1 .
\]
This holds even if conditioning changes the distribution of $h(a_0)$. For $\omega$, the product of the two square-root amplitudes is $\Pr_D[\omega\mid\Wp_I]/\sqrt{p_W(y)\,p_W(y')}$ on the intersection of the two tests, and the addresses coincide exactly when $\lambda(y)=\lambda(y')$. Now~\eqref{eq:cell} gives~\eqref{eq:gram}. The formula contains the joint probability of the two tests, so it uses no pairwise independence of the two success events.
\end{proof}

The diagonal of~\eqref{eq:gram} alone gives nothing useful. The reason is that when all $M$ answers in a fibre carry equal coefficients, the fibre sum is large. We resolve this with the zero-sum condition: for either $D$, a fibre $\{y:\lambda(y)=c\}$ is spread over many right halves, and then the off-diagonal terms of the fibre sums cancel on average.

\begin{proof}[Proof of \cref{lem:defined}]
The first identity is \cref{lem:sector}. For the inequality, we first bound $(V_{F,x}-1)\Jp\zeta$. In a fixed block, suppress $I$, extend $\beta_y$ by zero outside $Y_{I,x}$, and put $w_y:=\ind[\Wp_{I_{x\mapsto y}}]/\sqrt{p_W(y)}$ on legal points and $w_y:=0$ elsewhere. By \cref{lem:gram}, the contribution of this sector to the squared $F$ perturbation is
\begin{equation}\label{eq:fiber}
\frac2M\,\E_{D\mid\Wp_I}\Bigl[\sum_c\Bigl\|\sum_{y:\lambda(y)=c}w_y\beta_y\Bigr\|^2\Bigr],
\end{equation}
which holds for vector coefficients by tensoring the Gram form with the identity. We write $w_y=1+(w_y-1)$ and bound the two parts separately, using the triangle inequality in the direct sum over $\omega$ and $c$.

Consider first the part with all weights equal to one, and write $b_I^2:=\sum_y\norm{\beta_y}^2$. Before conditioning, the expected sum of squared fibre sums is at most $b_I^2$, for the following reason. When $D=\phi$, two distinct points with the same right half never have the same $\lambda$, and two points with distinct right halves have the same $\lambda$ with probability $1/M$, so expanding the squares leaves the off-diagonal contribution
\[
\frac1M\Bigl(\Bigl\|\sum_y\beta_y\Bigr\|^2-\sum_w\Bigl\|\sum_{y:y_R=w}\beta_y\Bigr\|^2\Bigr)\le0,
\]
because $\sum_y\beta_y=0$. When $D=\upsilon$, each off-diagonal probability is $(M-1)/(M^2-1)=1/(M+1)$, and the contribution is $-b_I^2/(M+1)\le0$. Conditioning the whole nonnegative sum on $\Wp_I$ costs at most a factor two, so with the factor $2/M$ this part contributes at most $(2/\sqrt M)\,b_I$ to the norm.

Consider next the weight correction. We have $\E[w_y^2]=1$ and $\E[w_y]=\sqrt{p_W(y)}$ for legal $y$, so
\[
\E_{D\mid\Wp_I}\bigl[|w_y-1|^2\bigr]=2\bigl(1-\sqrt{p_W(y)}\bigr)\le2(1-p_W(y))\le48e_n^2 .
\]
Every fibre has $M$ points, so for each fixed $\omega$ the Cauchy--Schwarz inequality gives
\[
\sum_c\Bigl\|\sum_{y:\lambda(y)=c}(w_y-1)\beta_y\Bigr\|^2\le M\sum_y|w_y-1|^2\norm{\beta_y}^2 .
\]
We average over $\omega$ only now, and with the prefactor $2/M$, this part contributes at most $\sqrt{96}\,e_n\,b_I$. Since the inequality holds for each fixed $\omega$, no independence between a fibre and the tests is used.

Summing the orthogonal old blocks gives $\norm{(V_{F,x}-1)\Jp\zeta}\le(2/\sqrt M+\sqrt{96}\,e_n)\norm\zeta$. It remains to include the $K$ cell. We have $V_x-1=V_{F,x}(V_{K,x}-1)+(V_{F,x}-1)$, which applies both differences to the original vector. So, with \cref{lem:K} and since $\Jp$ preserves norms on $\R_\Lambda(S)$,
\[
\norm{(V_x-1)\Jp\zeta}\le\bigl(\sqrt{2n/M}+2/\sqrt M+\sqrt{96}\,e_n\bigr)\norm\zeta\le14e_n\norm\zeta
\]
(item~\ref{num:lr4-def} of \cref{app:constants}).
\end{proof}

\subsection{The uniform extension and one complete query}\label{app:lr4-one}\label{sec:lr4-one}

\begin{proof}[Proof of \cref{lem:twice}]
We use the vector $\eta=V_{F,x}\eta_0$ from \cref{lem:new}, which is taken before the endpoint tests. Its path at $x$ is complete, so \cref{lem:K} applies to it. Also $Q_xV_{F,x}\eta=Q_x\eta_0=0$, because the selected $F$ cell is empty in every term of $\eta_0$, and no other pairing can complete a path from the same input, since the successive addresses are forced. Writing $V_x^2\Jp\xi=V_x(V_x\Jp\xi-\eta)+V_{F,x}\eta+V_{F,x}(V_{K,x}-1)\eta$,
\[
\norm{Q_xV_x^2\Jp\xi}\le\norm{V_x\Jp\xi-\eta}+\norm{(V_{K,x}-1)\eta}\le\bigl(\sqrt{2s/M}+\sqrt{s/M}+\sqrt{2n/M}\bigr)\norm\xi,
\]
by the proof of \cref{lem:new} and \cref{lem:K}. This is at most $5e_n\norm\xi$ (item~\ref{num:lr4-twice} of \cref{app:constants}). The argument works with $\eta$ throughout, so we never recover a record from a possibly illegal augmented record.
\end{proof}

\begin{proof}[Proof of \cref{lem:one}]
We write $v=v_\perp+v_+$, where $v_+$ is the orthogonal projection of $v$ onto the uniform extensions~\eqref{eq:plus}. Then $v_\perp$ is the sum of an undefined vector and a defined zero-sum vector. Both parts lie in $\R_\Lambda(S)$, because a whole sector has the same spectator counts, and their base sizes are at most $t$, even when $C$ creates an extension of size $t+1$. We bound the error of the query on the two parts separately.

For $v_\perp$, we first treat the first half of the query. \Cref{lem:new,lem:defined} give $\norm{V_x\Jp v_\perp-\Jp Cv_\perp}\le(9+14)e_n\norm{v_\perp}$. Now $Cv_\perp$ is defined, and $\tilde L_x\Jp=\Jp L_x$ on defined vectors by~\eqref{eq:plant}: the planted path at a recorded input gives the recorded answer. We use this identity on defined vectors only.

For the second half of the query, set $w:=L_xCv_\perp$ and split it into its zero-sum part and its uniform-extension part, $w=w_0+C\xi'$ with $\xi'$ undefined. For $w_0$, the recompression error is bounded by \cref{lem:defined}, since $\norm{(V_x^\dagger-1)z}=\norm{(V_x-1)z}$. For $C\xi'$,
\[
\norm{V_x^\dagger\Jp C\xi'-\Jp\xi'}=\norm{\Jp C\xi'-V_x\Jp\xi'}\le9e_n\norm{\xi'}.
\]
So, $\norm{V_x^\dagger\Jp w-\Jp Cw}\le(9+14)e_n\norm w$. Since $\tilde L_x$ and $V_x$ are unitary and $\norm w=\norm{v_\perp}$, the error on $v_\perp$ is at most $2(9+14)e_n\norm{v_\perp}$.

For $v_+$, write $v_+=C\xi$ with $\xi$ undefined. The reference query fixes $v_+$ (\cref{lem:sector}), so the error is $\norm{(\phys_x-1)\Jp v_+}=\norm{(\tilde L_x-1)V_x\Jp C\xi}$. By~\eqref{eq:Apiece},
\begin{align*}
\norm{(\tilde L_x-1)V_x\Jp C\xi}&\le\norm{(\tilde L_x-1)(V_x\Jp C\xi-V_x^2\Jp\xi)}+\norm{(\tilde L_x-1)Q_xV_x^2\Jp\xi}\\
&\le2\norm{\Jp C\xi-V_x\Jp\xi}+2\norm{Q_xV_x^2\Jp\xi}\le2(9+5)e_n\norm{v_+},
\end{align*}
by \cref{lem:new,lem:twice}.

It remains to combine the two parts. The inputs $v_\perp$ and $v_+$ are orthogonal, but their errors need not be, so we add the norms of the two errors. By the triangle inequality and the Cauchy--Schwarz inequality in $\mathbb R^2$, the total error is at most $\sqrt{(2\cdot23)^2+(2\cdot14)^2}\;e_n\norm v$, which is below $54e_n\norm v$ (item~\ref{num:lr4-one} of \cref{app:constants}).
\end{proof}

\subsection{Recombining the character spaces}\label{app:lr4-global}

We prove \cref{lem:controlled,lem:transfer} and \cref{prop:step}. \Cref{lem:one} bounds the step error for one input $x$ and on one enlarged space. Here we first recombine the enlarged spaces and the inputs, which gives the step error of the local map, and we then pass from the local map to the global map.

\begin{proof}[Proof of \cref{lem:controlled}]
By \cref{lem:block} it suffices to bound each block, so fix $x$. We first list the operators that commute with the spectator translations. The spectator translations, which have $\delta_{a_0}=0$, permute the bases of the sectors at $x$, and leave $Y_{I,x}$ and the answer at $x$ unchanged; the spectator class sizes are constant within each sector. So, $C_x$, $L_x$ and $\Orb_x$ commute with $\Ep$ and with the spectator character projectors $R_\nu$. In simulation $D$, $\phys_x$ reads $h$ only at $a_0$, so it commutes with the spectator translations of $h$ and with their character projectors $H_\nu$.

Put $\Xi_x:=\phys_x\Jp-\Jp\Orb_x$. Averaging the identity of \cref{lem:characters} with the character weights gives $\Jp R_\nu=H_\nu\Jp$, and with the commutations above,
\begin{equation}\label{eq:intertwine}
\Xi_xR_\nu=H_\nu\Xi_x .
\end{equation}
Since $R_\nu$ commutes with $\Ep$, the vector $v_\nu:=R_\nu\Ep v$ lies in $\R_{\{a_0\}}(\supp\nu)$ by \cref{lem:enlarged}, and \cref{lem:one} applies to it, with the support fixed for the whole comparison. By~\eqref{eq:intertwine} the errors for distinct characters lie in the orthogonal ranges of the $H_\nu$, so
\[
\norm{\Xi_x\Ep v}^2=\sum_\nu\norm{\Xi_xv_\nu}^2\le(54e_{t+1})^2\sum_\nu\norm{v_\nu}^2=(54e_{t+1})^2\norm{\Ep v}^2 .
\]
This sum is over the orthogonal character components, whereas the enlarged spaces overlap. Finally $\norm{\Ep v}\le\norm v$, and $\Xi_x\Ep v=(\phys_x\Bmap_x-\Bmap_x\Orb_x)v$ because $\Orb_x$ commutes with $\Ep$.
\end{proof}

\begin{proof}[Proof of \cref{lem:transfer}]
For fixed $x$,
\[
\Bmap_x-\Bmap=(\Jp-J)E+\Jp(\Ep-E).
\]
The first term is bounded by~\eqref{eq:testchange}. For the second term, $E\le\Ep$ and the two commute, so $\Ep-E$ is a projector whose range lies in the range of $\Ep$, where $\Jp$ preserves norms by \cref{lem:iso}. So, the second term has norm $\norm{(\Ep-E)v}\le\norm{(1-E)v}$. In particular, the unrestricted $J$ is applied only after the filter $E$, and never to a removed component. Over the controlled input, the second terms sum in squared norm to at most $\norm{(1-E)v}^2$, because $E$ does not depend on the input register, and the triangle inequality between the two terms completes the proof.
\end{proof}

\begin{proof}[Proof of \cref{prop:step}]
We insert the local map on both sides of the query (\cref{fig:transfer}):
\[
\phys\Bmap-\Bmap\Orb=\phys(\Bmap-\Bmap_{\rm loc})+(\phys\Bmap_{\rm loc}-\Bmap_{\rm loc}\Orb)+(\Bmap_{\rm loc}-\Bmap)\Orb .
\]
The middle term is at most $54e_{t+1}$ by \cref{lem:controlled}. The first term is propagated by the unitary $\phys$, so on $\psi_t$ it has the norm of $(\Bmap-\Bmap_{\rm loc})\psi_t$, which is at most $(3t+\sqrt2\,t^2)/\sqrt M$ by \cref{lem:transfer,lem:progress}. The last term acts on $\Orb\psi_t$, the reference state just after the slot, which has sizes at most $t+1$; it is at most $(3(t+1)+\sqrt2\,(t+1)^2)/\sqrt M$. Both outer terms together are below $9e_{t+1}$ (item~\ref{num:lr4-step} of \cref{app:constants}), and $54+9=63$. Thus, the progress bound is used only on the reference states $\psi_t$ and $\Orb\psi_t$, which the experiment reaches.
\end{proof}
\section{Deferred proofs for five rounds}\label{app:lr5}

This appendix proves the lemmas of \cref{sec:lr5}. The proofs appear in the order in which the lemmas are stated there, and they use the definitions, the names and the notation of that section. The range~\eqref{eq:fiveRange} is assumed throughout. Two auxiliary statements that are used only inside this appendix are stated here: \cref{lem:inter} on the answers at recorded inputs, and \cref{lem:lr5-gram} on the last cell of a chain.

\subsection{Forest records and the simulation}\label{app:lr5-oracles}

\begin{proof}[Proof of \cref{lem:forestcount}]
We count the legal answers whose right half is a vertex without an edge. At most $s$ vertices of the output side carry an edge. Choose $y$ whose right half is one of the at least $M-s$ other vertices, and any of the $M$ left halves. Then $y\notin\im(I)$, and the new edge ends at a vertex of degree zero, so it closes no cycle. This gives $M(M-s)$ legal answers. For an inverse query we apply the same argument to $I^{-1}$.
\end{proof}

\begin{proof}[Proof of \cref{lem:forestsector}]
We first prove that the sectors partition the basis and that the queries are unitary. Deleting the pair at $x$ from a forest record has exactly one result, because the record is a partial injection, and the result is a forest record; conversely, a legal extension lies in exactly that sector. So, the sectors partition the basis, and $C_x$ is a direct sum of reflections and identities. $L_x$ permutes the response basis on each record and $\FI$ permutes the record basis, so all reference queries are unitary, and $\Orb^\pm$ is unitary by \cref{lem:block}.

We next consider the sizes. A query keeps each record in its sector, where the sizes differ by at most one, and reversal preserves size. So, all sizes after $t$ slots are at most $t$, and every base used at slot $t+1\le q$ has size $s<M$; by \cref{lem:forestcount}, $d_{I,x}\ge M(M-s)>0$. The rest follows from \cref{lem:reflect} as in \cref{lem:sector}.
\end{proof}

\begin{proof}[Proof of \cref{lem:lr5-exact}]
We follow the proof of \cref{lem:exact}, first for forward queries. Let $T_{\rm all}$ apply $T$ to every cell of the three tables; it maps the uniform superposition of triples of truth tables to the empty tables. By linearity it is enough to consider a basis state in which the tables hold truth tables $h,k,f$. As in the proof of \cref{lem:exact}, $V_xT_{\rm all}$ applies $T$ to every cell except the three queried ones: the first selected reflection cancels its own factor and exposes $h(a)$, the next exposes $k(m)$, and the last exposes $f(c)$. So, $\tilde L_x$ adds the true answer $P_\tau(x)$ on every term without altering these controls. Undoing $V_x$ gives $\phys_xT_{\rm all}=T_{\rm all}L^{\rm tt}_x$ on such triples, where $L^{\rm tt}_x$ adds $P_\tau(x)$.

For inverse queries, $\Theta$ exchanges the $H$ and $F$ tables cell by cell and relabels the twirl, so it commutes with $T_{\rm all}$. On such a basis state it maps $(\pi,\omega,h,k,f)$ to $(\omega^{-1},\pi^{-1},f,k,h)$, whose forward function is
\[
\pi^{-1}\circ \RoundRight_h\circ \RoundLeft_k\circ \RoundRight_f\circ\omega^{-1}=P_\tau^{-1},
\]
because every round is an involution. Hence $\Theta L^{\rm tt}_x\Theta$ adds $P_\tau^{-1}(x)$, and $\phys^{(1)}_xT_{\rm all}=T_{\rm all}\Theta L^{\rm tt}_x\Theta$.

It remains to compare the two experiments. The adversary's unitaries commute with $T_{\rm all}$. So, by induction over the slots, the state of simulation $D$ is $T_{\rm all}$ applied to the purification of the bidirectional experiment with $P_\tau$, in which both directions read the same registers for both values of the direction qubit. Tracing out the environment gives the classical mixture, also after adaptive queries (\cref{fact:local}). When $D=\phi$ the permutation $P_\tau$ is $\LR_5$, and when $D=\upsilon$ it is uniform (\cref{sec:lr5-twirl}).
\end{proof}

\subsection{Tests, covers and the comparison map}\label{app:lr5-map}\label{sec:lr5-answers}

\begin{proof}[Proof of \cref{lem:lr5-tests}]
We first prove the two invariance assertions. Deleting a pair removes conditions, so deletion preserves the tests. Reversing the record and flipping the twirl exchanges $a_i$ and $c_i$ for every $i$. So, the condition $a_i+c_i\ne a_j+c_k$ becomes $c_i+a_i\ne c_k+a_j$, with $j$ and $k$ exchanged, and the exemption~\eqref{exempt} is exchanged in the same way.

We next bound the probability of one forbidden equality. When $D=\phi$, $a_i=x_{i,L}+G_1(x_{i,R})$ and $c_i=y_{i,L}+G_2(y_{i,R})$. A distinctness condition $a_i\ne a_j$ cannot fail when $x_{i,R}=x_{j,R}$, because then $x_{i,L}\ne x_{j,L}$, and fails with probability $1/M$ otherwise; the same holds for the $c_i$. A nonexempt equality $a_i+c_i=a_j+c_k$ has $x_{i,R}\ne x_{j,R}$ or $y_{i,R}\ne y_{k,R}$, so $G_1(x_{i,R})$ or $G_2(y_{i,R})$ appears once; it is uniform and independent of the other terms, and the probability is $1/M$. When $D=\upsilon$, condition on the opposite side and on one point of a pair of distinct points; at most $M$ of the remaining $M^2-1$ values of the other point give the required left half, so the probability is at most $M/(M^2-1)\le2/M$. When $D=\upsilon$ the exempt equalities need not hold, but they are not conditions of the test, so we do not charge them to the failure probability.

It remains to count the conditions. At size $n$ there are at most $n(n-1)$ distinctness conditions and $n(n-1)^2$ four-term conditions, at most $n^3$ in all, so the failure probability is at most $2n^3/M\le1/2$ by the range~\eqref{eq:fiveRange}. Adding the last pair introduces at most $3n^2$ new conditions, of total probability at most $6n^2/M$. A failure of $W_{I_{x\mapsto y}}$ given $W_I$ needs one of them to fail, and the transfer inequality~\eqref{eq:transfer} with $\Pr_D[W_I]\ge1/2$ gives~\eqref{prob}.
\end{proof}

\begin{proof}[Proof of \cref{lem:cover}]
We first determine which cells can share a chain in a cover. Every chain of a cover contains exactly one $K$ cell, so it suffices to identify the partners of each $K$ cell. In any cover, the chain that contains $K[m_i]$ uses some $H[a_j]$ and some $F[c_k]$, and by \cref{def:chain5} it needs $c_k=a_j+K[m_i]=a_j+a_i+c_i$, that is, $a_i+c_i=a_j+c_k$. If $j=i$, then $c_k=c_i$, so $k=i$ by distinctness; if $k=i$, then $a_j=a_i$, so $j=i$. Otherwise $j,k\ne i$, and since the planted triple passes the test, the equality must be exempt.

Now choose a pair $i$ whose edge is incident to a leaf of the forest, say with an input vertex $x_{i,R}$ of degree one; the output side is symmetric. No other pair $j$ has $x_{j,R}=x_{i,R}$, so the exemption~\eqref{exempt} cannot hold with $j\ne i$, and every cover contains the planted chain $H[a_i],K[m_i],F[c_i]$. Remove these three cells (\cref{fig:peel}). The remaining cells are planted for the forest record with pair $i$ deleted, which still passes the test, and the other chains of the cover form a cover of them. Repeating this on the remaining forest, which always has a leaf, forces every chain of every cover to be planted. So, the planted partition is the only cover. The argument compares the planted partition with an arbitrary partition of the occupied cells into chains, and the arbitrary partition need not satisfy any test. For the second assertion, \cref{sec:lr5-tests} gives an example of an extra chain.
\end{proof}

\begin{proof}[Proof of \cref{lem:lr5-iso}]
By \cref{lem:cover}, a basis state $\ket\tau\ket{H,K,F}$ in the support of $J\ket I$ determines the cover of its tables. Reading the values along each chain of the cover recovers its endpoints by~\eqref{chain}, $(a_i,m_i+H[a_i])$ and $(c_i,m_i+F[c_i])$, then the pair $x_i\mapsto y_i$ by undoing the twirl, and its middle $m_i$. So, the basis state determines $I$ and the assignment of middles. Thus, the terms of $J\ket I$ for different records, and for different assignments, have disjoint supports. Each $J\ket I$ has norm one, since the conditional distribution of $\tau$ is a probability distribution and there are $\ff Ms$ assignments.
\end{proof}

\begin{proof}[Proof of \cref{lem:flipJ}]
We compare the two sides on a basis record $I$. Let $(\pi',\omega'):=(\omega^{-1},\pi^{-1})$. For the reversed record $I^{-1}=\{y_i\mapsto x_i\}$ under the flipped twirl, the endpoints are $\pi'(y_i)=(c_i,u_i)$ and $\omega'^{-1}(x_i)=(a_i,r_i)$. With the same middles, the planted entries~\eqref{plant} for $I^{-1}$ are $H'[c_i]=u_i+m_i$, $K'[m_i]=c_i+a_i$ and $F'[a_i]=m_i+r_i$, which are the tables $(F,K,H)$. The test is invariant by \cref{lem:lr5-tests}, and both distributions are invariant under the flip, so the amplitudes agree.
\end{proof}

A recorded query point has exactly one evaluation path in a planted triple. This gives the answer, and a way to recover the record after the last cell of that path is erased. The following lemma states both facts; we use the first for a complete query and the second for an existing input.

\begin{lemma}\label{lem:inter}
If $\zeta$ is a reference vector defined at $x$, then
\begin{equation}\label{inter}
\tilde L_xJ\zeta=JL_x\zeta .
\end{equation}
Also, on a planted triple of a record that contains $x$, if the value of the selected $F$ cell is erased, the remaining data determine the three cells of the planted chain at $x$, and deleting them leaves a planted triple of the record with the pair at $x$ deleted, which determines that record and its middles.
\end{lemma}

\begin{proof}
If the record contains $x$, its planted chain is the only evaluation path from $\pi(x)$, since each successive address $a$, $m$, $c$ is determined by the previous cells. So, $\tilde L_x$ adds the recorded answer, which proves~\eqref{inter}. For the second assertion, even if the value of the last cell is erased, $x$, $\tau$, $H$ and $K$ still determine $a$, $m$ and $c$. Deleting these three cells gives a triple that is planted for the old forest record, which still passes the test, and \cref{lem:cover} recovers that record and its middles.
\end{proof}

Both parts of \cref{lem:inter} rely on $x$ being recorded. For an undefined $x$, an extra chain from $\pi(x)$ could give an answer. So, we use~\eqref{inter} on defined vectors only.

\subsection{A new input}\label{app:lr5-new}\label{sec:lr5-new}

\begin{proof}[Proof of \cref{lem:lr5-new}]
We follow the vector $J\xi$ through the three steps $V_{H,x}$, $V_{K,x}$ and $V_{F,x}$ of $V_x$, and then compare the result with $JC_x\xi$ (\cref{fig:discards}). Write $(a,r):=\pi(x)$. Norms are relative to $\norm\xi$, and the discarded vectors $r_1,\dots,r_4$ are propagated by the remaining unitaries.

Before $V_{H,x}$, we discard the terms in which $a$ is an occupied $H$ address. Each old address coincides with $a$ with probability at most $2/M$ before conditioning, so by~\eqref{prob} and disjoint supports the squared fraction is at most $4s/M$, and $\norm{r_1}\le2\sqrt{s/M}$. After $V_{H,x}$ the new value $H[a]$ is uniform, so $m=r+H[a]$ is uniform; we discard the terms in which $m$ is already a middle, so that $\norm{r_2}\le\sqrt{s/M}$. After $V_{K,x}$ the new $c=a+K[m]$ is uniform; we discard the terms in which $c$ is an occupied $F$ address, so that $\norm{r_3}\le\sqrt{s/M}$. We call the remaining vector $\eta_0$, and put $\eta:=V_{F,x}\eta_0$. In $\eta$ the new $u=m+F[c]$ is uniform; we keep only the legal answers $y=\omega(c,u)$ that satisfy $W_{I_{x\mapsto y}}$, call the result $\eta'$, and put $r_4:=\eta-\eta'$.

The costs above rely on orthogonality, which comes from deleting the fresh cells. At each projection, we read the addresses before erasing anything. At the test on the middle, we delete only $H[a]$; at the test on $c$, we delete $K[m]$ and then $H[a]$; after the last write, we delete $F[c]$, $K[m]$ and $H[a]$, in that order. The earlier checks ensure that exactly these cells were empty, so the values just read and the old tables determine the history, including $I$ by \cref{lem:cover}. This uses the unique cover of the old tables only; the augmented tables may have several covers, and the proposed endpoint may be illegal. So, distinct histories are orthogonal at each projection, while across the propagated discards we use only the triangle inequality.

For the last discard, note that each surviving $(m,c,u)$ in $\eta$ has squared weight $M^{-3}$ times the old squared weight, for a fixed old basis label. We enlarge this sum of nonnegative numbers to all $(m,c,u)$ by dropping the earlier success indicators. For fixed $\tau$, the answer $y=\omega(c,u)$ is then uniform on $\D^2$, so illegal answers cost at most $1-d_{I,x}/N\le s/M$ by~\eqref{d}; for a fixed legal $y$, failure averaged over $D\mid W_I$ costs at most $12e^2$ by~\eqref{prob}. Thus, $\norm{r_4}^2\le s/M+12e^2$. No constraint involving only old cells is charged to a fresh value. The exact decomposition is
\[
V_xJ\xi=\eta'+r_4+V_{F,x}r_3+V_{F,x}V_{K,x}r_2+V_xr_1,\qquad \eta=\eta'+r_4,
\]
so
\begin{equation}\label{good}
\norm{V_xJ\xi-\eta}\le4\sqrt{s/M}\,\norm\xi,\qquad\norm{\eta'}\le\norm{\eta}\le\norm\xi .
\end{equation}

It remains to compare $\eta'$ with $JC_x\xi$. The two vectors have the same terms. Indeed, every term of $JC_x\xi$ occurs in $\eta'$: deleting the planted pair at $x$ preserves the tests and frees its three addresses. Conversely, the three accepted writes give exactly the entries required by that pair. We compare the coefficients of these terms. For fixed old middles, twirl, new middle $m$ and answer $y$, the coefficient in the simulation is the old one times $M^{-3/2}$, one factor $M^{-1/2}$ per written cell. The reference coefficient is the old one times $[d_{I,x}(M-s)\,p_W(y)]^{-1/2}$, with $p_W(y)=p_W(I,x,y)$ as in~\eqref{prob}: here $d_{I,x}^{-1/2}$ comes from the uniform extension, $(M-s)^{-1/2}$ from the normalisation of the middles, since $\ff M{s+1}=\ff Ms(M-s)$, and $p_W(y)^{-1/2}$ from the further conditioning of the twirl. Since $d_{I,x}\le M^2$, $M-s\le M$ and $p_W(y)\le1$, the ratio of the reference coefficient to the coefficient in the simulation is at least $1$, and since $d_{I,x}\ge M(M-s)$ it is at most $\varsigma:=[(1-s/M)^2(1-12e^2)]^{-1/2}$. Orthogonality gives $\norm{JC_x\xi-\eta'}\le(\varsigma-1)\norm\xi$. Collecting the terms,
\[
\norm{V_xJ\xi-JC_x\xi}\le\Bigl(4\sqrt{s/M}+\sqrt{s/M+12e^2}+\varsigma-1\Bigr)\norm\xi,
\]
which is at most $9e\norm\xi$ in the range (item~\ref{num:lr5-new} of \cref{app:constants}); the same item bounds the first term of~\eqref{good} by $4e$.
\end{proof}

\subsection{An existing input}\label{app:lr5-existing}\label{sec:lr5-existing}

We prove \cref{lem:lr5-defined}, which concerns a zero-sum vector that is defined at $x$. As for four rounds, we bound the effect of the reflections on the first two selected cells by counting, and we treat the last cell by a Gram matrix. Let $v$ be supported on basis states with a complete chain from $\pi(x)$ and at most $n_{\max}$ occupied cells per table. Erasing the value of $H[a]$ leaves at most $n_{\max}$ possibilities, since $r+H[a]$ must be an occupied $K$ address; in the same way, $a+K[m]$ must be an occupied $F$ address. The selector controls lie outside the reflected cells, so \cref{lem:cell} gives
\begin{equation}\label{eq:HK}
\norm{(V_{H,x}-1)v}\le\sqrt{2n_{\max}/M}\,\norm v,\qquad\norm{(V_{K,x}-1)v}\le\sqrt{2n_{\max}/M}\,\norm v
\end{equation}
for such $v$. These bounds hold whether or not the tables have a unique cover, and we apply each of them to the original vector by telescoping the product of unitaries. On planted triples the erased $K$ value is even unique, since summing~\eqref{plant} over the cover gives
\[
\sum_{m\in\dom K}K[m]=\sum_{a\in\dom H}a+\sum_{c\in\dom F}c ,
\]
but the weaker bound suffices. For the $F$ cell we compute the Gram matrix exactly, as in \cref{lem:gram}.

\begin{lemma}\label{lem:lr5-gram}
Let $\Xi_F:=(V_{F,x}-1)J$ on the span of the defined records $\ket{I_{x\mapsto y}}$ with $x\notin\dom(I)$, $|I|\le s_{\max}$ and $y\in Y_{I,x}$. Put $\lambda(y):=\omega^{-1}(y)_L$, and write $p_W(y)=p_W(I,x,y)$ within the block of $I$. Then $\Xi_F^\dagger\Xi_F$ is block diagonal in $I$, and its entries within a block are
\[
\bigl(\Xi_F^\dagger\Xi_F\bigr)_{(I,y),(I,y')}=\frac2M\,\frac{\Pr_D\bigl[W_{I_{x\mapsto y}}\cap W_{I_{x\mapsto y'}}\cap\{\lambda(y)=\lambda(y')\}\bigm|W_I\bigr]}{\sqrt{p_W(y)\,p_W(y')}}.
\]
\end{lemma}

\begin{proof}
We first determine which terms interfere. Two terms interfere in~\eqref{eq:cell} only if their retained labels agree. Planted-chain deletion (\cref{lem:inter}) recovers the same old record $I$ and the same middles from each, and the retained twirl, new middle $m$ and address $c$ must also agree. Conversely, for two admissible extensions with these common data,~\eqref{plant} gives the same tables except for the selected $F$ value. So, at a fixed twirl the $\ff Ms(M-s)$ assignments of middles pair one-to-one, which cancels the squared normalisation of the middles. The twirl amplitudes multiply to $\Pr_D[\tau\mid W_I]/\sqrt{p_W(y)\,p_W(y')}$ on the intersection of the two tests, and the addresses coincide exactly when $\lambda(y)=\lambda(y')$. Equation~\eqref{eq:cell} supplies the factor $2/M$. The formula contains the joint probability of the tests and the fibre event, so it uses no independence between them.
\end{proof}

The diagonal entries $2/M$ alone would not suffice. With $I$ empty and all $N$ coefficients equal to $1/\sqrt N$, each fibre sums to one, and the quadratic form below equals $2$. The zero-sum hypothesis excludes exactly this example.

\begin{proof}[Proof of \cref{lem:lr5-defined}]
The reflection $C_x$ fixes the zero-sum subspace by \cref{lem:forestsector}. By~\eqref{eq:HK} and the telescoping $V_x-1=V_{F,x}V_{K,x}(V_{H,x}-1)+V_{F,x}(V_{K,x}-1)+(V_{F,x}-1)$, it remains to bound the $F$ term. For fixed $I$ we suppress its index on $\beta$, extend $\beta$ by zero off $Y_{I,x}$, and put $w_y:=\ind[W_{I_{x\mapsto y}}]/\sqrt{p_W(y)}$ for legal $y$ and $w_y:=0$ elsewhere. The quadratic form of \cref{lem:lr5-gram}, tensored with the identity on the workspace, gives the contribution of this sector to the squared $F$ perturbation:
\begin{equation}\label{fibre}
\frac2M\,\E_{D\mid W_I}\Bigl[\sum_c\Bigl\|\sum_{y:\lambda(y)=c}w_y\beta_y\Bigr\|^2\Bigr].
\end{equation}

We first replace every $w_y$ by $1$. The unconditional expectation of the sum of squares is then at most $\sum_y\norm{\beta_y}^2$, for the following reason. When $D=\phi$, expanding the squares, distinct points with different right halves collide in $\lambda$ with probability $1/M$, and distinct points with the same right half never collide, so the off-diagonal contribution is
\[
\frac1M\Bigl(\Bigl\|\sum_y\beta_y\Bigr\|^2-\sum_w\Bigl\|\sum_{y:y_R=w}\beta_y\Bigr\|^2\Bigr)\le0 .
\]
When $D=\upsilon$ the off-diagonal probability is the same for all pairs, and the same inequality follows from the zero sum. Conditioning on $W_I$ costs at most a factor two, because the sum is nonnegative and $\Pr_D[W_I]\ge1/2$.

We next bound the weight correction $w_y-1$. It is small because $p_W(y)$ is close to one: for legal $y$,
\[
\E_{D\mid W_I}\bigl[|w_y-1|^2\bigr]=2\bigl(1-\sqrt{p_W(y)}\bigr)=\frac{2(1-p_W(y))}{1+\sqrt{p_W(y)}}\le\frac{24e^2}{1+\sqrt{p_W(y)}}\le16e^2,
\]
using~\eqref{prob} and $p_W(y)\ge1/4$. Each fibre contains $M$ points, and the Cauchy--Schwarz inequality inside each fibre gives an expected sum of squares at most $16Me^2\sum_y\norm{\beta_y}^2$ for the difference.

It remains to combine the bounds. By the triangle inequality in the weighted direct sum, and summing the orthogonal blocks, the square root of~\eqref{fibre} is at most $(2/\sqrt M+\sqrt{32}\,e)\norm\zeta$. With the two bounds~\eqref{eq:HK},
\[
\norm{(V_x-1)J\zeta}\le\bigl(2/\sqrt M+\sqrt{32}\,e+2\sqrt{2n_{\max}/M}\bigr)\norm\zeta\le11e\norm\zeta
\]
(item~\ref{num:lr5-def} of \cref{app:constants}).
\end{proof}

\subsection{The uniform extension and a query in either direction}\label{app:lr5-one}\label{sec:lr5-twice}\label{sec:lr5-one}

\begin{proof}[Proof of \cref{lem:lr5-twice}]
We use the vector $\eta$ of~\eqref{good}, which is taken before the endpoint discard. Every term of $\eta$ has a complete chain from $\pi(x)$ and at most $n_{\max}$ occupied cells per table, so~\eqref{eq:HK} applies to it. Also, $\eta=V_{F,x}\eta_0$ with the selected $F$ cell empty in every term of $\eta_0$, so $Q_xV_{F,x}\eta=Q_x\eta_0=0$: even an extra chain from this input would have to use that cell. By unitarity and telescoping,
\[
\norm{Q_xV_x^2J\xi}\le\norm{V_xJ\xi-\eta}+\norm{Q_xV_{F,x}(V_{K,x}V_{H,x}-1)\eta}+\norm{Q_xV_{F,x}\eta}\le\bigl(4\sqrt{s/M}+2\sqrt{2n_{\max}/M}\bigr)\norm\xi,
\]
which is at most $7e\norm\xi$ (item~\ref{num:lr5-twice} of \cref{app:constants}). We never recover a record from a cover of $\eta$.
\end{proof}

\begin{proof}[Proof of \cref{lem:fivequery}]
We first fix a forward query at $x$, and take $s_{\max}=t$, so $e=(t+1)/\sqrt M$. In each sector we decompose $\psi=\psi_\perp+\psi_+$ orthogonally, where $\psi_+$ is the component along the uniform extensions. We bound the error on the two components separately, and then we turn to inverse queries.

The component $\psi_\perp$ is the sum of an undefined vector and a defined zero-sum vector, and \cref{lem:lr5-new,lem:lr5-defined} give $\norm{V_xJ\psi_\perp-JC_x\psi_\perp}\le(9+11)e\norm{\psi_\perp}$. Now $C_x\psi_\perp$ is defined, so~\eqref{inter} applies. Write $\chi:=L_xC_x\psi_\perp$, which is defined, and split it into a zero-sum part and a uniform-extension part $C_x\xi'$ with $\xi'$ undefined. On the first, $V_x^\dagger-1$ acts with the same norm as $V_x-1$; on the second, $\norm{V_x^\dagger JC_x\xi'-J\xi'}=\norm{JC_x\xi'-V_xJ\xi'}$. The same two lemmas therefore give $\norm{V_x^\dagger J\chi-JC_x\chi}\le(9+11)e\norm\chi$, and
\[
\norm{(\phys_xJ-J\Orb_x)\psi_\perp}\le2(9+11)e\norm{\psi_\perp}.
\]
The old records have size at most $t$ here, even when the extension has size $t+1$.

Next write $\psi_+=C_x\xi$ with $\xi$ undefined. The reference query fixes $\psi_+$, and since $\tilde L_x-1=(\tilde L_x-1)Q_x$ and $\norm{\tilde L_x-1}\le2$,
\[
\norm{(\phys_x-1)J\psi_+}=\norm{(\tilde L_x-1)V_xJC_x\xi}\le2\norm{JC_x\xi-V_xJ\xi}+2\norm{Q_xV_x^2J\xi}\le2(9+7)e\norm{\psi_+}
\]
by \cref{lem:lr5-new,lem:lr5-twice}. The input components are orthogonal, but their errors need not be, so we add the norms of the two errors. By the triangle inequality and the Cauchy--Schwarz inequality the combined error is at most $\sqrt{(2\cdot20)^2+(2\cdot16)^2}\,e\norm\psi\le52e\norm\psi$ (item~\ref{num:lr5-one} of \cref{app:constants}).

For the inverse block, \cref{lem:flipJ} gives $J\FI=\Theta J$, so
\[
\Theta\phys_x\Theta J-J\FI\Orb_x\FI=\Theta\bigl(\phys_xJ-J\Orb_x\bigr)\FI .
\]
The involutions $\Theta$ and $\FI$ preserve norms, and $\FI$ preserves record size, so the bound is unchanged (\cref{fig:flipq}). Summing squared norms over the untouched controls $d$ and $x$, by \cref{lem:block}, gives the bound for coherent queries, with no factor for the direction.
\end{proof}
\section{Proofs of the keyed corollaries}\label{app:qprf}

This appendix proves \cref{cor:lr4-prf,cor:lr5-prf}. Fix $r\in\{4,5\}$, a keyed function family $F$ and an adversary $\Ac$ as in the corollary. The case $q=0$ is immediate, so let $q\ge1$. The proof is a hybrid argument over the rounds: we replace the keyed round functions by uniform functions one at a time, and then we apply \cref{thm:main} or \cref{thm:five}.

The reduction to the qPRF security of $F$ needs arithmetic in the field $\FF_{2^b}$, so we first fix a representation of this field. We take $b$ as the security parameter and use uniform polynomial-time quantum algorithms. We assume that the public parameters include a monic irreducible polynomial $p_b\in\FF_2[X]$ of degree $b$, available to all parties in polynomial time. A $b$-bit string is identified with the coefficient vector of an element of $\FF_2[X]/(p_b)$ in the polynomial basis. This representation is independent of the keys and of the oracles. Only the reduction uses it, and the two networks themselves need no field arithmetic.

The family may also be indexed by a separate security parameter $\ell$. In this case we take $b=b(\ell)$ polynomially bounded and efficiently computable, with the same public representation. Assuming qPRF security in $\ell$, the conclusion of the corollaries is meaningful when $b(\ell)/\log\ell\to\infty$, since then $2^{-b/2}$ is negligible in $\ell$ even after multiplication by any polynomial factor in the number of queries.

\paragraph{Tools for the reduction} We use three tools: a controlled query, a replacement for uniform functions that the reduction can sample, and a coherent evaluation of the network. The first tool is that a query to an oracle $O_g$, with $g:\D\to\D$, can be controlled by a qubit at the cost of one query. When the control is $0$, the response register is swapped, before and after the query, with an auxiliary register in the uniform state $M^{-1/2}\sum_w\ket w$. The oracle $O_g$ fixes this state with phase $+1$, because $w\mapsto w+g(u)$ permutes $\D$.

The second tool replaces a uniform function by a function that the reduction can sample and evaluate efficiently. A function drawn from a $2q'$-wise independent family gives every algorithm that makes at most $q'$ quantum queries to it the same output distribution as a uniformly random function. This is the first consequence of \cite[Thm.~3.1]{Zha12b}, stated after that theorem (theorem numbers as in Cryptology ePrint Archive Paper 2012/076). The reason is that the probability of each output of a $q'$-query algorithm is a linear combination of the probabilities that the oracle takes given values at $2q'$ given points. So, it is the same under any two distributions of oracles that agree on all such events. A polynomial of degree less than $2q'$ over $\FF_{2^b}$, with independent uniform coefficients of degrees $0$ through $2q'-1$, is such a family. Indeed, at $j\le2q'$ distinct inputs, the first $j$ columns of its evaluation matrix form an invertible Vandermonde matrix, so the evaluations are uniform and independent, even conditionally on the remaining coefficients. Horner's rule evaluates the polynomial with $O(q')$ field operations, computed reversibly and uncomputed after use.

The third tool is a coherent evaluation of the network. Let $g_1,\dots,g_r:\D\to\D$ be round functions given as oracles. On registers $(\reg L,\reg R)$ holding the two halves, the round $\RoundRight_{g_i}$ is one query to $O_{g_i}$ with input register $\reg L$ and response register $\reg R$, and $\RoundLeft_{g_i}$ is one query with the two registers exchanged. Both rounds are involutions.

A forward query $\ket{x,z}\mapsto\ket{x,z+\LR_r(x)}$ is implemented as follows. We copy $x$ into fresh registers $(\reg L,\reg R)$, apply the rounds $1,\dots,r$, add $(\reg L,\reg R)$ into the response, apply the rounds $r,\dots,1$, and erase the copy of $x$. This uses two queries to each $O_{g_i}$ and leaves no garbage. An inverse query is implemented in the same way, with the two passes in the orders $r,\dots,1$ and $1,\dots,r$, since $\LR_r^{-1}$ applies the same rounds in the reverse order. It again uses two queries to each $O_{g_i}$.

For a direction held in the qubit $\reg B$, step $j$ of each pass applies round $j$ controlled on $\reg B=0$ and round $r+1-j$ controlled on $\reg B=1$, with one controlled query each. So, a bidirectional query uses at most four queries to each $O_{g_i}$. Each step is a fixed unitary, so the evaluation is exact on superpositions entangled with the rest of the workspace, and it returns the workspace and the input unchanged.

\paragraph{Hybrids over the rounds} For $0\le i\le r$, let $\mathrm{Hyb}_i$ be the experiment in which $\Ac$ queries $\LR_r$ with the round functions $g_1,\dots,g_i$, in evaluation order, independent and uniform, and $g_{i+1},\dots,g_r$ equal to $F_{\kappa_{i+1}},\dots,F_{\kappa_r}$ for independent uniform keys. Let $p_i$ be the probability that $\Ac$ outputs $1$ in $\mathrm{Hyb}_i$, and let $p^{\rm id}$ be this probability when $\Ac$ queries a uniform permutation. Then $\mathrm{Hyb}_0$ is the experiment with $\LR_r[F]$, and in $\mathrm{Hyb}_r$ all round functions are uniform. So, \cref{thm:main} for $r=4$ and \cref{thm:five} for $r=5$ bound $|p_r-p^{\rm id}|$ by the information-theoretic term of the corollary. By the triangle inequality, the advantage of $\Ac$ is at most $\sum_{i=1}^r|p_{i-1}-p_i|+|p_r-p^{\rm id}|$.

It remains to bound each difference $|p_{i-1}-p_i|$ by a reduction. Put $q':=2q$ for forward queries and $q':=4q$ for bidirectional queries. For $1\le i\le r$, the adversary $\mathcal B_i$ against $F$ runs $\Ac$ and answers each of its queries by the coherent evaluation above, with the following round functions. For round $i$ it uses its own oracle $O_g$. For the rounds $j>i$ it uses $F_{\kappa_j}$ with keys $\kappa_j$ that it samples itself. For each round $j<i$ it uses a polynomial $\hat g_j$ of degree less than $2q'$ with independent uniform coefficients. It outputs what $\Ac$ outputs. So, $\mathcal B_i$ makes at most $q'$ queries to $O_g$, and its running time is $T_\Ac$ plus $O(q)$ evaluations of $F$ and of the polynomials $\hat g_j$, i.e., $T_{\mathcal B}=T_\Ac+O(qT_F+q^2T_b)$.

We next identify the experiment that $\mathcal B_i$ runs. This experiment makes at most $q'$ queries to each $\hat g_j$. So, by \cite[Thm.~3.1]{Zha12b}, applied to one $\hat g_j$ at a time with all other randomness fixed, replacing every $\hat g_j$ by a uniform function does not change the output distribution. After this replacement, the experiment is $\mathrm{Hyb}_{i-1}$ when $g=F_\kappa$ for a uniform key $\kappa$, and $\mathrm{Hyb}_i$ when $g$ is uniform. Hence $|p_{i-1}-p_i|=\Adv^{\mathrm{qprf}}_F(\mathcal B_i)\le\Adv^{\mathrm{qprf}}_F(T_{\mathcal B},q')$. Summing over $i$ gives $r\,\Adv^{\mathrm{qprf}}_F(T_{\mathcal B},q')$, which proves the corollaries.

For $q$ polynomial in $b$, the information-theoretic term is negligible in $b$, and so are the $r$ computational terms if $F$ is a qPRF. So, $\LR_4[F]$ is a qPRP against polynomial-time forward-query adversaries. In the same way, $\LR_5[F]$ is a qSPRP against polynomial-time adversaries.

\section{Evaluation of the constants}\label{app:constants}

This appendix carries out the numerical evaluations cited in \cref{sec:lr4,sec:lr5,app:lr4,app:lr5}; the symbolic bounds are derived there. All constants are rounded up separately, and \cref{tab:ledger4,tab:ledger5} summarise the two error ledgers.

\paragraph{Four rounds} Here~\eqref{eq:range} holds, $1\le n\le q+1$, $s<n$ and $e_n=n^2/\sqrt M$.
\begin{enumerate}[label=(N\arabic*),ref=N\arabic*,series=num]
\item\label{num:lr4-range} The range gives $e_n\le(q+1)^2/\sqrt M\le10^{-3}$, and
\[
\frac sM\le e_n^2,\qquad\sqrt{\frac{2n}M}\le\sqrt2\,e_n,\qquad\frac{12n^4}M=12e_n^2\le12\cdot10^{-6}<\frac12 .
\]
So the conditioning denominators of \cref{lem:tests} are positive throughout, including for extensions at the upper cutoff, and no test probability for a larger record is needed. The comparison maps need not be defined beyond the cap; the reference and simulated queries act on their full spaces.
\item\label{num:lr4-new} In \cref{lem:new}, by~\ref{num:lr4-range},
\[
\sqrt{2s/M}+\sqrt{s/M}+\sqrt{s/M+24e_n^2}+s/M+48e_n^2\le(\sqrt2+1+5)e_n+49e_n^2\le7.42\,e_n+0.05\,e_n<9e_n,
\]
and $\sqrt{2s/M}+\sqrt{s/M}\le(\sqrt2+1)e_n<3e_n$.
\item\label{num:lr4-def} In \cref{lem:defined}, $\sqrt{2n/M}+2/\sqrt M+\sqrt{96}\,e_n\le(\sqrt2+2+\sqrt{96})e_n\le13.22\,e_n<14e_n$.
\item\label{num:lr4-twice} In \cref{lem:twice}, $\sqrt{2s/M}+\sqrt{s/M}+\sqrt{2n/M}\le(2\sqrt2+1)e_n\le3.83\,e_n<5e_n$.
\item\label{num:lr4-one} In \cref{lem:one}, the orthogonal component costs $2(9+14)=46$ and the uniform extension $2(9+5)=28$, and $\sqrt{46^2+28^2}=\sqrt{2900}\le53.86<54$.
\item\label{num:lr4-step} In \cref{prop:step}, $3t+3(t+1)\le6(t+1)^2$ and $\sqrt2\bigl(t^2+(t+1)^2\bigr)\le2\sqrt2\,(t+1)^2$, so the two changes of map cost at most $(6+2\sqrt2)e_{t+1}\le8.83\,e_{t+1}<9e_{t+1}$, and the global step costs $54+9=63$.
\item\label{num:lr4-sum} In~\eqref{eq:sum}, $\sum_{j=1}^qj^2=q(q+1)(2q+1)/6\le q^3$ for every integer $q\ge1$, since $6q^3-q(q+1)(2q+1)=q(4q+1)(q-1)\ge0$. The two distributions and the factor $2$ of \cref{lem:gap}(a) give $2\cdot2\cdot63=252$, and $252q^3\le1000(q+1)^3$.
\end{enumerate}

\begin{table}[t]
\centering\small
\begin{tabular}{@{}lll@{}}
\toprule
Quantity & Calculation & Bound\\
\midrule
Undefined input (\cref{lem:new}) & $\sqrt2+1+5+0.05$ & $9$\\
Defined zero-sum input (\cref{lem:defined}) & $\sqrt2+2+\sqrt{96}$ & $14$\\
Double decompression (\cref{lem:twice}) & $2\sqrt2+1$ & $5$\\
Orthogonal component & $2(9+14)$ & $46$\\
Uniform extension & $2(9+5)$ & $28$\\
Local step (\cref{lem:one}) & $\sqrt{46^2+28^2}$ & $54$\\
Both changes of map & $6+2\sqrt2$ & $9$\\
Global step (\cref{prop:step}) & $54+9$ & $63$\\
\midrule
One distribution, final norm & $\sum_{j=1}^q63j^2/\sqrt M$ & $63q^3/\sqrt M$\\
Two distributions, probability & $2\cdot2\cdot63q^3/\sqrt M$ & $252q^3/\sqrt M$\\
\bottomrule
\end{tabular}
\caption{Error ledger of the four-round proof for slot $t+1$. Rows through the global step are relative norm bounds in units of $e_{t+1}=(t+1)^2/\sqrt M$; the last two rows are absolute bounds in the range~\eqref{eq:range}.}\label{tab:ledger4}
\end{table}

For slot $t+1$ the four-round proof uses $e_n$ with $n=t+1$ for all sectors. The global step is a bound on the reachable reference state, whereas the local step holds on every vector of the specified size. The two costs of changing the map are charged separately, once before and once after the reference query.

\paragraph{Five rounds} Here~\eqref{eq:fiveRange} holds, $s\le s_{\max}\le q$ and $e=n_{\max}/\sqrt M$.
\begin{enumerate}[label=(N\arabic*),ref=N\arabic*,resume=num]
\item\label{num:lr5-range} Since $q+1\le2q$, the range gives $(q+1)/\sqrt M\le2q/(104q^2)\le1/52$ and $2(q+1)^3/M\le16/(104^2q)\le1/2$. Hence $e\le1/52$, $s/M\le e^2$, $\sqrt{2n_{\max}/M}\le\sqrt2\,e$, $14e^2\le e$, and $p_W(y)\ge1-12e^2\ge1/4$ in~\eqref{prob}.
\item\label{num:lr5-new} In \cref{lem:lr5-new}, $\varsigma=[(1-s/M)^2(1-12e^2)]^{-1/2}\le(1-14e^2)^{-1/2}\le1+14e^2\le1+e$, using $(1-z)^{-1/2}\le1+z$ for $0\le z\le1/2$. So
\[
4\sqrt{s/M}+\sqrt{s/M+12e^2}+\varsigma-1\le(4+\sqrt{13}+1)e\le8.61\,e<9e,
\]
and $4\sqrt{s/M}\le4e$.
\item\label{num:lr5-def} In \cref{lem:lr5-defined}, $2/\sqrt M+\sqrt{32}\,e+2\sqrt{2n_{\max}/M}\le(2+\sqrt{32}+2\sqrt2)e\le10.49\,e<11e$.
\item\label{num:lr5-twice} In \cref{lem:lr5-twice}, $4\sqrt{s/M}+2\sqrt{2n_{\max}/M}\le(4+2\sqrt2)e\le6.83\,e<7e$.
\item\label{num:lr5-one} In \cref{lem:fivequery}, the orthogonal component costs $2(9+11)=40$ and the uniform extension $2(9+7)=32$, and $\sqrt{40^2+32^2}=\sqrt{2624}\le51.23<52$.
\item\label{num:lr5-sum} In the proof of \cref{thm:five}, $\sum_{t=0}^{q-1}52(t+1)=26q(q+1)$, and the two distributions give $52q(q+1)\le104q^2$ since $q+1\le2q$.
\end{enumerate}

\begin{table}[t]
\centering\small
\begin{tabular}{@{}lll@{}}
\toprule
Quantity & Calculation & Bound\\
\midrule
New input (\cref{lem:lr5-new}) & $4+\sqrt{13}+1$ & $9$\\
Defined zero-sum input (\cref{lem:lr5-defined}) & $2+\sqrt{32}+2\sqrt2$ & $11$\\
Double decompression (\cref{lem:lr5-twice}) & $4+2\sqrt2$ & $7$\\
Orthogonal component & $2(9+11)$ & $40$\\
Uniform extension & $2(9+7)$ & $32$\\
Controlled comparison (\cref{lem:fivequery}) & $\sqrt{40^2+32^2}$ & $52$\\
\midrule
One distribution, final norm & $52\sum_{j=1}^qj/\sqrt M$ & $26q(q+1)/\sqrt M$\\
Both distributions, probability & $52q(q+1)/\sqrt M$ & $104q^2/\sqrt M$\\
\bottomrule
\end{tabular}
\caption{Error ledger of the five-round proof. Local coefficients multiply $(t+1)/\sqrt M$, not the four-round $(t+1)^2/\sqrt M$.}\label{tab:ledger5}
\end{table}

\end{document}